\documentclass[a4paper,11pt]{article}
\usepackage[utf8]{inputenc}
\DeclareUnicodeCharacter{2212}{\ensuremath{-}}
\pdfoutput=1
\usepackage{jheppub}
\usepackage[numbers]{natbib}
\usepackage[T1]{fontenc}
\usepackage[compat=1.1.0]{tikz-feynman}
\usepackage{xcolor}
\usepackage{multirow}
\usepackage{multicol}
\usepackage{verbatim,slashed}
\usepackage{amsmath,mathtools}
\usepackage{relsize}
\usepackage{bm, nicefrac}
\usepackage{hyperref}
\usepackage[capitalise]{cleveref}
\usepackage{comment}
\usepackage{booktabs}
\usepackage{overpic}

\usetikzlibrary{decorations.pathmorphing,decorations.markings}
\newcommand{\M}{{\cal M}}
\newcommand{\MzSM}{\mathcal{M}_0^{\rm SM}}
\newcommand{\MzSMp}{\mathcal{M}_{0'}^{\rm SM}}
\newcommand{\MoSM}{\mathcal{M}_{1,{\rm EW}}^{\rm SM}}
\newcommand{\MzNP}{\mathcal{M}_0^{\rm NP}}
\newcommand{\MzNPp}{\mathcal{M}_{0'}^{\rm NP}}
\newcommand{\MoNP}{\mathcal{M}_{1,{\rm EW}}^{\rm NP}}
\newcommand{\dSMEW}{\delta^{\rm SM}_{\rm EW}}
\newcommand{\dNPEW}{\delta^{\rm NP}_{\rm EW}}
\newcommand{\SDKw}{{\rm SDK}_{\rm weak}}
\newcommand{\EWSL}{{\rm EWSL}}
\newcommand{\LO}{{\rm LO}}
\newcommand{\NLO}{{\rm NLO}}

\usepackage{array}
\DeclareRobustCommand{\gS}{\tikz[baseline=-0.6ex]\fill (0,0) circle (2.3pt);}
\DeclareRobustCommand{\gH}{\tikz[baseline=-0.6ex]{\fill (0,0) -- (90:2.3pt) arc (90:270:2.3pt) -- cycle;\draw[line width=0.45pt] (0,0) circle (2.3pt);}}
\DeclareRobustCommand{\gO}{\tikz[baseline=-0.6ex]\draw[line width=0.45pt] (0,0) circle (2.3pt);}
\newcommand{\gN}{--}

\title{Electroweak corrections in the SMEFT: diboson production at high energies}

\author[a]{Guglielmo Coloretti,}
\author[b]{Morgan Del Gratta,}
\author[b]{Hesham El Faham,}
\author[a]{Davide Pagani,}
\author[b]{Marco Zaro}

\affiliation[a]{INFN, Sezione di Bologna,\\ Via Irnerio 46, 40126 Bologna, Italy}
\affiliation[b]{TIFLab, Dipartimento di Fisica, Universit\`a degli Studi di Milano and INFN, Sezione di Milano,\\ Via Celoria 16, 20133 Milano, Italy}

\emailAdd{guglielmo.coloretti@bo.infn.it}
\emailAdd{morgan.delgratta@unimi.it}
\emailAdd{hesham.elfaham@unimi.it}
\emailAdd{davide.pagani@bo.infn.it}
\emailAdd{marco.zaro@mi.infn.it}

\preprint{
\begin{flushright}
COMETA-2026-54 \\
TIF-UNIMI-2026-26
\end{flushright}
}

\abstract{At high energies, electroweak (EW) corrections are dominated by Sudakov logarithms. They are largest in the tails of the distributions, where the sensitivity to the Standard Model effective field theory (SMEFT) is also largest. We study the one-loop EW corrections in the SMEFT for $W^+W^-$ and $W^\pm Z$ production at high energies, for the dimension-six operators with the largest energy growth in fermion--antifermion annihilation: the current operators, built from the Higgs current and a fermion current, and the triple-gauge operator $O_W$.
We carefully analyse the IR structure of the new EFT vertices and their impact on the calculation of the EW Sudakov logarithms. 
We implement the corrections in {\sc MadGraph5\_aMC@NLO} and present results for $W^+W^-$ and $W^+Z$ production at the LHC and also for $W^+W^-$ production at a muon collider, where Sudakov logarithms are particularly large. The relative corrections to the SMEFT contributions depend on the operator and on the process. For instance, with $O_W$ they can be larger in size than in the Standard Model.  Moreover, we observe that the inclusive radiation of an additional heavy boson ($W,Z$ and $H$) compensates such corrections, but only partially. Finally, we find that in a fit to HL-LHC pseudo-data at NLO QCD, applying the EW Sudakov logarithms also to the SMEFT contributions, rather than to the Standard Model only, weakens the expected limits on the Wilson coefficients by up to about 80\%.
}


\begin{document}
\maketitle

\section{Introduction}
\label{sec:intro}
Without clear signs of new resonances at the LHC, physics beyond the Standard Model (SM) is increasingly searched for through deviations from the SM predictions. The Standard Model effective field theory (SMEFT)~\cite{Buchmuller:1985jz,Grzadkowski:2010es} describes such deviations with operators of dimension higher than four, built from the SM fields, invariant under the SM gauge group and suppressed by powers of $\Lambda$, the scale of new physics (NP), and relates them across processes and colliders. This requires SMEFT predictions of a precision comparable to that of the SM ones. For the SM, next-to-leading-order (NLO) QCD and electroweak (EW) corrections are automated for arbitrary processes, see e.g.\ Refs.~\cite{Alwall:2014hca,Kallweit:2014xda,Frixione:2015zaa,Chiesa:2015mya,Biedermann:2017yoi,Chiesa:2017gqx,Frederix:2018nkq,Pagani:2021iwa,Argyropoulos:2026dte}. For the SMEFT, the one-loop anomalous dimensions~\cite{Jenkins:2013zja,Jenkins:2013wua,Alonso:2013hga} and the NLO QCD corrections~\cite{Degrande:2020evl} are available, but the NLO EW corrections are known only for selected processes, in some cases only in part, see e.g.\ Refs.~\cite{Hartmann:2015aia,Hartmann:2015oia,Gauld:2015lmb,Hartmann:2016pil,Trott:2017yhn,Dawson:2018dxp,Dawson:2018jlg,Dawson:2018liq,Dawson:2018pyl,Dedes:2018seb,Dedes:2019bew,Dawson:2019clf,Cullen:2019nnr,Cullen:2020zof,Corbett:2021cil,Dawson:2021ofa,Dawson:2022bxd,Bellafronte:2023amz,Biekotter:2023xle,Biekotter:2025nln,Asteriadis:2024xuk,Asteriadis:2024xts,Dawson:2024pft,Bellafronte:2025ubi,Bellafronte:2025jbk,Bellafronte:2026mhp,Celada:2026uiw}.

At high energies, the EW corrections are enhanced by the EW Sudakov logarithms (EWSL), double and single logarithms of $s/M_W^2$, with $\sqrt s$ the partonic energy. The double logarithms and part of the single ones are of infrared (IR) origin: they come from virtual gauge bosons that are soft or collinear to an external leg, with the $W$ and $Z$ masses as regulators. The other single logarithms come from the ultraviolet (UV) renormalisation of the parameters. The real emission of a $W$ or $Z$ boson is a separate, finite process, which in general compensates the EWSL only in part~\cite{Ciafaloni:2000df,Baur:2006sn,Manohar:2014vxa,Frixione:2015zaa,Czakon:2017wor,Ma:2024ayr}. The EWSL dominate the EW corrections in the tails of the distributions, where the sensitivity to the SMEFT is also largest.

In the high-energy limit, in which all the kinematic invariants are much larger than $M_W^2$, Denner and Pozzorini (DP) expressed the one-loop EWSL of any SM process, helicity configuration by helicity configuration, through Born amplitudes, including, in the non-diagonal terms, those of the processes in which external particles are replaced by their SU(2) partners or by the neutral states with which they mix~\cite{Denner:2000jv,Denner:2001gw}. The DP algorithm has been automated in {\sc Sherpa}~\cite{Bothmann:2020sxm,Bothmann:2021led}, {\sc OpenLoops}~\cite{Lindert:2023fcu, Lindert:2026ief} and {\sc MadGraph5\_aMC@NLO}~\cite{Pagani:2021vyk,Pagani:2023wgc, Jerala:2026lip} ({\sc MadGraph} in the following). It applies only to Born amplitudes that are not mass suppressed, i.e.\ that carry no power of $M/\sqrt s$, with $M$ an EW mass, beyond those required by dimensional analysis. Mass-suppressed amplitudes are common in the SMEFT, whose vertices often carry powers of the Higgs vacuum expectation value $v$, and for a single insertion of a dimension-six operator the absence of mass suppression is equivalent to the maximal growth with energy, as $s/\Lambda^2$ relative to an SM amplitude that is not mass suppressed~\cite{ElFaham:2024egs}. Ref.~\cite{ElFaham:2024egs} showed that for four-fermion operators of current-current type, whose vertices contain no gauge boson and whose Born amplitudes are not mass suppressed in the same helicity configurations as the SM ones, the DP algorithm applied to the SMEFT Born amplitudes gives the complete EWSL in the Drell--Yan process and in top-quark pair production, and that for mass-suppressed amplitudes, such as those of the chromomagnetic operator, it can miss part of them.

Diboson production is one of the most direct probes of the EW sector. Dimension-six operators can spoil the cancellations that keep the SM amplitudes with longitudinal gauge bosons from growing with energy, or add interactions with more powers of the momenta, so that some SMEFT amplitudes grow as $s/\Lambda^2$. The sensitivity then comes from the tails of the distributions at the LHC~\cite{Azatov:2016sqh,Franceschini:2017xkh} and from the multi-TeV energies of a muon collider~\cite{Buttazzo:2020uzc,Chen:2022msz,Accettura:2023ked}. At the LHC, the EW corrections to the SM reach several tens of percent at transverse momenta of about a TeV and, for boson pairs produced at central rapidities, at invariant masses of a few TeV~\cite{Kuhn:2011mh,Bierweiler:2012kw,Bierweiler:2013dja,Billoni:2013aba,Biedermann:2016guo,Biedermann:2017oae,Kallweit:2017khh,Grazzini:2019jkl}. For the SMEFT contributions, the NLO QCD corrections are known~\cite{Baglio:2017bfe,Baglio:2019uty}, but LHC studies that combine EW corrections with anomalous couplings or SMEFT operators apply them to the SM term only~\cite{Accomando:2005xp,Chiesa:2018lcs,Banerjee:2024eyo}, or apply the EW Sudakov suppression of the SM to the SMEFT terms as well~\cite{Gillies:2026mvf}. At lepton colliders, the one-loop effects of top-quark operators in $e^+e^-\to W^+W^-$ have been computed~\cite{Durieux:2018ggn,Celada:2026uiw}, and the double logarithms of longitudinal diboson production at a muon collider have been resummed~\cite{Chen:2022msz}. At a multi-TeV lepton collider, where the partonic energy is close to the collider energy, the EW corrections to the SM are large in the whole cross section and not only in its tails: they amount to several tens of percent for direct production processes, and in $\mu^+\mu^-\to W^+W^-$ at 10~TeV they fall below $-100\%$ at large transverse momenta, so that the EWSL must be resummed~\cite{Ma:2024ayr}. An EW $K$-factor computed in the SM, however, cannot be applied to SMEFT contributions whose energy growth resides in specific helicity configurations.

In this work we extend Ref.~\cite{ElFaham:2024egs} to $W^+W^-$ and $W^\pm Z$ production at the LHC and to $\mu^+\mu^-\to W^+W^-$ at a muon collider. We write ${\cal L}={\cal L}_{\rm SM}+\sum_iC_iO_i/\Lambda^2$, with Wilson coefficients $C_i$ and the operators $O_i$ of the Warsaw basis~\cite{Grzadkowski:2010es}, and consider those with the largest energy growth in these processes~\cite{Azatov:2016sqh,Franceschini:2017xkh}: the triple-gauge operator
\begin{equation}
  O_W=\varepsilon^{IJK}\,W^{I\nu}_{\mu}\,W^{J\rho}_{\nu}\,W^{K\mu}_{\rho}\,,
  \label{eq:OW}
\end{equation}
and the current operators
\begin{equation}
  \begin{aligned}
  O^{(1)}_{\varphi q}&=\big(\varphi^\dagger i\overleftrightarrow{D}_\mu\varphi\big)\big(\bar q\gamma^\mu q\big)\,,&
  O^{(3)}_{\varphi q}&=\big(\varphi^\dagger i\overleftrightarrow{D}^I_\mu\varphi\big)\big(\bar q\tau^I\gamma^\mu q\big)\,,\\
  O_{\varphi u}&=\big(\varphi^\dagger i\overleftrightarrow{D}_\mu\varphi\big)\big(\bar u\gamma^\mu u\big)\,,&
  O_{\varphi d}&=\big(\varphi^\dagger i\overleftrightarrow{D}_\mu\varphi\big)\big(\bar d\gamma^\mu d\big)\,,
  \end{aligned}
  \label{eq:Ocurrent}
\end{equation}
built from the Higgs current and a fermion current, with $\varphi^\dagger i\overleftrightarrow{D}_\mu\varphi=i\varphi^\dagger D_\mu\varphi-i(D_\mu\varphi)^\dagger\varphi$, $\varphi^\dagger i\overleftrightarrow{D}^I_\mu\varphi=i\varphi^\dagger\tau^ID_\mu\varphi-i(D_\mu\varphi)^\dagger\tau^I\varphi$ and $\tau^I$ the Pauli matrices. We also include $O^{(1)}_{\varphi Q}$ and $O^{(3)}_{\varphi Q}$ for the third-generation quark doublet, which enter only through $b\bar b\to W^+W^-$, and, at the muon collider, $O^{(1)}_{\varphi l_2}$, $O^{(3)}_{\varphi l_2}$ and $O_{\varphi\mu}$ for the second-generation lepton doublet and the right-handed muon. With the flavour assumptions of \cref{sec:proc-op-v2}, the other operators that enter at tree level give contributions that grow more slowly or do not grow, apart from $O_{\varphi G}$ in $gg\to H^\ast\to W^+W^-$, which has no SM counterpart at tree level and which we do not consider (\cref{sec:operators-v2}). The current operators arise at tree level from heavy vector resonances and in composite-Higgs models~\cite{Pappadopulo:2014qza,deBlas:2017xtg,Giudice:2007fh,Franceschini:2017xkh}, whereas $O_W$ is generated only at loop level in weakly coupled renormalisable extensions~\cite{Arzt:1994gp} and is sizeable if the transverse gauge bosons are strongly interacting~\cite{Liu:2016idz}. The current operators shift the couplings of the $Z$ and $W$ bosons to fermions, which are measured at the $Z$ pole and in $W$ decays~\cite{Falkowski:2014tna,Efrati:2015eaa}, and for the quark operators the LHC diboson data are already competitive with the $Z$-pole measurements~\cite{Grojean:2018dqj}. Diboson production is the main probe of $O_W$, at LEP2~\cite{Falkowski:2015jaa} and at the LHC~\cite{ElFaham:2024uop}. Global fits combine these measurements~\cite{Ellis:2020unq,Ethier:2021bye,Almeida:2021asy,Celada:2024mcf}.

The current operators produce pairs of longitudinal gauge bosons through amplitudes that grow as $s/\Lambda^2$ and interfere with SM amplitudes that are constant at high energy, which gives the leading effects at ${\cal O}(\Lambda^{-2})$~\cite{Franceschini:2017xkh}. The amplitudes of $O_W$ grow as $s/\Lambda^2$ only for two transverse gauge bosons of equal helicity, for which the SM amplitude is mass suppressed. Because of these helicity selection rules~\cite{Azatov:2016sqh}, the interference of $O_W$ with the SM does not grow, and only its ${\cal O}(\Lambda^{-4})$ squared term does.

Diboson production  differs from the four-fermion case considered in  Ref.~\cite{ElFaham:2024egs} in two respects. First, the operators modify the triple-gauge vertices and the gauge couplings of the fermions, i.e.\ the vertices at which the soft and collinear gauge bosons that generate the IR logarithms are emitted. Second, mass-suppressed SMEFT amplitudes appear, as well as interference terms with mass-suppressed SM amplitudes. The DP algorithm was derived for neither case.

We target the accuracy of Ref.~\cite{ElFaham:2024egs}: the EWSL of order $\alpha\log^k(s/M_W^2)$, with $k=1,2$, relative to the SM leading order (LO), times $s/\Lambda^2$ for the ${\cal O}(\Lambda^{-2})$ interference and times $s^2/\Lambda^4$ for the ${\cal O}(\Lambda^{-4})$ squared term. Only Born amplitudes that are not mass suppressed contribute at this accuracy. For a single insertion, the loops in which the operator sits at the vertex of a soft or collinear gauge boson change the IR logarithms only by terms of relative order $M_W^2/\Lambda^2$ or $v^2/\Lambda^2$, and the contributions of the operator to the renormalisation of the SM parameters are suppressed in the same way. Both are beyond our accuracy. The DP algorithm applied to the SMEFT Born amplitudes thus gives the complete EWSL; we support this power-counting argument with explicit checks for $O_W$ and for the current operators, based on the tree-level emission of a soft or collinear neutral gauge boson (\cref{app:validation}).
Even in a single helicity configuration, the relative corrections to the SMEFT contributions differ in general from those to the SM, since the counterterms of the SM parameters give logarithms that depend on how each Born amplitude depends on these parameters, and the non-diagonal terms involve SMEFT Born amplitudes of other processes, with different combinations of Wilson coefficients, as observed for di-fermion production at a muon collider in Ref.~\cite{Chen:2022msz}.

We implement these corrections in {\sc MadGraph} \cite{Alwall:2014hca,Frederix:2018nkq}, extending the implementation of Ref.~\cite{ElFaham:2024egs}, and present results for $W^+W^-$ and $W^+Z$ production at the LHC and for $W^+W^-$ production at a muon collider. The relative corrections to the SMEFT terms depend on the operator and on the process, and differ from those to the SM. The radiation of an additional $W$, $Z$ or Higgs boson (heavy-boson radiation, HBR) compensates them only in part. The interference of $O_W$ involves mass-suppressed SM amplitudes, for which the DP algorithm is not reliable~\cite{Lindert:2023fcu,Liu:2018czl}, and we do not include its EWSL; its HBR contribution, however, grows with energy, in line with the lifting of the helicity selection rules in $2\to3$ processes~\cite{Azatov:2017kzw,ElFaham:2024uop}. In a fit to HL-LHC pseudo-data at NLO QCD, applying the EWSL to the SMEFT terms, and not only to the SM, weakens the expected limits by 20--50\%, and by up to about 80\% for the current operators in the linear fit. At a muon collider with $\sqrt s=10$~TeV, the relative corrections reach $-50\%$ to $-90\%$ for the SMEFT terms and $-100\%$ for the SM, so that the EWSL must be resummed.

The paper is organised as follows.
\Cref{sec:theo} recalls the framework of Ref.~\cite{ElFaham:2024egs}, defines our accuracy and shows that at this accuracy the loops in which the operator sits at the vertex of a soft or collinear gauge boson can be neglected; \cref{sec:operators-v2} specifies the processes and the operators, classifies the energy scaling of the SM and SMEFT helicity amplitudes for all the dimension-six operators that enter at tree level and derives from it the contributions within this accuracy; \cref{sec:results} presents the numerical results and \cref{sec:conclusions} concludes. \Cref{app:validation} contains the explicit checks of the collinear and soft limits, with a summary of their logic and of their limitations, and \cref{app:more-results} further results.

\section{Theoretical framework}
\label{sec:theo}
In this section we discuss the theoretical framework of our calculation. Our starting point is the analysis of
Ref.~\cite{ElFaham:2024egs}, where the authors studied the high-energy limit of the NLO EW corrections to SMEFT amplitudes for
four-fermion operators. In \cref{sec:ewc} we summarise the elements of that analysis that are relevant here, and we
specialise them from the start to $W^+W^-$ and $W^\pm Z$ production, whose Born amplitudes are of purely EW origin. In
\cref{sec:rge} we define the accuracy that we target. In \cref{sec:soft-collinear} we discuss the main new feature with
respect to Ref.~\cite{ElFaham:2024egs}: unlike four-fermion operators, the current operators $O^{(1,3)}_{\varphi q}$,
$O_{\varphi u}$, $O_{\varphi d}$, $O^{(1,3)}_{\varphi Q}$, their muon-collider analogues $O^{(1,3)}_{\varphi l_2}$ and $O_{\varphi\mu}$, and the triple-gauge operator $O_W$ considered in this work
(\cref{sec:operators-v2}) induce vertices of the same type as those that generate the EWSL of IR origin in the SM. 

\subsection{EW Sudakov logarithms in the SMEFT: summary of Ref.~\texorpdfstring{\cite{ElFaham:2024egs}}{[ElFaham:2024egs]}}
\label{sec:ewc}
\paragraph{The DP algorithm.}
The EWSL are built from
\begin{equation}
  L(|r_{kl}|,M^2)\equiv\frac{\alpha}{4\pi}\log^2\frac{|r_{kl}|}{M^2}\,,\qquad
  l(|r_{kl}|,M^2)\equiv\frac{\alpha}{4\pi}\log\frac{|r_{kl}|}{M^2}\,,
  \label{eq:generallogs}
\end{equation}
where $r_{kl}\equiv(p_k+p_l)^2$ is the kinematic invariant built from the momenta of the external particles $k$ and $l$ (all
momenta incoming), and $M\in\{M_W,M_Z,M_H,m_t\}$, or is the IR-regularisation scale of Ref.~\cite{Pagani:2021vyk} for purely QED contributions. The high-energy limit
is defined by
\begin{equation}
  |r_{kl}|\sim s\gg M_W^2\qquad\text{for all pairs } k\neq l\,.
  \label{eq:helimit}
\end{equation}
Starting from a tree-level amplitude $\MzSM$ with external particles $i_1,\ldots,i_n$ and momenta $p_1,\ldots,p_n$, the
DP algorithm~\cite{Denner:2000jv,Denner:2001gw}, in the refined and automated form of
Refs.~\cite{Pagani:2021vyk,Pagani:2023wgc}, gives the $\mathcal O(\alpha)$ one-loop amplitude $\MoSM$ in the limit
\eqref{eq:helimit},
\begin{equation}
  \lim_{M_W^2/s\to0}\big(\MoSM\big)^{i_1\ldots i_n}(p_1,\ldots,p_n)
  =\sum_{k,l}\big(\MzSM\big)^{\ldots i'_k\ldots i'_l\ldots}(p_1,\ldots,p_n)\,
  \delta^{\rm SM}_{{\rm EW},\,i'_ki_k,\,i'_li_l}\,,
  \label{eq:index-form}
\end{equation}
with
\begin{equation}
  \dSMEW=\delta_{\rm LSC}+\delta_{\rm SSC}+\delta_{\rm C}+\delta_{\rm PR}\,.
  \label{eq:deltatodeltas}
\end{equation}
$\delta_{\rm LSC}$ and $\delta_{\rm SSC}$ are the leading and subleading soft--collinear (LSC and SSC) logarithms, which
arise from the eikonal approximation of one-loop diagrams with a gauge boson exchanged between two external legs. $\delta_{\rm C}$ contains the collinear (C) logarithms from virtual gauge bosons collinear to an external leg, and the
logarithmic part of the field-renormalisation constants. These three terms have an IR origin. $\delta_{\rm PR}$ arises
instead from the UV renormalisation of the parameters on which the Born amplitude depends and it accounts for the running of the input parameters from their renormalisation scale to the
scale of the process.

In the sum of \cref{eq:index-form}, up to two external states $i_k$, $i_l$ can be replaced by other states $i'_k$, $i'_l$.
$\delta_{\rm LSC}$, $\delta_{\rm C}$ and the neutral part of $\delta_{\rm SSC}$ are diagonal in the external-state indices,
with two exceptions: the photon and the transverse $Z$ boson mix in $\delta_{\rm LSC}$ and $\delta_{\rm C}$, and the
coupling matrix $I^Z$ of the $Z$ boson mixes the neutral Goldstone boson with the Higgs boson in the neutral part of
$\delta_{\rm SSC}$.
The charged part of $\delta_{\rm SSC}$, from $W^\pm$ exchange
between two external legs, replaces both legs by their SU(2) partners and connects the Born amplitude to those of
SU(2)-rotated processes; 
for instance, the EWSL of $u\bar u\to W^+W^-$ involve the Born amplitudes of $W^\pm\gamma$ and $W^\pm Z$ production
for transverse $W$ bosons and, for longitudinal ones, those of $W^\pm Z$ and $W^\pm H$ production with the $W$ and $Z$
bosons replaced by Goldstone bosons. For longitudinally polarised gauge bosons, the algorithm is applied to the amplitudes in which they are replaced by the corresponding Goldstone bosons~\cite{Denner:2000jv}.
Further details on the algorithm, on its refinements and on its automation in {\sc MadGraph} can be found in Refs.~\mbox{\cite{Pagani:2021vyk,Pagani:2023wgc}}.

\paragraph{Mass suppression.}
The derivation of \cref{eq:index-form} assumes that, in the helicity configuration considered, the Born amplitude is not
mass suppressed, i.e.\ that it does not carry powers of $M/\sqrt s$ beyond those required by dimensional analysis. For the
$2\to2$ processes of this work, this means $\M\propto s^0$ for an SM amplitude. For an amplitude with a single insertion of
a dimension-six operator, the absence of mass suppression is equivalent to maximal growth with
energy~\cite{ElFaham:2024egs},
\begin{equation}
  \M\propto\frac{s}{\Lambda^2}\,,
  \label{eq:masssupprSMEFT}
\end{equation}
whereas
\begin{equation}
  \M\propto\frac{M\sqrt s}{\Lambda^2}=\frac{M}{\sqrt s}\times\frac{s}{\Lambda^2}
  \qquad\text{and}\qquad
  \M\propto\frac{M^2}{\Lambda^2}=\frac{M^2}{s}\times\frac{s}{\Lambda^2}
  \label{eq:masssupprSMEFTbc}
\end{equation}
are suppressed by one and two powers of $M/\sqrt s$, respectively.\footnote{Here and in the following, $M$ stands for any mass of the order of the EW scale ($M_W$, $M_Z$, $M_H$,
$m_t$, or the vev $v$); the counting is the same for each of them.}

For $2\to2$ processes, an amplitude scaling as
\cref{eq:masssupprSMEFT} is therefore one that grows as $s/\Lambda^2$ relative to a non-mass-suppressed SM amplitude. The
second scaling in \cref{eq:masssupprSMEFTbc} includes every operator that rescales all the SM couplings of the process by
a common factor, which is necessarily of order $v^2/\Lambda^2$, so that $\MzNP\propto(v^2/\Lambda^2)\,\MzSM$. This is the
case of the operators that enter only through the shift of $G_F$
(\cref{sec:input-scheme-v2}). A modification of a single SM coupling, as in an anomalous-coupling approach (e.g.\ the $\kappa$-framework for the Higgs-boson couplings~\cite{LHCHiggsCrossSectionWorkingGroup:2013rie}), is also of
order $v^2/\Lambda^2$, but it can spoil the gauge cancellations among the SM diagrams and lead to
\cref{eq:masssupprSMEFT}; this is how the current operators produce their energy growth (\cref{tab:ww-hel-v2,tab:wz-hel-v2}). In
general, the DP algorithm is not guaranteed to be valid for mass-suppressed amplitudes, whatever the origin of the
suppression. This has been shown explicitly in Ref.~\cite{ElFaham:2024egs} for the chromomagnetic operator in
$q\bar q\to t\bar t$, for which part of the EWSL is not captured by the DP algorithm.

The four-fermion operators studied in Ref.~\cite{ElFaham:2024egs}, all of current-current type, lead to
\cref{eq:masssupprSMEFT} in each helicity configuration in which they contribute for massless fermions, and these are
also the configurations in which the SM amplitude is not mass suppressed. Their amplitudes are suppressed, by
$m_t/\sqrt s$ as the SM ones, only when the chirality of the top quark flips, and these configurations are negligible in
the high-energy limit. For the operators considered in this work, instead, the scaling depends on the operator and on the
helicity configuration. Moreover, the
condition of no mass suppression applies to both factors of the ${\cal O}(\Lambda^{-2})$ interference, since the DP
algorithm is applied to $\MzSM$ and to $\MzNP$ separately, and the two conditions can fail independently. The
triple-gauge operator is an example: its amplitudes grow as $s/\Lambda^2$ only for two transverse gauge bosons with equal
helicities, where the SM amplitude is suppressed by $M_W^2/s$, and they do not contribute in the helicity configurations
in which the SM amplitude is not suppressed. In every configuration in which $O_W$ interferes with the SM, the SM factor
is therefore mass suppressed, the interference does not grow with energy, and the DP algorithm cannot be used for its EWSL. The
detailed picture is presented in the next section (\cref{tab:ww-hel-v2,tab:wz-hel-v2}).

\paragraph{Multi-coupling expansion.}
We denote by $\MzSM$ ($\MzNP$) the tree-level SM (SMEFT) amplitude with the highest power of $\alpha_s$, by
$\MzSMp$ ($\MzNPp$) the one with one power of $\alpha$ more and one of $\alpha_s$ less, and by $\MoSM$ ($\MoNP$) the
corresponding $\mathcal O(\alpha)$ one-loop amplitudes. In general, Eq.~(2.17) of Ref.~\cite{ElFaham:2024egs} reads
\begin{equation}
    \lim_{M_W^2/s\to0}\MoNP=\MzNP\,\dSMEW+\MzNPp\,\delta^{\rm SM}_{\rm QCD}+\MzSM\,\dNPEW+\MzSMp\,\delta^{\rm NP}_{\rm QCD}\,,
  \label{eq:LAfactorizationNP}
\end{equation}
where indices and momenta are omitted. The four terms correspond, respectively, to SM EW loops on top of $\MzNP$, SM QCD
loops on top of $\MzNPp$, and EW and QCD loops that contain the dimension-six insertion (`NP loops') on top of $\MzSM$ and
$\MzSMp$. As in the SM~\cite{Frixione:2014qaa,Frederix:2018nkq}, this separation is not defined diagram by diagram, but it
matches the structure of the IR and UV limits.

The terms with $\delta^{\rm SM}_{\rm QCD}$ and $\delta^{\rm NP}_{\rm QCD}$ played a role for top-quark pair production in Ref.~\cite{ElFaham:2024egs}. They do not
here. At tree level, $q\bar q / \mu^+ \mu^-\to W^+W^-$ and $q\bar q'\to W^\pm Z$ proceed only through EW interactions, both in the SM and
with the operators that we consider, so that, as for the Drell--Yan process in Ref.~\cite{ElFaham:2024egs},
\begin{equation}
  \MzSMp=\MzNPp=0\,,
  \label{eq:noQCD}
\end{equation}
and no $\delta^{\rm SM,NP}_{\rm QCD}$ term arises.\footnote{\Cref{eq:noQCD} does not refer to the gluon-fusion channel
$gg\to H^\ast\to W^+W^-$ induced by $O_{\varphi G}$ (\cref{sec:operators-v2}), which has no SM counterpart at tree level and
enters only at ${\cal O}(\Lambda^{-4})$. We do not consider it in the following.} \Cref{eq:index-form,eq:LAfactorizationNP} then become
\begin{align}
  \lim_{M_W^2/s\to0}\MoSM&=\MzSM\,\dSMEW\,,\label{eq:LASM}\\
  \lim_{M_W^2/s\to0}\MoNP&=\MzNP\,\dSMEW+\MzSM\,\dNPEW\,.\label{eq:LANP}
\end{align}
The SMEFT amplitudes are linear in the Wilson coefficients,
\begin{equation}
  \MzNP=\sum_i\frac{C_i}{\Lambda^2}\,{\cal M}^{(0,6)}_i\,,\qquad
  \MoNP=\sum_i\frac{C_i}{\Lambda^2}\,\frac{\alpha}{4\pi}\,{\cal M}^{(1,6)}_i\,,
  \label{eq:notes-2.1}
\end{equation}
where ${\cal M}^{(0,6)}_i$ and ${\cal M}^{(1,6)}_i$ contain a single insertion of the operator $O_i$, with the factors
$C_i/\Lambda^2$ and $\alpha/(4\pi)$ taken out. 

\paragraph{\texorpdfstring{$\dSMEW$}{delta SM EW} in the SMEFT.}
As shown in Section~2.1.4 of Ref.~\cite{ElFaham:2024egs}, the quantity $\dSMEW$ in \cref{eq:LANP} is the same as in the
SM, \cref{eq:index-form,eq:deltatodeltas}. For the logarithms of IR origin this follows from the fact that the SMEFT has
the field content and the gauge symmetry of the SM, and it holds for any operator. When the operator sits in the hard
subamplitude, i.e.\ not in the vertex at which the soft or collinear gauge boson is attached to an external leg (panel (a)
of \cref{fig:regions}), the derivation of DP~\cite{Denner:2000jv,Denner:2001gw} applies unchanged. The LSC and SSC terms
arise from a soft gauge boson exchanged between two external legs: in the eikonal approximation it couples to them through
their SM gauge couplings, and the rest of the diagram reduces to the Born amplitude $\MzNP$, with the external states
possibly replaced by their SU(2) partners. The C terms are obtained by factorising the collinear logarithms through Ward
identities, which follow from the gauge invariance of the theory and not from the form of the Born amplitude.%
\footnote{
 Equivalently, in the SCET formulation of EW Sudakov
factorisation~\cite{Chiu:2007yn,Chiu:2007dg,Chiu:2009mg}, the process enters only through the hard matching coefficient, whilst the soft
functions depend only on the gauge quantum numbers and the directions of the external particles, and the collinear function
of each leg depends only on its gauge quantum numbers and, for transverse gauge bosons, on the one-loop $\beta$-function coefficients and, for scalars and third-generation quarks, on the top Yukawa
coupling.}
The insertions in the vertex of the soft or collinear gauge boson contribute instead to $\dNPEW$
(\cref{sec:soft-collinear}).

For the logarithms of UV origin, the SM parameters and the Wilson coefficients must be distinguished. The SM parameters are
renormalised as in the SM (on-shell masses and $G_\mu$ scheme) at scales of order $M_W\ll\sqrt s$, and $\delta_{\rm PR}$
is obtained from the SM counterterms~\cite{Denner:2000jv}; the ${\cal O}(\alpha/\Lambda^2)$ contributions to
these counterterms belong to $\dNPEW$ and are discussed in \cref{sec:soft-collinear}. Note that $\delta_{\rm PR}$ is not
the same for $\MzSM$ and $\MzNP$, since it depends on how the Born amplitude depends on the parameters. 
\unskip\footnote{
For instance, in $W^+W^-$ production the amplitudes of $O_W$ that grow with energy are, for left-handed quarks, proportional
to the SU(2) coupling $g$, so that $\delta_{\rm PR}=\delta g/g$ (in $W^\pm Z$ production the $O_W$ vertex also carries a
factor $c_w$, where $s_w$ and $c_w$ denote the sine and cosine of the weak mixing angle). In the SM, instead, the amplitudes that are not mass suppressed are, for left-handed quarks, proportional to $g^2$ for
transverse $W$ bosons of opposite helicities, which receive contributions only from the $t$-channel diagram, so that
$\delta_{\rm PR}=2\,\delta g/g$, and to a combination of $g^2$ and $g'^2$ for longitudinal $W$ bosons, which are produced
through the $s$-channel exchange of the $W^3$ and $B$ bosons, so that $\delta_{\rm PR}$ depends on both $\delta g$ and
$\delta g'$.}
The Wilson coefficients are renormalised in the $\overline{\rm MS}$ scheme at a scale $\mu_{\rm EFT}$~\cite{Aoude:2022aro}. 
Their running and mixing, governed by the anomalous dimensions~\cite{Jenkins:2013zja,Jenkins:2013wua,Alonso:2013hga},
induce single logarithms $l(s,\mu_{\rm EFT}^2)$, which vanish for $\mu_{\rm EFT}\simeq\sqrt s$, the natural choice for the
high-energy tails that we study. For a dynamical $\mu_{\rm EFT}$, the ${\cal O}(\alpha)$ running of the Wilson
coefficients is compensated by the corresponding UV logarithms, and the dependence on $\mu_{\rm EFT}$ appears only at
${\cal O}(\alpha^2)$~\cite{ElFaham:2024egs}. Our results are therefore to be understood for $C_i(\mu_{\rm EFT}=\sqrt s)$. This choice has a non-negligible numerical impact when our results are compared with bounds that refer to a different scale. For
example, $O_W$ renormalises multiplicatively; Eq.~(5.60) of Ref.~\cite{Alonso:2013hga} gives
\begin{equation}
  \mu\frac{{\rm d}C_W}{{\rm d}\mu}=\left(24-3b_{0,2}\right)\frac{g^2}{16\pi^2}\,C_W=\frac{29}{2}\,\frac{g^2}{16\pi^2}\,C_W\,,
  \label{eq:notes-4.8}
\end{equation}
with $b_{0,2}=19/6$, and the evolution from $M_W$ to $\sqrt s$ gives
\begin{equation}
  \frac{C_W(\sqrt s)}{C_W(M_W)}-1\simeq\frac{29}{4s_w^2}\,l(s,M_W^2)\simeq0.10\ (0.14)\qquad\text{for }\sqrt s=1\ (3)~{\rm TeV},
  \label{eq:cw-running}
\end{equation}
which is of the same order as the EWSL.

\subsection{Squared amplitudes and target accuracy}
\label{sec:rge}
We expand the squared amplitudes in powers of $1/\Lambda^2$, retaining at most one dimension-six insertion in each
amplitude and neglecting operators of dimension eight, as in Ref.~\cite{ElFaham:2024egs}. Following the notation of that
work, we denote by $\LO^{(j)}$ and $\NLO^{(j)}$ the LO and NLO contributions, with $(j)=(4)$, or no superscript, for the SM,
$(j)=(6)$ for the ${\cal O}(\Lambda^{-2})$ interference of SMEFT and SM amplitudes, and $(j)=(8)$ for the
${\cal O}(\Lambda^{-4})$ square of the SMEFT amplitudes. Since the Born amplitudes of our processes are of purely EW origin,
\cref{eq:noQCD}, for each $(j)$ there is a single LO contribution, $\LO^{(j)}\equiv\LO^{(j)}_{1}$, and two NLO ones, $\NLO^{(j)}_{1}$ of relative
${\cal O}(\alpha_s)$ (the QCD corrections) and $\NLO^{(j)}_2$ of relative ${\cal O}(\alpha)$ (the EW corrections), exactly as for the Drell--Yan process in Ref.~\mbox{\cite{ElFaham:2024egs}}. 

The EW contributions read
\begin{align}
  \LO^{(6)}&\supset2\,{\rm Re}\big(\MzSM\,\MzNP{}^*\big)\,,&
  \NLO^{(6)}_2&\supset2\,{\rm Re}\big(\MzNP\,\MoSM{}^*+\MzSM\,\MoNP{}^*\big)\,,\label{eq:notes-2.2}\\
  \LO^{(8)}&\supset\big|\MzNP\big|^2\,,&
  \NLO^{(8)}_2&\supset2\,{\rm Re}\big(\MzNP\,\MoNP{}^*\big)\,,\label{eq:NLO8}
\end{align}
where `$\supset$' means `receives contributions from'.
Unlike for four-fermion operators, double insertions are possible in the processes of this work, since the operators that
we consider modify vertices already present in the SM; for instance, both quark--gauge-boson vertices of the $t$-channel
diagrams of $q\bar q\to W^+W^-$ can be shifted by a current operator. A tree-level amplitude with two insertions would enter
at ${\cal O}(\Lambda^{-4})$ through its interference with $\MzSM$, and so would a dimension-six counterterm acting on
$\MzNP$. We exclude both, consistently with the truncation at one insertion per amplitude;
for the operators of this work, they are in any case beyond the accuracy that we define below
(\cref{sec:helicity-consequences-v2}). 

We denote by $\EWSL^{(6)}$ and $\EWSL^{(8)}$ the logarithmically enhanced parts of $\NLO^{(6)}_2$ and $\NLO^{(8)}_2$ in
the limit \eqref{eq:helimit}, and by $\EWSL^{(4)}$ the SM one. Relative to the SM LO, we target the terms
\begin{equation}
  \thinmuskip=3mu minus 2mu\thickmuskip=5mu minus 3mu\relax\frac{\EWSL^{(4)}}{\LO}\sim\alpha\log^k\frac{s}{M_W^2}\,,\quad
  \frac{\EWSL^{(6)}}{\LO}\sim\alpha\,\frac{s}{\Lambda^2}\log^k\frac{s}{M_W^2}\,,\quad
  \frac{\EWSL^{(8)}}{\LO}\sim\alpha\,\frac{s^2}{\Lambda^4}\log^k\frac{s}{M_W^2}\,,
  \label{eq:notes-3.5}
\end{equation}
with $k=1,2$, for the SM, the interference and the square, respectively. \Cref{eq:notes-3.5} coincides with Eqs.~(2.49)--(2.50) of
Ref.~\cite{ElFaham:2024egs}. There, it was automatically the accuracy of the calculation, since the four-fermion and the
SM amplitudes are not mass suppressed in the same helicity configurations (\cref{sec:ewc}). Here, it is a requirement: \cref{eq:notes-3.5} defines the terms for which we
claim the accuracy of our predictions, and terms suppressed by powers of $M/\sqrt s$ relative to it are beyond this
accuracy.

This requirement has a direct translation in terms of mass suppression. At ${\cal O}(\Lambda^{-2})$, a term of
$\NLO^{(6)}_2$ is of the order of \cref{eq:notes-3.5} only if it is the product of an SM amplitude that is not mass
suppressed and of a SMEFT amplitude that scales as \cref{eq:masssupprSMEFT}. At ${\cal O}(\Lambda^{-4})$, a term of
$\NLO^{(8)}_2$ is of the order of \cref{eq:notes-3.5} only if both SMEFT amplitudes
scale as \cref{eq:masssupprSMEFT}. Even for a single operator, the two SMEFT amplitudes of such a term are in general different. In
each term of $\NLO^{(6)}_2$ and $\NLO^{(8)}_2$, one factor is a Born amplitude of the process itself, i.e.\ one of those that enter
$\LO^{(6)}$ and $\LO^{(8)}$, and the other is the Born amplitude multiplied by $\dSMEW$ in $\MoSM$ or $\MoNP$, which,
through the non-diagonal terms of \cref{eq:index-form}, can be that of an SU(2)-rotated process.\footnote{The non-diagonal terms can bring energy growth into the EWSL of an amplitude
whose own Born amplitude does not grow, as pointed out in Ref.~\cite{Chen:2022msz}. For instance, along the direction $C^{(1)}_{\varphi q}=C^{(3)}_{\varphi q}$ the
growth of $d\bar d\to W^+W^-$ cancels (\cref{sec:operators-v2}), but the charged SSC term connects its longitudinal
amplitude to that of $u\bar d\to W^+Z$, which grows with $C^{(3)}_{\varphi q}$. 
}
Therefore, at the accuracy
\eqref{eq:notes-3.5}, only Born amplitudes that are not mass suppressed contribute, i.e.\ precisely those for which the DP
algorithm has been derived. Which contributions satisfy this condition depends on the operator and on the helicity
configuration (\mbox{\cref{sec:helicity-consequences-v2}}).
\paragraph{Heavy-boson radiation.} The real emission of an additional $W$, $Z$ or Higgs boson, heavy-boson radiation (HBR)~\cite{Baur:2006sn,Frixione:2014qaa,Frixione:2015zaa}, is formally of the same order as the EWSL. It is suppressed by $\alpha$ relative to the LO, and its integration over the regions in which the radiated boson is soft or collinear gives logarithms of $s/M_W^2$ that can compensate the EWSL of IR origin. Unlike in QED and QCD, however, the compensation is not complete, even for observables that are fully inclusive in the radiated bosons. The Bloch--Nordsieck theorem does not apply, since the colliding particles are not SU(2) singlets and their weak isospin is not averaged over, so that logarithms, double ones included, survive in the sum of the virtual and real corrections~\cite{Ciafaloni:2000df,Manohar:2014vxa}. Moreover, the radiated $W$ and $Z$ bosons are massive and, through their decay products, in general visible: whether HBR enters an observable, and how much of the EWSL it compensates, depends on the event selection~\cite{Baur:2006sn,Bierweiler:2012kw,Czakon:2017wor,Pagani:2021vyk,Ma:2024ayr}. At a lepton collider, the radiation can itself be used as a probe of new physics~\cite{Chen:2022msz}. We therefore keep HBR separate from the EWSL, and we compute it at LO, for the SM, the interference and the squared terms, in \cref{sec:results-hbr}.

For the interference of $O_W$, which the helicity selection rules make mass suppressed at LO (\cref{sec:helicity-consequences-v2}), HBR plays a different role than in the SM. These rules do not hold in $2\to3$ processes~\cite{Azatov:2017kzw,ElFaham:2024uop}: with an additional $W$, $Z$ or Higgs boson, the SM and $O_W$ amplitudes can both be unsuppressed in the same helicity configuration. Relative to $\LO^{(6)}$, the HBR contribution to the interference is then of order $\frac{\alpha}{4\pi}\,s/M_W^2$ and grows with energy (\cref{sec:results-hbr}), and the same lifting makes the non-logarithmic part of the virtual corrections unsuppressed (\cref{sec:TGC-hard-collinear}). Since $\LO^{(6)}$ is itself mass suppressed, these contributions remain small compared with the SM cross section, but they can be of order one relative to $\LO^{(6)}$.

\subsection{Loops with the operator insertion: \texorpdfstring{$\dNPEW$}{delta NP EW}}
\label{sec:soft-collinear}
We now come to the main difference with respect to Ref.~\cite{ElFaham:2024egs}. In that study, $\dNPEW$ vanished for two reasons. Four-fermion vertices contain no gauge boson, so they
induce no soft or collinear singularity and $\dNPEW$ has no logarithms of IR origin. Logarithms of UV origin could arise
only from the renormalisation of the top-quark mass by four-fermion operators, but the helicity configurations of $\MzSM$
that depend on $m_t$ are mass suppressed. Hence $\lim_{M_W^2/s\to0}\MoNP=\MzNP\,\dSMEW$, and the DP algorithm applied to $\MzNP$ gave the
complete EWSL. The argument for the UV logarithms generalises to the operators
of this work, whereas the one for the IR logarithms does not and we explain the reasons in the following.

The operators of this work induce
vertices with the same external fields as the SM vertices that generate the EWSL of IR origin. $O_W$ modifies the
$WW\gamma$ and $WWZ$ vertices. The current operators (we write the quark operators; the lepton operators act in the same way on the muon) shift the $q\bar qZ$ couplings and, for $O^{(3)}_{\varphi q}$ and
$O^{(3)}_{\varphi Q}$, the $q\bar q'W$ coupling, and they add vertices of the quark current with one or two Goldstone
bosons, possibly together with a gauge boson. In the NP loops on top of $\MzSM$, the dimension-six vertex can therefore be
the one at which a soft or collinear gauge boson is attached to an external leg, and, unlike for four-fermion operators,
IR logarithms in $\dNPEW$ cannot be excluded a priori. In the following we show that, at the accuracy \eqref{eq:notes-3.5},
both the IR and the UV logarithms in $\dNPEW$ can be neglected.
\begin{figure}[ht]
  \centering
  \begin{tikzpicture}[line width=0.8pt,
      fer/.style={postaction={decorate},decoration={markings,mark=at position 0.55 with {\arrow{latex}}}},
      ferin/.style={postaction={decorate},decoration={markings,mark=at position 0.3 with {\arrow{latex}}}},
      bos/.style={decorate,decoration={snake,amplitude=1.1pt,segment length=4.5pt}},
      soft/.style={bos,blue!70!black},
      cur/.style={circle,draw,fill=white,line width=0.7pt,inner sep=0pt,minimum size=8.5pt,path picture={\draw[line width=0.7pt] (path picture bounding box.south west) -- (path picture bounding box.north east) (path picture bounding box.north west) -- (path picture bounding box.south east);}},
      tgc/.style={rectangle,fill=black,inner sep=0pt,minimum size=7.5pt},
      lab/.style={font=\small}]
    \foreach \x/\blob/\amp/\name in {0/black/\MzNP/(a), 4.6/white/\MzSM/(b), 9.2/white/\MzSM/(c)} {
      \begin{scope}[xshift=\x cm]
        \draw[ferin] (-1.4,0.9) -- (-0.27,0.17);
        \draw[fer] (-0.27,-0.17) -- (-1.4,-0.9);
        \draw[bos] (0.27,0.17) -- (1.4,0.9);
        \draw[bos] (0.27,-0.17) -- (1.4,-0.9);
        \draw[soft] (-0.722,0.462) .. controls (-0.35,1.4) and (0.35,1.4) .. (0.722,0.462);
        \filldraw[fill=\blob] (0,0) circle (0.32);
        \node[lab,left] at (-1.4,0.9) {$q$};
        \node[lab,left] at (-1.4,-0.9) {$\bar q$};
        \node[lab,right] at (1.4,0.9) {$V$};
        \node[lab,right] at (1.4,-0.9) {$V$};
        \node[lab] at (0,-0.68) {$\amp$};
        \node[lab] at (0,-1.35) {\name};
      \end{scope}
    }
    \node[tgc] at (5.322,0.462) {};
    \node[cur] at (8.478,0.462) {};
  \end{tikzpicture}
  \caption{Schematic one-loop EW corrections to $q\bar q\to VV$ with a single dimension-six insertion; the blue line is a
  gauge boson that is soft or collinear to one of the legs. (a)~The insertion sits in the hard subamplitude, which is the SMEFT Born amplitude
  $\MzNP$ (black blob), and the soft or collinear boson couples through SM vertices (case (1) in the text): these logarithms are given by
  $\MzNP\,\dSMEW$, the first term of \cref{eq:LANP}. (b, c)~The hard subamplitude is the SM Born amplitude $\MzSM$ (white blob), and the
  operator sits in the vertex at which the soft or collinear boson is emitted, with the markers of \cref{fig:born} (black square for $O_W$, crossed circle for a current operator): the
  triple-gauge vertex for $O_W$ (b) or a fermion vertex for a current operator (c) (cases (2) and (3) in the text). These
  logarithms belong to $\MzSM\,\dNPEW$, the second term of \cref{eq:LANP}.}
  \label{fig:regions}
\end{figure}
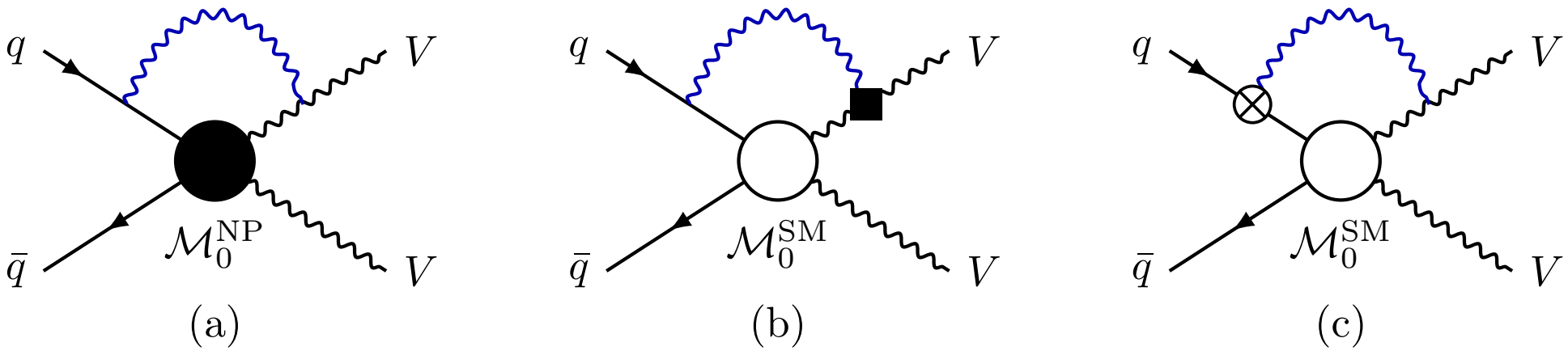

\paragraph{Logarithms of IR origin.}
The large logarithms of a one-loop diagram arise from the regions of the loop momentum in which the exchanged gauge boson
is soft or collinear to an external leg, whereas the hard region gives no large logarithm.
We classify the one-loop diagrams with a single insertion according to where
the operator sits with respect to these regions: (1)~\emph{in the hard subamplitude}, (2)~\emph{in a collinear splitting on an external leg}, or (3)~\emph{in a soft-emission vertex}.
Case (1) corresponds to panel (a) of \cref{fig:regions}, whilst cases (2) and (3), in which the operator modifies a vertex
where the soft or collinear boson is emitted, correspond to panels (b) and (c).
In case (1), the momenta that flow through the operator are hard, and the soft or
collinear boson couples through SM vertices. The associated  logarithms are those of $\dSMEW$ acting on $\MzNP$, the first term of \cref{eq:LANP}. If instead the loop momentum through the operator is hard and no soft or collinear enhancement is present, the EFT vertex probes $s$ but no large logarithm arises; these terms belong to the non-logarithmic part of the correction that we neglect.
  
The cases (2) and (3) give the IR logarithms of $\MzSM\,\dNPEW$, the second term of \cref{eq:LANP}. To estimate their size,
consider the vertex at which the soft or collinear gauge boson is emitted, and denote by $V_{\rm SM}$ and $V_{\rm NP}$ the
Feynman rules of this vertex in the SM and with the dimension-six insertion, respectively. By dimensional analysis,
$V_{\rm NP}/V_{\rm SM}$ is $C_i/\Lambda^2$ times a quantity of mass dimension two, built from $v$ and from the momenta of
the lines that meet at the vertex; by Lorentz invariance, once the polarisations are summed over, the momenta enter through their scalar products (\cref{sec:TGC-hard-collinear}). In the hard
region these scalar products are of order $s$. In the soft and collinear regions, which generate the logarithms, they are
small even though the energies are of order $\sqrt s$: they are the squared masses of the lines and the virtuality $\Delta$ of the
internal line, whose inverse, the propagator, generates the logarithm. 
The extra factor can thus be of two types. If it is $\Delta$, it cancels the
propagator: schematically, the integral $\int{\rm d}\Delta/\Delta$, which gives the logarithm, becomes $\int{\rm d}\Delta$,
dominated by $\Delta\sim s$, so that the term has no soft or collinear enhancement and belongs to the non-logarithmic hard
corrections. If it is of order $M^2$, the logarithm survives, but with a coefficient suppressed by
$M^2/\Lambda^2$ relative to the SM one.
Schematically,
\begin{equation}
  \frac{V_{\rm NP}}{V_{\rm SM}}\sim\frac{C_i\,M^2}{\Lambda^2}\quad\text{(soft or collinear region)},\qquad
  \frac{V_{\rm NP}}{V_{\rm SM}}\sim\frac{C_i\,s}{\Lambda^2}\quad\text{(hard region)},
  \label{eq:region-counting}
\end{equation}
where coupling factors are omitted. For example, the triple-gauge vertex of $O_W$ contains three powers of the momenta,
against one in the SM vertex, so that $V_{O_W}/V_{\rm SM}\sim C_W\,p^2/(g\Lambda^2)$, with $p^2$ one of the scalar
products above. For the current operators, the shift of the $q\bar qV$ couplings does
not depend on the momenta at all, $V_{\rm NP}/V_{\rm SM}=\delta g_f/g_f\sim C_i\,v^2/\Lambda^2$, whilst their vertices with
Goldstone bosons, which are responsible for the growth with energy, give no soft or collinear logarithm
(\cref{sec:current-operator-collinear-check}). External longitudinal gauge bosons, whose polarisation vectors grow as $E/M$,
are treated through the corresponding Goldstone bosons, for which the same counting holds.

The growth with energy of a dimension-six insertion can therefore arise only in the hard region, i.e.\ in case (1), whilst
the IR logarithms of cases (2) and (3) are at most those of the SM multiplied by $C_i\,M^2/\Lambda^2$:
\begin{equation}
  \MzSM\,\dNPEW\Big|_{\rm IR}\sim\alpha\,\frac{C_i\,M^2}{\Lambda^2}\log^k\frac{s}{M^2}\;\MzSM\,,\qquad k=1,2\,.
  \label{eq:dNP-IR}
\end{equation}
In the squared amplitudes, \cref{eq:notes-2.2,eq:NLO8}, this term contributes to $\NLO^{(6)}_2$ and $\NLO^{(8)}_2$ through
\begin{equation}
  \begin{gathered}
  \frac{2\,{\rm Re}\big[\MzSM\big(\MzSM\,\dNPEW\big)^*\big]}{\LO}\sim\alpha\,\frac{C_i\,M^2}{\Lambda^2}\log^k\frac{s}{M^2}\,,\\
  \frac{2\,{\rm Re}\big[\MzNP\big(\MzSM\,\dNPEW\big)^*\big]}{\LO}\sim\alpha\,\frac{C_i\,s}{\Lambda^2}\,\frac{C_i\,M^2}{\Lambda^2}\log^k\frac{s}{M^2}\,,
  \end{gathered}
  \label{eq:dNP-IR-xsec}
\end{equation}
respectively, where we used $\MzNP\sim(C_i\,s/\Lambda^2)\,\MzSM$ for the SMEFT amplitudes that are not mass suppressed.
Both terms are suppressed by $M^2/s$ with respect to the corresponding terms of \cref{eq:notes-3.5}, and can be neglected
at our accuracy. 

The operators of this work, unlike the ones of Ref.~\mbox{\cite{ElFaham:2024egs}}, modify the vertices at which a soft or collinear boson is emitted. We have therefore checked \cref{eq:dNP-IR}
explicitly for $O_W$ and for the current operators (\cref{app:validation}). For $O_W$, the coefficient of the
collinear logarithm in the splitting $W^\ast\to WV$ and the eikonal factor of an external $W$ boson are modified only by
terms proportional to the squared gauge-boson masses, whilst the energy-growing part of the splitting is a constant without logarithm, which belongs to the hard process. For the current operators, the logarithms are those of the SM with the shifted gauge coupling, a relative change of order $v^2/\Lambda^2$. The logic, results and limits of the checks are summarised at the beginning of \mbox{\cref{app:validation}}.

We stress that the conclusion is valid formally at the accuracy \eqref{eq:notes-3.5}, i.e.\ amplitude by amplitude for the
SMEFT amplitudes that scale as \cref{eq:masssupprSMEFT}. For a mass-suppressed SMEFT amplitude, for instance
$\MzNP\sim(v^2/\Lambda^2)\,\MzSM$, the term of \cref{eq:dNP-IR} is of the same order as $\MzNP\,\dSMEW$, and the DP
algorithm applied to $\MzNP$ does not give the complete EWSL. Such terms are beyond \cref{eq:notes-3.5} by construction
(\cref{sec:rge}). This agrees with Ref.~\cite{ElFaham:2024egs}, which pointed out that the DP algorithm is not expected to apply to mass-suppressed SMEFT amplitudes and showed, for the chromomagnetic operator in $q\bar q\to t\bar t$, that it can miss part of the EWSL.

\paragraph{Logarithms of UV origin.}
The UV logarithms in $\dNPEW$ arise from the ${\cal O}(\alpha/\Lambda^2)$ contributions of the dimension-six operators to
the renormalisation of the SM parameters on which $\MzSM$ depends. In Ref.~\cite{ElFaham:2024egs} only the top-quark mass
was involved; here, in principle, all the parameters of $\MzSM$ are. For any operator, these contributions are suppressed
by a squared mass over $\Lambda^2$, for the following reason. The counterterms of the SM parameters are constants: they
are fixed by the UV poles alone ($\overline{\rm MS}$) or by renormalisation conditions at momenta of order $M_W$ or below
(on-shell masses, $G_\mu$ scheme), and they are insensitive to the energy of the process, which enters $\delta_{\rm PR}$ only
through the choice $\mu^2=s$ in the logarithms. At ${\cal O}(\Lambda^{-2})$, a relative counterterm such as $\delta g/g$ or
$\delta M_W^2/M_W^2$ is dimensionless, so it must be $C_i/\Lambda^2$ times a quantity of mass dimension two, and this
quantity can only be built from the masses of the theory. In the $\overline{\rm MS}$ scheme, the only dimensionful
parameter of the unbroken theory is the Higgs mass parameter, which gives terms proportional to
$m_H^2/\Lambda^2$~\cite{Jenkins:2013zja}; in the on-shell and $G_\mu$
schemes, any combination $M^2$ of the EW masses can appear, including terms with inverse powers of $M_H$ from tadpoles (see e.g.\ Ref.~\cite{Biekotter:2026dlb}). UV divergences proportional to $C_i\,p^2/\Lambda^2$, with $p$
an external momentum, do arise, but they have the structure of dimension-six operators: they renormalise the Wilson
coefficients, not the SM parameters (see below). Hence
\begin{equation}
  \MzSM\,\dNPEW\Big|_{\rm UV}\sim\alpha\,\frac{C_i\,M^2}{\Lambda^2}\log\frac{s}{M^2}\;\MzSM\,,
  \label{eq:dNP-UV}
\end{equation}
which has the same mass suppression as \cref{eq:dNP-IR}: in $\NLO^{(6)}_2$ it gives terms of relative order
$\alpha\,(C_i\,M^2/\Lambda^2)\log(s/M^2)$, suppressed by $M^2/s$ with respect to \cref{eq:notes-3.5}. The renormalisation of the
Wilson coefficients, which also arises from loops that contain the operator, multiplies $\MzNP$; it has been discussed in
\cref{sec:ewc}, and it vanishes for $\mu_{\rm EFT}\simeq\sqrt s$.

\section{Processes, operators and helicity amplitudes}
\label{sec:operators-v2}
In \cref{sec:theo} we have shown that, at the accuracy \eqref{eq:notes-3.5}, the EWSL of the SMEFT contributions are
given by the DP algorithm applied to the SMEFT Born amplitudes, i.e.\ by \cref{eq:notes-2.2,eq:NLO8} with the one-loop
amplitudes of \cref{eq:LASM,eq:LANP} and $\dNPEW$ neglected, and that only Born amplitudes that are not mass suppressed,
in the sense of \cref{eq:masssupprSMEFT,eq:masssupprSMEFTbc}, contribute at this accuracy. In this section we justify
the choice of the operators made in \cref{sec:intro}, i.e.\ the current operators and the triple-gauge operator $O_W$ of
\cref{eq:OW,eq:Ocurrent}, and we determine in which helicity configurations their EWSL are within the accuracy \eqref{eq:notes-3.5}. To this
end, we have investigated all the dimension-six operators that contribute to our processes at tree level, and for each of
them we have determined the high-energy scaling of the helicity amplitudes, both for the process itself and for the
SU(2)-rotated processes that enter through the non-diagonal terms of the DP algorithm. Only the current operators and
$O_W$ have EWSL of the order of \cref{eq:notes-3.5}: all the other operators give mass-suppressed contributions, with the
single exception of the gluon-fusion contribution of $O_{\varphi G}$, which has no SM counterpart at tree level and which
we will not consider.

\subsection{Processes and operators}
\label{sec:proc-op-v2}
\begin{figure}[ht]
  \centering
  \begin{tikzpicture}[line width=0.8pt,
      fer/.style={postaction={decorate},decoration={markings,mark=at position 0.55 with {\arrow{latex}}}},
      bos/.style={decorate,decoration={snake,amplitude=1.1pt,segment length=4.5pt}},
      cur/.style={circle,draw,fill=white,line width=0.7pt,inner sep=0pt,minimum size=8.5pt,path picture={\draw[line width=0.7pt] (path picture bounding box.south west) -- (path picture bounding box.north east) (path picture bounding box.north west) -- (path picture bounding box.south east);}},
      tgc/.style={rectangle,fill=black,inner sep=0pt,minimum size=7.5pt},
      lab/.style={font=\small}]
    \node[lab] at (5.2,1.55) {$q\bar q\to W^+W^-$};
    \begin{scope}[xshift=2.6cm]
      \coordinate (A) at (-0.5,0); \coordinate (B) at (0.5,0);
      \draw[fer] (-1.4,0.9) -- (A); \draw[fer] (A) -- (-1.4,-0.9);
      \draw[bos] (A) -- (B); \draw[bos] (B) -- (1.4,0.9); \draw[bos] (B) -- (1.4,-0.9);
      \node[lab,left] at (-1.4,0.9) {$q$}; \node[lab,left] at (-1.4,-0.9) {$\bar q$};
      \node[lab,above] at (0,0.1) {$\gamma,Z$};
      \node[lab,right] at (1.4,0.9) {$W^+$}; \node[lab,right] at (1.4,-0.9) {$W^-$};
      \node[cur] at (A) {}; \node[tgc] at (B) {};
      \node[lab] at (0,-1.35) {(a)};
    \end{scope}
    \begin{scope}[xshift=7.8cm]
      \coordinate (A) at (0,0.55); \coordinate (B) at (0,-0.55);
      \draw[fer] (-1.4,0.9) -- (A); \draw[fer] (A) -- (B); \draw[fer] (B) -- (-1.4,-0.9);
      \draw[bos] (A) -- (1.4,0.9); \draw[bos] (B) -- (1.4,-0.9);
      \node[lab,left] at (-1.4,0.9) {$q$}; \node[lab,left] at (-1.4,-0.9) {$\bar q$};
      \node[lab,right] at (0.05,0) {$q'$};
      \node[lab,right] at (1.4,0.9) {$W^\pm$}; \node[lab,right] at (1.4,-0.9) {$W^\mp$};
      \node[cur] at (A) {}; \node[cur] at (B) {};
      \node[lab] at (0,-1.35) {(b)};
    \end{scope}
    \node[lab] at (5.2,-2.15) {$q\bar q'\to W^\pm Z$};
    \begin{scope}[yshift=-3.7cm]
      \begin{scope}[xshift=0cm]
        \coordinate (A) at (-0.5,0); \coordinate (B) at (0.5,0);
        \draw[fer] (-1.4,0.9) -- (A); \draw[fer] (A) -- (-1.4,-0.9);
        \draw[bos] (A) -- (B); \draw[bos] (B) -- (1.4,0.9); \draw[bos] (B) -- (1.4,-0.9);
        \node[lab,left] at (-1.4,0.9) {$q$}; \node[lab,left] at (-1.4,-0.9) {$\bar q'$};
        \node[lab,above] at (0,0.1) {$W$};
        \node[lab,right] at (1.4,0.9) {$W^\pm$}; \node[lab,right] at (1.4,-0.9) {$Z$};
        \node[cur] at (A) {}; \node[tgc] at (B) {};
        \node[lab] at (0,-1.35) {(c)};
      \end{scope}
      \begin{scope}[xshift=5.2cm]
        \coordinate (A) at (0,0.55); \coordinate (B) at (0,-0.55);
        \draw[fer] (-1.4,0.9) -- (A); \draw[fer] (A) -- (B); \draw[fer] (B) -- (-1.4,-0.9);
        \draw[bos] (A) -- (1.4,0.9); \draw[bos] (B) -- (1.4,-0.9);
        \node[lab,left] at (-1.4,0.9) {$q$}; \node[lab,left] at (-1.4,-0.9) {$\bar q'$};
        \node[lab,right] at (0.05,0) {$q$};
        \node[lab,right] at (1.4,0.9) {$Z$}; \node[lab,right] at (1.4,-0.9) {$W^\pm$};
        \node[cur] at (A) {}; \node[cur] at (B) {};
        \node[lab] at (0,-1.35) {(d)};
      \end{scope}
      \begin{scope}[xshift=10.4cm]
        \coordinate (A) at (0,0.55); \coordinate (B) at (0,-0.55);
        \draw[fer] (-1.4,0.9) -- (A); \draw[fer] (A) -- (B); \draw[fer] (B) -- (-1.4,-0.9);
        \draw[bos] (A) -- (1.4,0.9); \draw[bos] (B) -- (1.4,-0.9);
        \node[lab,left] at (-1.4,0.9) {$q$}; \node[lab,left] at (-1.4,-0.9) {$\bar q'$};
        \node[lab,right] at (0.05,0) {$q'$};
        \node[lab,right] at (1.4,0.9) {$W^\pm$}; \node[lab,right] at (1.4,-0.9) {$Z$};
        \node[cur] at (A) {}; \node[cur] at (B) {};
        \node[lab] at (0,-1.35) {(e)};
      \end{scope}
    \end{scope}
  \end{tikzpicture}
  \caption{Tree-level diagrams of (a, b) $q\bar q\to W^+W^-$ and (c--e) $q\bar q'\to W^\pm Z$, where $q'$ is the SU(2)
  partner of $q$. Crossed circles mark the vertices at which a current operator enters, by shifting the $Z$ coupling or,
  for the triplet operators $O^{(3)}_{\varphi q}$, $O^{(3)}_{\varphi Q}$ and $O^{(3)}_{\varphi l_2}$, also the $W$
  coupling; black squares mark the triple-gauge vertex modified by $O_W$. Each dimension-six amplitude contains a single
  insertion, at one of the marked vertices. For longitudinal gauge bosons, described by Goldstone bosons, the current
  operators also add contact interactions of the fermion current with one or two Goldstone bosons
  (\cref{sec:soft-collinear}).}
  \label{fig:born}
\end{figure}
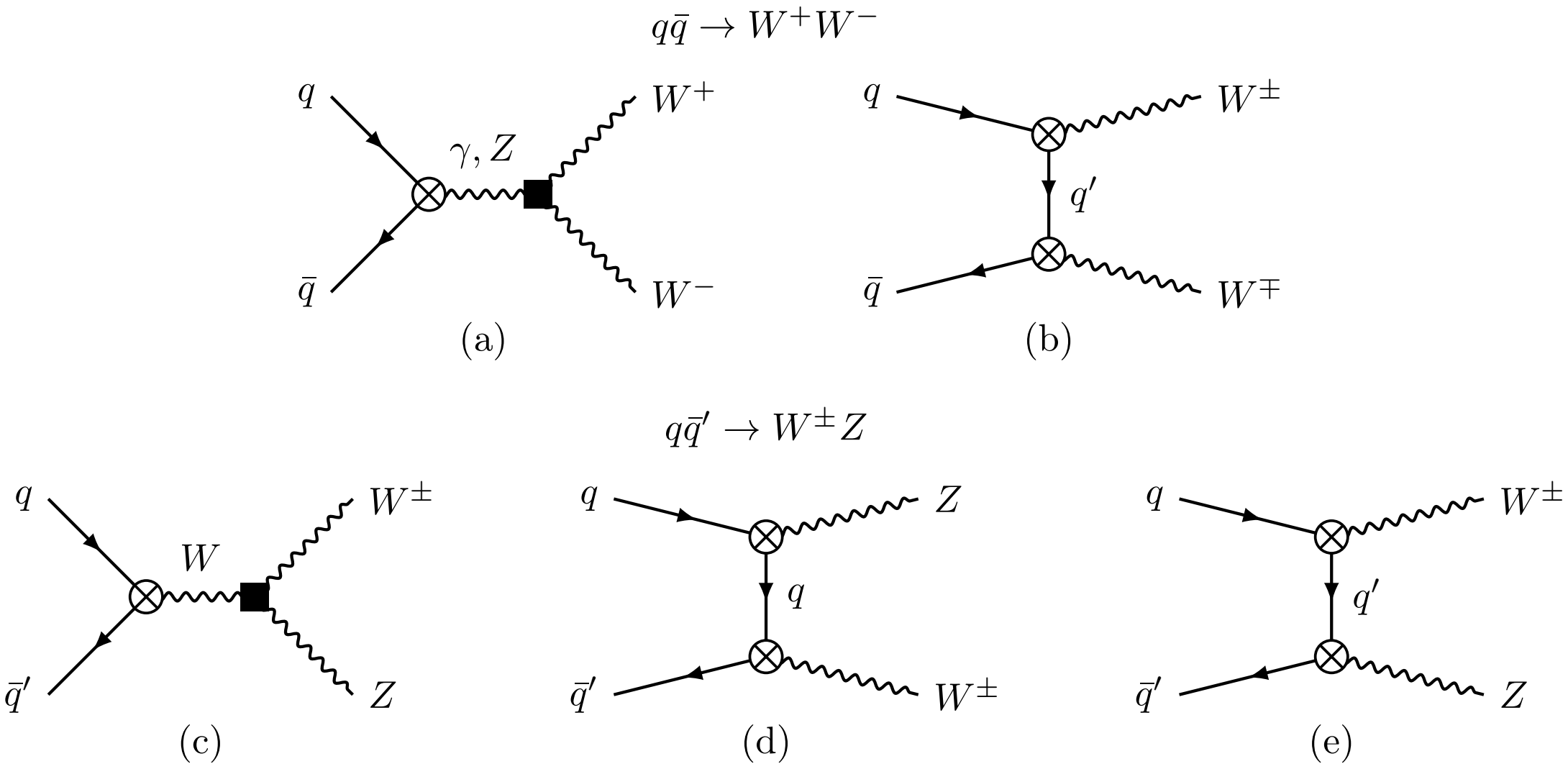

\paragraph{Processes.}
\Cref{fig:born} shows the tree-level diagrams: for $q\bar q\to W^+W^-$, with $q=u$, $d$, $s$, $c$, $b$, the $s$-channel exchange
of a photon or of a $Z$ boson and the $t$-channel exchange of a quark, the top quark for $b\bar b\to W^+W^-$; for
$q\bar q'\to W^\pm Z$, the $s$-channel exchange of a $W$ boson and the $t$- and $u$-channel exchange of a quark. The process
$\mu^+\mu^-\to W^+W^-$ has the diagrams of $d\bar d\to W^+W^-$, with a muon neutrino in the $t$ channel. At the muon
collider we consider only this annihilation process, whose partonic energy is the collider energy up to initial-state
radiation, so that $m_{WW}\simeq\sqrt s$, and not the production of $W^+W^-$ pairs through vector-boson fusion. 

\paragraph{Operators.}
In \cref{eq:Ocurrent}, $q$ denotes the left-handed quark doublets and $u$ the right-handed up-type quarks of the first two generations, and $d$ the right-handed down-type quarks of all three generations. $O^{(1)}_{\varphi Q}$ and $O^{(3)}_{\varphi Q}$ are defined as $O^{(1)}_{\varphi q}$ and $O^{(3)}_{\varphi q}$ with the third-generation doublet $Q$, and $O^{(1)}_{\varphi l_2}$, $O^{(3)}_{\varphi l_2}$ and $O_{\varphi\mu}$ as $O^{(1)}_{\varphi q}$, $O^{(3)}_{\varphi q}$ and $O_{\varphi d}$ with the second-generation lepton doublet $l_2$ and the right-handed muon. We follow the conventions, including the sign convention of the covariant derivative, and the flavour assumptions of the SMEFT@NLO model~\cite{Degrande:2020evl}. The fermion sector has a
$U(2)_q\times U(2)_u\times U(3)_d\times[U(1)_l\times U(1)_e]^3$ flavour symmetry: the current operators of the first two
quark generations have common coefficients, the third-generation doublet $Q$ has its own operators
$O^{(1)}_{\varphi Q}$ and $O^{(3)}_{\varphi Q}$, $O_{\varphi d}$ acts on the right-handed down-type quarks of all three
generations, including the $b$ quark, and the lepton operators are flavour diagonal, with independent coefficients for
each generation. All fermions are massless except the top quark, the CKM matrix is the unit matrix, and CP is conserved.
In the operators that multiply SM terms by the Higgs bilinear, such as $O_{\varphi G}$, $O_{\varphi W}$ and
$O_{\varphi B}$, $\varphi^\dagger\varphi$ is replaced by $\varphi^\dagger\varphi-v^2/2$, so that these operators do not
modify the dimension-four Lagrangian after EW symmetry breaking. 

The EW input parameters are $G_F$, $M_Z$ and $M_W$, and
the independent coefficients of the current operators with left-handed quarks are
\begin{equation} 
c^{(-)}_{\varphi f}\equiv C^{(1)}_{\varphi f}-C^{(3)}_{\varphi f}\,,\qquad c^{(3)}_{\varphi f}\equiv C^{(3)}_{\varphi f}\,,\qquad f=q,Q\,, 
\label{eq:coeffs-smeftatnlo} 
\end{equation} 
whilst $c_{tZ}\equiv c_wC_{tW}-s_wC_{tB}$
replaces $C_{tB}$. 
Among the dimension-six operators of the Warsaw basis allowed by
these assumptions, those that contribute at tree level to $q\bar q\to W^+W^-$, $q\bar q'\to W^\pm Z$ and
$\mu^+\mu^-\to W^+W^-$ are the following:
\begin{itemize}
\item the triple-gauge operator $O_W$, \cref{eq:OW}, which modifies the $WW\gamma$ and $WWZ$ vertices;
\item the current operators, \cref{eq:Ocurrent}, i.e.\ $O^{(1)}_{\varphi q}$, $O^{(3)}_{\varphi q}$, $O_{\varphi u}$,
  $O_{\varphi d}$, $O^{(1)}_{\varphi Q}$ and $O^{(3)}_{\varphi Q}$ at the LHC and $O^{(1)}_{\varphi l_2}$,
  $O^{(3)}_{\varphi l_2}$ and $O_{\varphi\mu}$ at the muon collider, which shift the couplings of the $Z$ boson and, for
  $O^{(3)}_{\varphi q}$, $O^{(3)}_{\varphi Q}$ and $O^{(3)}_{\varphi l_2}$, of the $W$ boson to the fermions, and which
  contain contact interactions of the fermion current with one or two Goldstone bosons;
\item $O_{\varphi WB}$ and $O_{\varphi D}$, which modify the couplings of the gauge bosons through the kinetic mixing of the
  $W^3$ and $B$ bosons and through the mass of the $Z$ boson;
\item $O^{(3)}_{\varphi l_1}$, $O^{(3)}_{\varphi l_2}$ and the four-lepton operator
  $O_{ll}=(\bar l_1\gamma_\mu l_2)(\bar l_2\gamma^\mu l_1)$, which enter through the value of the Fermi constant;
  $O^{(3)}_{\varphi l_2}$ therefore appears twice in this list: at the muon collider it enters both directly, as one of
  the current operators above, and through $G_F$, whilst at the LHC it enters only through $G_F$;
\item $O_{tW}$, through the exchange of the top quark in $b\bar b\to W^+W^-$;
\item $O_{\varphi G}$, through $gg\to H^\ast\to W^+W^-$.
\end{itemize}
\Cref{tab:ops-summary-v2} summarises the high-energy scaling of their helicity amplitudes, in our processes and in the other LHC channels that enter their EWSL through the non-diagonal terms (\cref{tab:nondiag-v2}); $Z\gamma$, in which no operator gives energy growth, is discussed below.
\begin{table}[ht]
\centering\small
\renewcommand{\arraystretch}{1.15}
\begin{tabular}{@{}l ccc cccc@{}}
\toprule
 & \multicolumn{3}{c}{this work} & \multicolumn{4}{c}{other channels (LHC)}\\
\cmidrule(lr){2-4}\cmidrule(l){5-8}
Operator & $WW$ & $WZ$ & $\mu\mu\to WW$ & $W\gamma$ & $ZZ$ & $ZH$ & $WH$\\
\midrule
$O_W$                 & \gS & \gS & \gS & \gS & \gN & \gN & \gN\\
$O_{\varphi WB}$      & \gH & \gH & \gH & \gH & \gO & \gH & \gN\\
$O_{\varphi D}$       & \gO & \gO & \gO & \gO & \gO & \gO & \gO\\
$O_{\varphi G}$       & \gS & \gN & \gN & \gN & \gS & \gN & \gN\\
$O_{\varphi W}$       & \gN & \gN & \gN & \gN & \gN & \gH & \gH\\
$O_{\varphi B}$       & \gN & \gN & \gN & \gN & \gN & \gH & \gN\\
$O_{\varphi\Box}$     & \gN & \gN & \gN & \gN & \gN & \gO & \gO\\
$O_{\varphi}$         & \gN & \gN & \gN & \gN & \gN & \gN & \gN\\
\midrule
$O^{(3)}_{\varphi l_1}$, $O_{ll}$ & \gO & \gO & \gO & \gO & \gO & \gO & \gO\\
$O^{(3)}_{\varphi l_2}$ & \gO & \gO & \gS$^{\,b}$ & \gO & \gO & \gO & \gO\\
$O^{(1)}_{\varphi l_2}$, $O_{\varphi\mu}$ & \gN & \gN & \gS & \gN & \gN & \gN & \gN\\
$O^{(3)}_{\varphi l_3}$, $O^{(1)}_{\varphi l_{1,3}}$, $O_{\varphi e}$, $O_{\varphi\tau}$ & \gN & \gN & \gN & \gN & \gN & \gN & \gN\\
\midrule
$O^{(1)}_{\varphi q}$ & \gS & \gO & \gN & \gN & \gO & \gS & \gN\\
$O^{(3)}_{\varphi q}$ & \gS & \gS & \gN & \gO & \gO & \gS & \gS\\
$O_{\varphi u}$, $O_{\varphi d}$ & \gS & \gN & \gN & \gN & \gO & \gS & \gN\\
$O^{(1)}_{\varphi Q}$ & \gS & \gN & \gN & \gN & \gO & \gS & \gN\\
$O^{(3)}_{\varphi Q}$ & \gS$^{\,a}$ & \gN & \gN & \gN & \gO & \gS & \gN\\
\midrule
$O_{tW}$              & \gH & \gN & \gN & \gN & \gN & \gN & \gN\\
$O_{tB}$              & \gN & \gN & \gN & \gN & \gN & \gN & \gN\\
$O_{t\varphi}$, $O_{\varphi t}$ & \gN & \gN & \gN & \gN & \gN & \gN & \gN\\
\bottomrule
\end{tabular}
\caption{Tree-level contributions of dimension-six operators (Warsaw basis) to diboson and Higgs-associated
production at the LHC and, in the column $\mu\mu\to WW$, to $\mu^+\mu^-\to W^+W^-$ at a muon collider. The columns $W\gamma$, $ZZ$, $ZH$ and $WH$ are SU(2)-rotated processes, which enter the EWSL of our LHC processes through the non-diagonal terms (\cref{tab:nondiag-v2}). \gS: $\LO^{(8)}$
grows as $s^2$, i.e.\ the amplitude grows as $s/\Lambda^2$; \gH: it grows more slowly; \gO: the operator contributes
without energy growth; \gN: no tree-level contribution. The entries \gS ~of $O_{\varphi G}$ come from gluon fusion, $gg\to H^\ast\to W^+W^-$ and $ZZ$, without an SM counterpart at tree level. $^a$\,For the Warsaw operator. Along the input
$c^{(3)}_{\varphi Q}$ alone ($C^{(1)}_{\varphi Q}=C^{(3)}_{\varphi Q}$) the growth in $b\bar b\to W^+W^-$ cancels and the
entry is \gO. $^b$\,In addition to the direct contribution, $O^{(3)}_{\varphi l_2}$ enters through $G_F$, as in the
other channels.}
\label{tab:ops-summary-v2}
\end{table}
The right-handed charged-current operator $O_{\varphi ud}$  of the light quarks is forbidden by the $U(2)_u\times U(3)_d$ flavour symmetry.\footnote{Without this assumption, it
would enter $W^\pm Z$ production with an amplitude that grows as $s/\Lambda^2$, but only at ${\cal O}(\Lambda^{-4})$,
since it does not interfere with the SM for massless quarks.} 
With the replacement
$\varphi^\dagger\varphi\to\varphi^\dagger\varphi-v^2/2$, $O_{\varphi W}$ and
$O_{\varphi B}$ couple the gauge bosons only to the physical Higgs boson and to pairs of Goldstone bosons, so that they
do not enter $W^+W^-$ and $W^\pm Z$ production at tree level, and neither do $O_{\varphi\Box}$ and $O_\varphi$. Apart from
$O_{\varphi G}$, none of the operators above couples to gluons, so that our processes are of purely EW origin at tree
level also in the SMEFT, \cref{eq:noQCD}. We do not consider the other diboson processes. In $ZZ$, $Z\gamma$ and $\gamma\gamma$ production through $q\bar q$ annihilation, no operator gives at ${\cal O}(\Lambda^{-2})$ an amplitude that grows as $s/\Lambda^2$: $O_W$ does not enter, since neutral triple-gauge couplings first arise at dimension eight, and the amplitudes of the current operators grow only through their contact interaction with two Goldstone bosons, i.e.\ with two longitudinal gauge bosons, which $Z\gamma$ and $\gamma\gamma$ production do not have; in $ZZ$ production this interaction, antisymmetric in the two Goldstone fields, vanishes. The SMEFT contributions to these processes are therefore mass suppressed, apart from $gg\to H^\ast\to ZZ$ through $O_{\varphi G}$, which we do not consider, as $gg\to H^\ast\to W^+W^-$; the same holds for $\mu^+\mu^-\to ZZ$, $Z\gamma$ and $\gamma\gamma$, without this exception. $W^\pm\gamma$ production, instead, receives a contribution of $O_W$ that grows as $s/\Lambda^2$, but we do not study it here: within our accuracy only the square of $O_W$ would contribute to it, since the current operators do not grow there (\cref{tab:ops-summary-v2}), and we leave it to future work. 

The tables and the discussion of this section refer to the Warsaw coefficients, whilst our numerical results use the
independent coefficients $c^{(-)}_{\varphi q}$ and $c^{(3)}_{\varphi q}$ of \cref{eq:coeffs-smeftatnlo}. Switching on $c^{(3)}_{\varphi q}$ alone corresponds to $C^{(1)}_{\varphi q}=C^{(3)}_{\varphi q}$, along which the growing amplitude of $d\bar d\to W^+W^-$, proportional to $C^{(1)}_{\varphi q}-C^{(3)}_{\varphi q}$, vanishes; in $W^+W^-$ production $c^{(3)}_{\varphi q}$ then grows only through $u\bar u$ annihilation. The same holds for $c^{(3)}_{\varphi Q}$, for which $b\bar b\to W^+W^-$ does not grow at all. 

\subsection{Validity criterion and helicity amplitudes}
\label{sec:helicity-v2}
\begin{table}[ht]
\centering\small
\renewcommand{\arraystretch}{1.12}\setlength{\tabcolsep}{4.5pt}
\begin{tabular}{@{}ll cccc cccc c@{}}
\toprule
 & & \multicolumn{4}{c}{$q_L\bar q$} & \multicolumn{4}{c}{$q_R\bar q$} & \\
\cmidrule(lr){3-6}\cmidrule(lr){7-10}
 & & $(0,0)$ & $(0,\pm)$ & $(\pm,\pm)$ & $(\pm,\mp)$ & $(0,0)$ & $(0,\pm)$ & $(\pm,\pm)$ & $(\pm,\mp)$ & max\\
\midrule
SM & $\LO$ & $s^{0}$ & $s^{-1}$ & $s^{-2}$ & $s^{0}$ & $s^{0}$ & $s^{-1}$ & $s^{-2}$ & -- & $s^{0}$\\
\midrule
$O_W$ & $\LO^{(6)}$ & -- & $s^{0}$ & $s^{0}$ & -- & -- & $s^{-1}$ & $s^{-1}$ & -- & $s^{0}$\\
 & $\LO^{(8)}$ & -- & $\bm{s}$ & $\bm{s^{2}}$ & -- & -- & $s^{-1}$ & $s^{0}$ & -- & $\bm{s^{2}}$\\
\midrule
$O^{(1)}_{\varphi q}$, $O^{(1)}_{\varphi Q}$ & $\LO^{(6)}$ & $\bm{s}$ & $s^{0}$ & $s^{-1}$ & -- & -- & -- & -- & -- & $\bm{s}$\\
 & $\LO^{(8)}$ & $\bm{s^{2}}$ & $\bm{s}$ & $s^{0}$ & -- & -- & -- & -- & -- & $\bm{s^{2}}$\\
$O^{(3)}_{\varphi q}$, $O^{(3)}_{\varphi Q}$ & $\LO^{(6)}$ & $\bm{s}$ & $s^{0}$ & $s^{-1}$ & $s^{0}$ & -- & -- & -- & -- & $\bm{s}$\\
 & $\LO^{(8)}$ & $\bm{s^{2}}$ & $\bm{s}$ & $s^{0}$ & $s^{0}$ & -- & -- & -- & -- & $\bm{s^{2}}$\\
$O_{\varphi u}$, $O_{\varphi d}$ & $\LO^{(6)}$ & -- & -- & -- & -- & $\bm{s}$ & $s^{0}$ & $s^{-1}$ & -- & $\bm{s}$\\
 & $\LO^{(8)}$ & -- & -- & -- & -- & $\bm{s^{2}}$ & $\bm{s}$ & $s^{0}$ & -- & $\bm{s^{2}}$\\
\bottomrule
\end{tabular}
\caption{Leading power of $s$ at fixed scattering angle of the LO contributions in $q\bar q\to W^+W^-$, for each quark
chirality and helicity configuration $(\lambda_{W^+},\lambda_{W^-})$, where $(0,\pm)$ includes $(\pm,0)$:
$\LO=|\MzSM|^2$, $\LO^{(6)}=2\,{\rm Re}\big(\MzSM\,{\cal M}^{(0,6)}_i{}^*\big)$ and $\LO^{(8)}=|{\cal M}^{(0,6)}_i|^2$, with
the factors $C_i/\Lambda^2$ omitted (\cref{eq:notes-2.1,eq:notes-2.2,eq:NLO8}). Bold entries grow with energy; a dash
means that the amplitude vanishes at tree level. For the Born amplitudes of the process itself, the contributions within
the accuracy \eqref{eq:notes-3.5} are those with $\LO^{(6)}\propto s$ and $\LO^{(8)}\propto s^2$,
\cref{eq:hel-criterion-v2}; through the non-diagonal terms, $\EWSL^{(6)}$ can be within this accuracy in $(0,0)$ also
where $\LO^{(6)}$ does not grow. The entries are the same for $q=u$ and $q=d$. $O_{\varphi u}$ enters only for $q=u,c$,
$O_{\varphi d}$ for $q=d,s,b$, $O^{(1,3)}_{\varphi Q}$ only for $q=b$. For $q=d$, the table applies to $\mu^+\mu^-\to W^+W^-$, with
$O^{(1,3)}_{\varphi q}\to O^{(1,3)}_{\varphi l_2}$ and $O_{\varphi d}\to O_{\varphi\mu}$. The other operators of \cref{sec:proc-op-v2} give no contribution within this accuracy in fermion--antifermion annihilation (\cref{tab:ops-summary-v2}) and are discussed in \cref{sec:helicity-consequences-v2}.}
\label{tab:ww-hel-v2}
\end{table}

An SM helicity amplitude is not mass suppressed if it approaches a constant as $s$ grows, a SMEFT helicity amplitude
${\cal M}^{(0,6)}_i$ if it grows as $s$, \cref{eq:masssupprSMEFT}. We formulate this criterion in terms of the LO contributions of
\cref{eq:notes-2.2,eq:NLO8}, evaluated in a single helicity configuration. Since an SM amplitude never grows with energy
and a SMEFT amplitude grows at most as $s$, the interference $\LO^{(6)}$ scales as $s$ only if both $\MzSM$ and
${\cal M}^{(0,6)}_i$ are not mass suppressed, and the square $\LO^{(8)}$ scales as $s^2$ only if ${\cal M}^{(0,6)}_i$ is not
mass suppressed. Therefore, for the Born amplitudes of the process itself, the contributions to $\EWSL^{(4)}$, $\EWSL^{(6)}$ and
$\EWSL^{(8)}$ that are of the order of \cref{eq:notes-3.5} are those in the helicity configurations in which
\begin{equation}
  \LO\propto s^0\,,\qquad \LO^{(6)}\propto s\,,\qquad \LO^{(8)}\propto s^2\,,
  \label{eq:hel-criterion-v2}
\end{equation}
respectively. Any slower scaling signals a mass-suppressed amplitude, whose EWSL are beyond the accuracy 
\eqref{eq:notes-3.5}. Only $O_W$ and the current operators, i.e.\ $O^{(1,3)}_{\varphi q}$, $O_{\varphi u}$, $O_{\varphi d}$ and $O^{(1,3)}_{\varphi Q}$ at the LHC and $O^{(1,3)}_{\varphi l_2}$ and $O_{\varphi\mu}$ at the muon collider, give contributions within our accuracy in fermion--antifermion annihilation (\cref{tab:ops-summary-v2}), and hereafter we retain only these operators; the others are discussed in \cref{sec:helicity-consequences-v2}. The benchmark values of their coefficients used in our numerical results, and their motivation from global fits, are given in \cref{sec:results}. 

\begin{table}[ht]
\centering\small
\renewcommand{\arraystretch}{1.12}
\begin{tabular}{@{}ll cccc c@{}}
\toprule
 & & $(0,0)$ & $(0,\pm)$, $(\pm,0)$ & $(\pm,\pm)$ & $(\pm,\mp)$ & max\\
\midrule
SM & $\LO$ & $s^{0}$ & $s^{-1}$ & $s^{-2}$ & $s^{0}$ & $s^{0}$\\
\midrule
$O_W$ & $\LO^{(6)}$ & -- & $s^{0}$ & $s^{0}$ & -- & $s^{0}$\\
 & $\LO^{(8)}$ & -- & $\bm{s}$ & $\bm{s^{2}}$ & -- & $\bm{s^{2}}$\\
\midrule
$O^{(1)}_{\varphi q}$ & $\LO^{(6)}$ & $s^{-1}$ & $s^{-1}$ & $s^{-2}$ & $s^{0}$ & $s^{0}$\\
 & $\LO^{(8)}$ & $s^{-2}$ & $s^{-1}$ & $s^{-2}$ & $s^{0}$ & $s^{0}$\\
$O^{(3)}_{\varphi q}$ & $\LO^{(6)}$ & $\bm{s}$ & $s^{0}$ & $s^{-1}$ & $s^{0}$ & $\bm{s}$\\
 & $\LO^{(8)}$ & $\bm{s^{2}}$ & $\bm{s}$ & $s^{0}$ & $s^{0}$ & $\bm{s^{2}}$\\
\bottomrule
\end{tabular}
\caption{As \cref{tab:ww-hel-v2}, for $u_L\bar d\to W^+Z$ with $(\lambda_W,\lambda_Z)$. Right-handed quarks do not
contribute, and $O_{\varphi u}$, $O_{\varphi d}$ do not enter. The Born amplitude of $O^{(1)}_{\varphi q}$ does not grow, but its $\EWSL^{(6)}$
in $(0,0)$ is within the accuracy \eqref{eq:notes-3.5} through the non-diagonal terms; this contribution is odd under the exchange $t\leftrightarrow u$ of the Mandelstam variables and cancels in distributions that are symmetric under this exchange (\cref{sec:helicity-v2,sec:results-wz}).}
\label{tab:wz-hel-v2}
\end{table}

\Cref{tab:ww-hel-v2,tab:wz-hel-v2} give the leading power of $s$ of $\LO$, $\LO^{(6)}$ and $\LO^{(8)}$ in each helicity
configuration of $q\bar q\to W^+W^-$ and $u_L\bar d\to W^+Z$, for the SM, $O_W$ and the quark current operators, i.e.\ those of \mbox{\cref{eq:Ocurrent}} and their third-generation analogues $O^{(1,3)}_{\varphi Q}$, including the configurations in which their amplitudes do not grow. We label a configuration by the chirality of the incoming fermion and by the helicities of the
gauge bosons, $(\lambda_{W^+},\lambda_{W^-})$ or $(\lambda_W,\lambda_Z)$, with $0$ for a longitudinal boson. The SM and
all these operators preserve the chirality of the massless external fermions, so that the antifermion carries the
opposite helicity. Configurations that differ only by the signs of all transverse helicities, such as $(+,+)$ and $(-,-)$ or $(0,+)$ and $(0,-)$, scale in the same way and are
grouped, and so are $(0,\pm)$ and $(\pm,0)$, with one longitudinal and one transverse gauge boson. The entries follow from the high-energy limit of the
tree-level helicity amplitudes, which we computed analytically with FeynArts~\cite{Hahn:2000kx} and FeynCalc~\cite{Mertig:1990an,Shtabovenko:2016sxi,Shtabovenko:2020gxv,Shtabovenko:2023idz} and checked numerically with {\sc MadGraph}.

The entries of \cref{tab:ww-hel-v2} for $q=d$ apply also to
$\mu^+\mu^-\to W^+W^-$, with $O^{(1,3)}_{\varphi q}$ replaced by $O^{(1,3)}_{\varphi l_2}$ and $O_{\varphi d}$ by
$O_{\varphi\mu}$, since the high-energy scaling depends only on the chirality of the fermion and on the gauge structure of
the diagrams, and the two processes have the same diagrams. For $O^{(3)}_{\varphi l_2}$, these entries give only the
direct contribution, due to its shifts of the $Z\mu\mu$ and $W\mu\nu_\mu$ couplings. In addition, $O^{(3)}_{\varphi l_2}$ enters through $G_F$, as
in the LHC processes, with an amplitude proportional to the SM one in each helicity configuration and for both muon
chiralities: this contribution scales as the SM row of \cref{tab:ww-hel-v2}, i.e.\ it never grows with
energy, and is beyond our accuracy.

\begin{table}[ht]
\centering\small
\renewcommand{\arraystretch}{1.25}
\begin{tabular}{@{}l p{0.37\textwidth} p{0.33\textwidth}@{}}
\toprule
Process & Transverse gauge bosons & Longitudinal gauge bosons\\
\midrule
$q\bar q\to W^+W^-$ & $q\bar q'\to W^\pm\gamma$, $W^\pm Z$ & $q\bar q'\to G^\pm G^0$, $G^\pm H$\\
$q\bar q'\to W^\pm Z$ & $q\bar q\to W^+W^-$, $ZZ$, $Z\gamma$;\newline $q\bar q'\to W^\pm\gamma$ ($\gamma$--$Z$ mixing) & $q\bar q\to G^+G^-$, $G^0H$;\newline $q\bar q'\to G^\pm H$ (Goldstone--Higgs mixing)\\
$\mu^+\mu^-\to W^+W^-$ & $\mu\nu\to W^\pm\gamma$, $W^\pm Z$ & $\mu\nu\to G^\pm G^0$, $G^\pm H$\\
\bottomrule
\end{tabular}
\caption{Born amplitudes that enter the EWSL of our
processes through the non-diagonal terms of the DP algorithm (\cref{sec:ewc}), for transverse and longitudinal gauge
bosons. All of them enter through the charged $\delta_{\rm SSC}$ term, except those marked as $\gamma$--$Z$ mixing, which
enter through $\delta_{\rm LSC}$ and $\delta_{\rm C}$, and as Goldstone--Higgs mixing, which enter through the neutral part
of $\delta_{\rm SSC}$. In the column of longitudinal gauge bosons, $G^\pm$ and $G^0$ denote the Goldstone bosons of the $W$ and $Z$ bosons: for longitudinal gauge bosons, the DP algorithm acts on the Goldstone-boson amplitudes (Goldstone-boson equivalence theorem), and the non-diagonal terms turn a Goldstone boson into another component of the Higgs doublet.
Configurations with one transverse and one longitudinal gauge boson are beyond our accuracy (\cref{tab:ww-hel-v2,tab:wz-hel-v2}) and are not listed. $q\bar q'$
denotes a pair of SU(2) partners, and $\mu\nu$ the $\mu^-\bar\nu_\mu$ and $\nu_\mu\mu^+$ initial states. The charged $\delta_{\rm SSC}$ term acts only between an initial-state and a final-state particle: for two initial-state or two final-state particles $r_{kl}=s$, so that its logarithm $\log(|r_{kl}|/s)$ vanishes. In $W^+W^-$ production it therefore requires the exchange of a $W$ boson between the incoming fermion and an outgoing $W$, which is possible only for left-handed fermions.}
\label{tab:nondiag-v2}
\end{table}

\paragraph{SU(2)-rotated processes.}
The criterion \eqref{eq:hel-criterion-v2} concerns the Born amplitudes of the process itself. Through the non-diagonal
terms of \cref{eq:index-form}, the EWSL of a process also involve the Born amplitudes of SU(2)-rotated processes: in each product of \cref{eq:notes-2.2,eq:NLO8}, one factor is a Born amplitude of the process and the
other, multiplied by $\dSMEW$, can be that of a related process in the same helicity configuration (\cref{sec:rge}). These
processes are listed in \cref{tab:nondiag-v2}, and their SMEFT Born amplitudes, with the same operator insertion, are
included in our implementation. Each term of
$\EWSL^{(8)}$ contains the SMEFT Born amplitude of the process itself, so that the condition $\LO^{(8)}\propto s^2$ holds
unchanged. A term of $\EWSL^{(6)}$, instead, is of the order of \cref{eq:notes-3.5} whenever $\MzSM$ is not mass
suppressed and the related SMEFT amplitude grows as $s/\Lambda^2$, even if $\LO^{(6)}$ does not grow. For the operators
of this work, the related amplitudes that grow in a configuration in which $\MzSM$ is not suppressed are those with
Goldstone bosons of the current operators of left-handed fermions, e.g.\ of $W^\pm Z$ and $W^\pm H$ production
(\cref{tab:ops-summary-v2}), so that this happens only in the configuration $(0,0)$. For instance, the Born amplitude of $O^{(1)}_{\varphi q}$ in $W^\pm Z$ production does not grow, but its $\EWSL^{(6)}$ in $(0,0)$ is of this order, through the charged SSC term and the Born amplitudes of $q\bar q\to W^+W^-$ and $ZH$ with Goldstone bosons (\cref{tab:nondiag-v2}). Since $O^{(1)}_{\varphi q}$ couples to $u_L$ and $d_L$ in the same way, the SSC terms of the incoming quark and of the incoming antiquark enter with opposite signs, and this contribution is odd under the exchange of the Mandelstam variables $t$ and $u$. It therefore cancels in distributions that are symmetric under this exchange, up to mass-suppressed terms (\cref{sec:results-wz}). For $O_W$, the related amplitudes
with two transverse gauge bosons of equal helicity, e.g.\ of $W^\pm\gamma$ production, grow as well, and they enter
$\EWSL^{(8)}$ in the same configurations as the Born amplitude of the process.

As a consequence, although the EWSL of the SMEFT contributions are given by the same correction factors $\dSMEW$ as in the SM, i.e.\ by the same DP operator acting on the external legs, applied to different Born amplitudes, the relative
corrections $\EWSL^{(6)}/\LO^{(6)}$ and $\EWSL^{(8)}/\LO^{(8)}$ differ in general from the SM one, $\EWSL^{(4)}/\LO$,
even in a single helicity configuration. The diagonal terms of $\delta_{\rm LSC}$, $\delta_{\rm SSC}$ and $\delta_{\rm C}$ rescale $\MzSM$ and $\MzNP$ by the same factor,
but the non-diagonal ones multiply the Born amplitudes of the processes of \cref{tab:nondiag-v2}, in which the operators
enter through combinations of Wilson coefficients that differ from those of the process itself. For instance, the
amplitudes of $W^\pm Z$ and $W^\pm H$ production that grow with energy depend only on $C^{(3)}_{\varphi q}$, whereas
those of $u\bar u\to W^+W^-$ and $d\bar d\to W^+W^-$ depend on $C^{(1)}_{\varphi q}+C^{(3)}_{\varphi q}$ and
$C^{(1)}_{\varphi q}-C^{(3)}_{\varphi q}$, respectively. Further differences arise from $\delta_{\rm PR}$
(\cref{sec:ewc}) and, after the sum over helicities, from the different helicity content of the SM and SMEFT
contributions.

\subsection{Contributions within and beyond our accuracy}
\label{sec:helicity-consequences-v2}
\paragraph{Current operators.}
In the SM, the energy growth of the individual diagrams with two longitudinal gauge bosons cancels, between the
$s$-channel and the fermion-exchange diagrams (\cref{fig:born}) for left-handed fermions, and between the photon and the $Z$-boson exchange for
right-handed ones. The shifted couplings of the current operators spoil this cancellation. In terms of Goldstone bosons,
the current operators contain a contact interaction of two Goldstone bosons with the fermion current, without any SM
coupling, so that the amplitude with two longitudinal gauge bosons grows as $s/\Lambda^2$, whilst the SM one is constant:
in the configuration $(0,0)$, $\LO^{(6)}\propto s$ and $\LO^{(8)}\propto s^2$. In $q\bar q\to W^+W^-$, four independent
combinations of coefficients control this growth~\cite{Franceschini:2017xkh}: $C^{(1)}_{\varphi q}+C^{(3)}_{\varphi q}$
in $u_L\bar u\to W^+W^-$, $C^{(1)}_{\varphi q}-C^{(3)}_{\varphi q}$ in $d_L\bar d\to W^+W^-$, and $C_{\varphi u}$ and
$C_{\varphi d}$ for right-handed quarks, with $C^{(1)}_{\varphi Q}-C^{(3)}_{\varphi Q}$ in place of $C^{(1)}_{\varphi q}-C^{(3)}_{\varphi q}$ for $b_L\bar b\to W^+W^-$; correspondingly, $C^{(1)}_{\varphi l_2}-C^{(3)}_{\varphi l_2}$ and
$C_{\varphi\mu}$ in $\mu^+\mu^-\to W^+W^-$. In $q\bar q'\to W^\pm Z$ the growth depends on $C^{(3)}_{\varphi q}$ alone:
$O^{(1)}_{\varphi q}$ shifts the $Z$ couplings of $u_L$ and $d_L$ by the same amount, which leaves the cancellation
intact, and $O_{\varphi u}$ and $O_{\varphi d}$ do not enter, because the coupling of the $W$ boson to the quarks is
left-handed. 

In $(0,0)$, $\EWSL^{(6)}$ and $\EWSL^{(8)}$ are therefore given by the DP algorithm at the accuracy \eqref{eq:notes-3.5}, for $O^{(1)}_{\varphi q}$, $O^{(3)}_{\varphi q}$, $O_{\varphi u}$, $O_{\varphi d}$ and
$O^{(1,3)}_{\varphi Q}$ in $W^+W^-$ production, for $O^{(3)}_{\varphi q}$ in $W^\pm Z$ production, and for
$O^{(1,3)}_{\varphi l_2}$ and $O_{\varphi\mu}$ in $\mu^+\mu^-\to W^+W^-$. In this configuration, the DP algorithm is applied to the amplitudes with two Goldstone bosons (\cref{sec:ewc}), in which the growth comes from the contact interaction of the Goldstone bosons with the fermion current.
As the coefficient of this interaction contains no SM parameter, $\delta_{\rm PR}$ differs between
$\MzNP$ and $\MzSM$ (\cref{sec:ewc}). In the configurations with one longitudinal and one transverse gauge boson, the
SMEFT amplitude grows only as $v\sqrt s/\Lambda^2$, so that $\LO^{(8)}\propto s$ and $\LO^{(6)}$ does not grow: these
contributions are mass suppressed and beyond the accuracy \eqref{eq:notes-3.5}.

\paragraph{Triple-gauge operator.}
With three powers of the momenta in place of one in the $WW\gamma$ and $WWZ$ vertices, the amplitudes of $O_W$ grow as
$s/\Lambda^2$ for left-handed fermions when both gauge bosons are transverse with equal helicities, so that
$\LO^{(8)}\propto s^2$~\cite{Azatov:2016sqh}. In these configurations, $\EWSL^{(8)}$ is given by the DP algorithm at the
accuracy \eqref{eq:notes-3.5}, both in $W^+W^-$ and $W^\pm Z$ production at the LHC and in $\mu^+\mu^-\to W^+W^-$ at the
muon collider. The interference, instead, does not grow in any configuration: in $(\pm,\pm)$ the SM amplitude falls as
$M_W^2/s$, and in the configurations with one longitudinal gauge boson the $O_W$ amplitude grows as $M_W\sqrt s/\Lambda^2$
and the SM one falls as $M_W/\sqrt s$. For right-handed fermions, which couple at high energy only to the hypercharge
gauge boson, the amplitudes of $O_W$ are suppressed by a further factor $M_W^2/s$. 
The EWSL of
the interference are therefore beyond the accuracy \eqref{eq:notes-3.5}, and we do not include them.
This conclusion stems from the helicity selection of the
$2\to2$ amplitudes after integration over the decay angles, which holds only for tree-level $2\to2$ scattering~\cite{Azatov:2016sqh} and does
not survive in $2\to3$ processes, such as the real-emission corrections~\cite{Azatov:2017kzw,ElFaham:2024uop}, as we find for the HBR contribution to the interference of $O_W$ in \cref{sec:results-hbr}, or in distributions of the decay angles of the
gauge bosons.\footnote{In observables sensitive to the azimuthal angles of the
decay products, the interference between SM and $O_W$ amplitudes of different helicities survives and grows as
$s/\Lambda^2$~\cite{Panico:2017frx,Azatov:2017kzw,ElFaham:2024uop}. Since these amplitudes are not mass suppressed, the DP
algorithm would apply to them, but the EWSL would have to be computed retaining the spin correlations of the decays, which
is beyond the scope of this work.} The interference is also restored, in a different process, by an additional hard
jet~\cite{Azatov:2017kzw}.

\paragraph{Operators beyond our accuracy.}
All the operators of \cref{sec:proc-op-v2} other than the current operators and $O_W$, retained in \cref{sec:helicity-v2}, give mass-suppressed contributions in every helicity configuration, also
in the related processes (\cref{tab:ops-summary-v2}), with the exception of $O_{\varphi G}$, which we discuss last. We do
not consider them, for the following reasons.
\begin{itemize}
\item \emph{Operators that enter through the input parameters.}\label{sec:input-scheme-v2} In the $G_\mu$ scheme of our
  conventions, the SM couplings are derived from $G_F$, $M_W$ and $M_Z$. $G_F$ is measured in muon decay, which receives
  tree-level contributions from $O^{(3)}_{\varphi l_1}$, $O^{(3)}_{\varphi l_2}$ and $O_{ll}$ (Eq.~(5.14) of
  Ref.~\cite{Alonso:2013hga}, with $C_{ll}=C_{ll}^{1221}=C_{ll}^{2112}$ in generation indices),
  \begin{equation}
    \sqrt2\,G_F=\frac{1}{v^2}+\frac{1}{\Lambda^2}\Big(C^{(3)}_{\varphi l_1}+C^{(3)}_{\varphi l_2}-C_{ll}\Big)\,,
    \label{eq:GF-shift-v2}
  \end{equation}
  so that the value of $v^2$ extracted from $G_F$ is shifted by a relative amount $\delta v^2/v^2$ of order
  $v^2/\Lambda^2$. At fixed $M_W$ and $M_Z$, all the gauge and Yukawa couplings are masses divided by $v$, whilst $s_w$ is
  unchanged, so that every tree-level $2\to2$ amplitude is rescaled by the same factor,
  \begin{equation}
    \MzNP\Big|_{G_F}=-\frac{\delta v^2}{v^2}\,\MzSM
    =-\frac{v^2}{\Lambda^2}\Big(C^{(3)}_{\varphi l_1}+C^{(3)}_{\varphi l_2}-C_{ll}\Big)\,\MzSM\,,
    \label{eq:GF-amp-v2}
  \end{equation}
  in every helicity configuration and for every process. This contribution scales as $v^2/\Lambda^2$, the second
  relation of \cref{eq:masssupprSMEFTbc}: it never grows with energy and it is mass suppressed in every helicity
  configuration, so that its EWSL are beyond our accuracy.

  Therefore, we do not consider $O^{(3)}_{\varphi l_1}$ and $O_{ll}$, which enter all our processes only through $G_F$,
  nor $O^{(3)}_{\varphi l_2}$ at the LHC. At the muon collider, $O^{(3)}_{\varphi l_2}$ also contributes directly
  (\cref{sec:helicity-v2}), and only the EWSL of its direct contribution are predicted at our accuracy.

  $O_{\varphi D}$ and $O_{\varphi WB}$ enter through the input parameters in a different way: they modify the relation
  between $M_Z$ and the gauge couplings, and $O_{\varphi WB}$ also the electric charge and the weak mixing angle, through
  the kinetic mixing of the $W^3$ and $B$ bosons (Eqs.~(5.24) and (5.26) of Ref.~\cite{Alonso:2013hga}). They shift the
  couplings of the $Z$ boson and of the photon by constant relative amounts of order $v^2/\Lambda^2$, so that their
  contributions are mass suppressed as well. No other operator enters through the input parameters at tree level.
\item \emph{$O_{\varphi WB}$.} Besides the shifts of the input parameters, it adds a $\kappa$-type term, $W^+_\mu W^-_\nu B^{\mu\nu}$, to the
  triple-gauge vertex, which makes the amplitudes with one longitudinal and one transverse gauge boson grow as $\sqrt s$
  (in $W^\pm Z$ production, only for a longitudinal $W$ boson, since after electroweak symmetry breaking $O_{\varphi WB}$ contains a vertex $v\,G^\pm W^\mp_{\mu\nu}B^{\mu\nu}$ with a charged Goldstone boson, but none with $G^0$), so that
  $\LO^{(8)}\propto s$.
\item \emph{$O_{tW}$.} Its interference with the SM requires an insertion of the top-quark mass, and its square grows as $s$.
\item \emph{$O_{\varphi G}$.} It generates a $ggH$ vertex, through which the amplitude of $gg\to H^\ast\to W^+W^-$ grows as
  $s/\Lambda^2$ in the configuration $(0,0)$. This amplitude is not mass suppressed, but it has no SM counterpart at tree
  level, so that it contributes only at ${\cal O}(\Lambda^{-4})$, in a different partonic channel, and we do not consider
  it.
\end{itemize}

\paragraph{Double insertions.}
At tree level, double insertions of the retained operators are beyond the accuracy \eqref{eq:notes-3.5}. In unitary
gauge, where there are no Goldstone bosons (the amplitudes are the same in any gauge), the current operators enter our processes only through the shifts of the $Zf\bar f$ and $Wf\bar f'$ couplings, of
relative order $v^2/\Lambda^2$: each of their vertices contains a single gauge boson, and those with a Higgs boson do not
enter at tree level. With one coefficient at a time, as in our results, an amplitude with two insertions therefore arises
only from the fermion-exchange diagrams with both vertices shifted, i.e.\ for $c^{(3)}_{\varphi q}$, $c^{(3)}_{\varphi Q}$
and $C^{(3)}_{\varphi l_2}$, which also shift the coupling of the $W$ boson.  
Since the current operators change only the size of the SM couplings, such a diagram equals the same SM diagram multiplied by the relative shifts $\delta g_f/g_f$ of its two couplings. Each shift is linear in the coefficient and at most of order $v^2/\Lambda^2$, also for $c^{(3)}_{\varphi q}$ and $c^{(3)}_{\varphi Q}$, which switch on two Warsaw operators (\cref{eq:coeffs-smeftatnlo}). The SM diagram alone, without the others that cancel its growth, grows at most as $s/M_W^2$, when both gauge bosons are longitudinal.
The double-insertion amplitude is therefore at most of order $(v^2/\Lambda^2)^2\,s/M_W^2\sim(v^2/\Lambda^2)(s/\Lambda^2)$. Its interference with
$\MzSM$ is of ${\cal O}(\Lambda^{-4})$, like the square $|\MzNP|^2$, but it is suppressed by $v^2/s$ with respect to the scaling $s^2/\Lambda^4$ of the square in \cref{eq:notes-3.5}. The $G_F$ shift of $C^{(3)}_{\varphi l_2}$ only
rescales the SM couplings (\cref{sec:input-scheme-v2}) and does not change this counting. $O_W$ enters $f\bar f\to VV$
only through the $s$-channel triple-gauge vertex and gives no double insertion at tree level. At one loop, the classification of \cref{sec:soft-collinear} applies to each of the two insertions. If both sit in the hard subamplitude, the IR logarithms multiply the tree-level double insertion, which is suppressed as above. An insertion in a vertex at which the soft or collinear boson is emitted gives a factor of order $M^2/\Lambda^2$ in place of $s/\Lambda^2$ (\cref{eq:region-counting}), i.e.\ again a suppression by $M^2/s$ for each such insertion. The UV logarithms that accompany the renormalisation of dimension-eight operators are not suppressed in this way, but they vanish for $\mu_{\rm EFT}\simeq\sqrt s$, like those from the running of the dimension-six coefficients (\cref{sec:ewc}).

\paragraph{Summary.}
At tree level, only the current operators produce an interference that grows with energy, as $s$, and only when both
gauge bosons are longitudinal. At ${\cal O}(\Lambda^{-4})$, $O_W$, $O_{\varphi G}$ and the current operators grow as
$s^2$, $O_{\varphi WB}$ and $O_{tW}$ as $s$, whilst $O_{\varphi D}$, $O_{ll}$ and the contributions of
$O^{(3)}_{\varphi l_{1,2}}$ through $G_F$ do not grow. At the accuracy \eqref{eq:notes-3.5}, our predictions for
$\EWSL^{(6)}$ are therefore complete for the current operators, through the configuration $(0,0)$, and those for
$\EWSL^{(8)}$ for the current operators, through $(0,0)$, and for $O_W$, through the configurations $(\pm,\pm)$. In
practice we evaluate $\EWSL^{(6)}$ and $\EWSL^{(8)}$, \cref{eq:notes-2.2,eq:NLO8,eq:LASM,eq:LANP}, in all helicity
configurations, except for the interference of $O_W$, whose EWSL we do not include. Mass-suppressed contributions are thereby
included as well, but they are beyond the accuracy \eqref{eq:notes-3.5} (\cref{sec:rge}), and we make no claim on them.
This classification is useful also beyond this work. The current operators and $O_W$ populate different helicity
configurations, so that a polarisation-resolved analysis can separate them, and \cref{tab:ops-summary-v2} shows which
operators a study of the other diboson and Higgs-associated channels must include.

\section{Results}
\label{sec:results} 
In this section we present the LHC results: the EWSL in $W^+W^-$ and $W^+Z$ production in \cref{sec:results-ww,sec:results-wz}, and the heavy-boson radiation in \cref{sec:results-hbr}. \Cref{sec:results-fit} adds the NLO QCD corrections and gives expected limits at the HL-LHC. \Cref{sec:results-muon} gives the EWSL and the HBR in $\mu^+\mu^-\to W^+W^-$ at a muon collider.

We generate $pp\to W^+W^-$ and $pp\to W^+Z$ at the LHC at a centre-of-mass energy of 13.6~TeV with {\sc MadGraph}~\cite{Alwall:2014hca,Frederix:2018nkq}, its automated EW Sudakov corrections~\cite{Pagani:2021vyk} in the $\SDKw$ scheme, which retains only the purely weak part of the EWSL of IR origin, and the model of Ref.~\cite{ElFaham:2024egs} extended with the vertices of the operators of \cref{sec:operators-v2} that enter diboson production.
We validated the implementation numerically against the SM implementation of Ref.~\cite{Pagani:2021vyk} and against SMEFT@NLO~\cite{Degrande:2020evl}, and with independent analytical calculations.
We perform the calculations in the $G_\mu$ scheme, with $G_F$, $M_W$ and $M_Z$ as EW inputs.
We take the values of the EW inputs and of the top-quark mass from the 2026 Review of Particle Physics~\cite{ParticleDataGroup:2026mpi},
\begin{equation}
  \begin{gathered}
    G_F=1.1663785\times10^{-5}~{\rm GeV}^{-2},\qquad M_W=80.3625~{\rm GeV},\\
    M_Z=91.1879~{\rm GeV},\qquad m_t=172.60~{\rm GeV}.
  \end{gathered}
  \label{eq:inputs}
\end{equation}
The derived parameters are $s_w^2=1-M_W^2/M_Z^2=0.22334$ and $\alpha_{G_\mu}=\sqrt2\,G_FM_W^2s_w^2/\pi=1/132.05$.
The Higgs-boson mass is $M_H=125.13$~GeV.
We use the five-flavour scheme (\cref{sec:proc-op-v2}).
We use the NNPDF4.0 NNLO set with $\alpha_s(M_Z)=0.118$~\cite{NNPDF:2021njg}, LHAPDF ID 331100~\cite{Buckley:2014ana}.
The factorisation and renormalisation scales are $\mu_F=\mu_R=H_T/2$, with $H_T$ the scalar sum of the transverse masses of the two bosons.

For the LHC results, we set $\Lambda=1$~TeV and switch on one Wilson coefficient at a time, with the benchmark values  
\begin{equation} 
\begin{gathered} 
C_W=0.15,\qquad c^{(-)}_{\varphi q}=0.1,\qquad c^{(3)}_{\varphi q}=0.01,\\ C_{\varphi u}=C_{\varphi d}=0.07,\qquad c^{(-)}_{\varphi Q}=0.03. 
\end{gathered} \label{eq:benchmarks} 
\end{equation}
Each value lies inside the 95\% credible interval that the SMEFiT3.0 global fit~\cite{Celada:2024mcf} reports for this coefficient individually at ${\cal O}(\Lambda^{-4})$. We do not consider $c^{(3)}_{\varphi Q}$, which alone gives no growing Born amplitude in $b\bar b\to W^+W^-$ (\cref{sec:proc-op-v2}). The Warsaw-basis operator $O^{(3)}_{\varphi Q}$ alone, i.e.\ with $C^{(1)}_{\varphi Q}=0$, does give a growing amplitude in this process, proportional to $c^{(-)}_{\varphi Q}=-C^{(3)}_{\varphi Q}$ (\cref{eq:coeffs-smeftatnlo}).

We show distributions with the fiducial cuts
\begin{equation}
  m_{VV}>400~{\rm GeV},\qquad p_T(V)>100~{\rm GeV},\qquad |\eta(V)|<2.5,\qquad \Delta R(V_1,V_2)>0.4,
  \label{eq:fiducial-cuts}
\end{equation}
where $V$ stands for each of the two bosons. The high-energy limit \eqref{eq:helimit} requires $s,|t|,|u|\gg M_W^2$. This condition holds at large $p_T(W^+)$, but not necessarily at large $m_{VV}$, whose bins also contain events at small scattering angles. {\sc MadGraph} evaluates the double logarithms of each pair of external legs at $|r_{kl}|$ instead of $s$~\cite{Pagani:2021vyk}, which accounts for some logarithmically enhanced contributions when $|t|$ or $|u|\ll s$, but it neglects terms suppressed by $M_W^2/|t|$ or $M_W^2/|u|$.

\subsection{\texorpdfstring{$W^+W^-$}{WW} production}
\label{sec:results-ww}
\begin{figure}[ht]
  \centering
  \includegraphics[width=\textwidth]{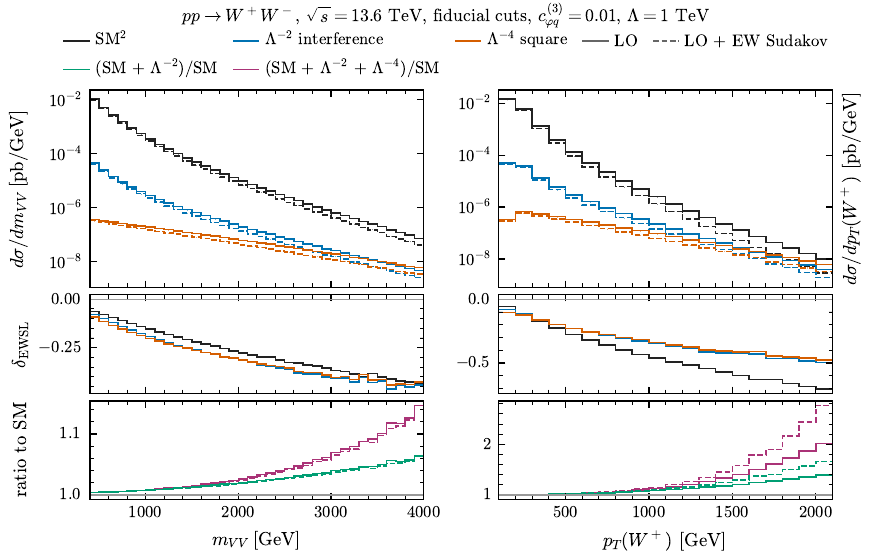}
  \caption{Fiducial distributions in $m_{VV}$ (left) and $p_T(W^+)$ (right) for $pp\to W^+W^-$, with $c^{(3)}_{\varphi q}$ at its benchmark value.
    Upper panels: the contributions to the cross section of the SM (SM$^2$ in the legend), the ${\cal O}(\Lambda^{-2})$ interference and the ${\cal O}(\Lambda^{-4})$ squared term, at LO (solid) and with the EW Sudakov corrections (dashed).
    Error bars show the Monte Carlo uncertainty of the predictions at LO and with the Sudakov corrections; for the latter, the LO and Sudakov uncertainties are added in quadrature, which overestimates them. 
    Middle panels: relative Sudakov correction $\delta_{\rm EWSL}=d\sigma_{\rm EWSL}/d\sigma_{\rm LO}$ of each term, i.e.\ the Sudakov correction to the term divided by the LO value of the same term. Lower panels: ratios to the SM prediction of the sum of the SM and the interference, and of the SMEFT prediction, i.e.\ the sum of the SM, the interference and the squared term, at LO (solid) and with the Sudakov corrections (dashed).}
  \label{fig:WW-cpq3i}
\end{figure}

\begin{figure}[ht]
  \centering
  \includegraphics[width=\textwidth]{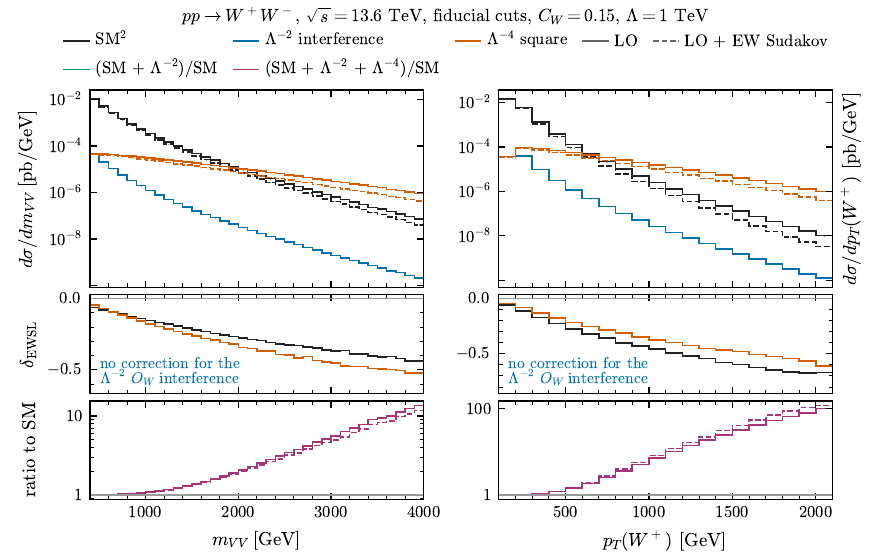}
  \caption{As \cref{fig:WW-cpq3i}, for $C_W$.
    The interference is shown, and enters the ratios with the Sudakov corrections, at LO only: its Sudakov correction lies outside the accuracy of the DP algorithm (\cref{sec:helicity-consequences-v2}).}
  \label{fig:WW-cWWW}
\end{figure}

\Cref{fig:WW-cpq3i,fig:WW-cWWW} show the fiducial distributions in $m_{VV}$ and $p_T(W^+)$ for $c^{(3)}_{\varphi q}$ and $C_W$; those for $c^{(-)}_{\varphi q}$, $C_{\varphi u}$, $C_{\varphi d}$ and $c^{(-)}_{\varphi Q}$ are in \cref{app:more-results}. 

For $c^{(3)}_{\varphi q}$, the interference and the squared term each grow with energy relative to the SM (upper panels), as expected from the $(0,0)$ configuration, in which the SMEFT amplitude grows as $s/\Lambda^2$ and the SM amplitude is not mass suppressed (\cref{tab:ww-hel-v2}); the squared term grows faster, as $s^2/\Lambda^4$ relative to the SM, against $s/\Lambda^2$ for the interference. The relative Sudakov corrections $\delta_{\rm EWSL}=d\sigma_{\rm EWSL}/d\sigma_{\rm LO}$ of the interference and of the squared term (middle panels) are negative and grow in size with $m_{VV}$ and with $p_T(W^+)$, as that of the SM. $1+\delta_{\rm EWSL}$ acts as a differential correction factor for each term; at parton level, for a given partonic channel, it depends only on $m_{VV}$ and on the scattering angle, and it can also be applied as an event weight, as in Ref.~\cite{Pagani:2023wgc}. In the lower panels, the Sudakov corrections lower both ratios slightly in $m_{VV}$ and raise them at high $p_T(W^+)$. The SMEFT contributions come mostly from central scattering angles, and at comparable energies their $\delta_{\rm EWSL}$ is about the same in the two distributions. The SM is dominated by small scattering angles, where $|t|$ or $|u|$ is much smaller than $s$ and the correction is smaller in size. At high $m_{VV}$, where such events are included, the Sudakov suppression of the SM is weaker than that of the SMEFT contributions, whereas at high $p_T(W^+)$, which excludes them, it is stronger. For $C_W$, the amplitude of $O_W$ grows as $s/\Lambda^2$ only for left-handed quarks in the $(\pm,\pm)$ configurations, in which the SM amplitude is mass suppressed, so that, in line with \cref{sec:helicity-consequences-v2}, only the squared term grows strongly relative to the SM and receives EWSL within our accuracy, while the interference stays at about 1\% of the SM or below. At $m_{VV}\simeq3.5$~TeV, the Sudakov correction of the squared term is almost $-50\%$, against around $-40\%$ for the SM. 

\subsection{\texorpdfstring{$W^+Z$}{WZ} production}
\label{sec:results-wz}
\begin{figure}[ht]
  \centering
  \includegraphics[width=\textwidth]{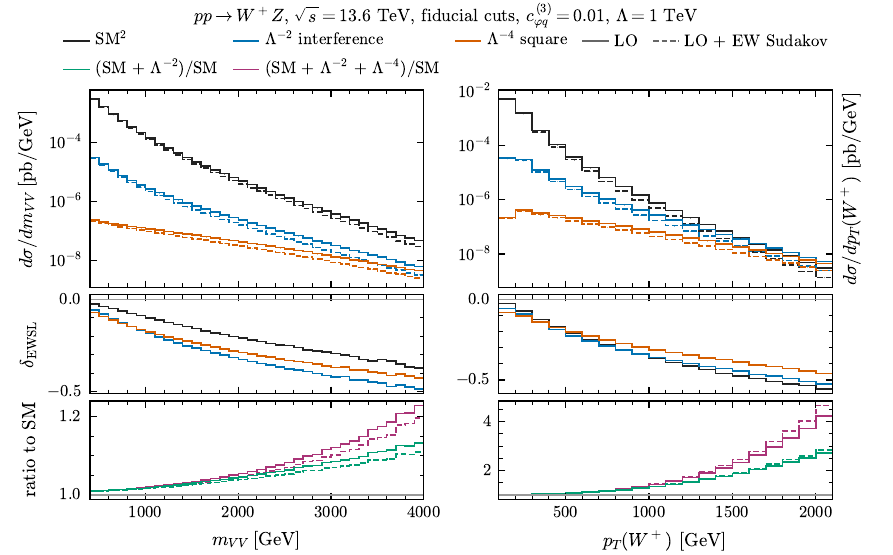}
  \caption{As \cref{fig:WW-cpq3i}, for $pp\to W^+Z$, with $c^{(3)}_{\varphi q}$.}
  \label{fig:WpZ-cpq3i}
\end{figure}

\begin{figure}[ht]
  \centering
  \includegraphics[width=\textwidth]{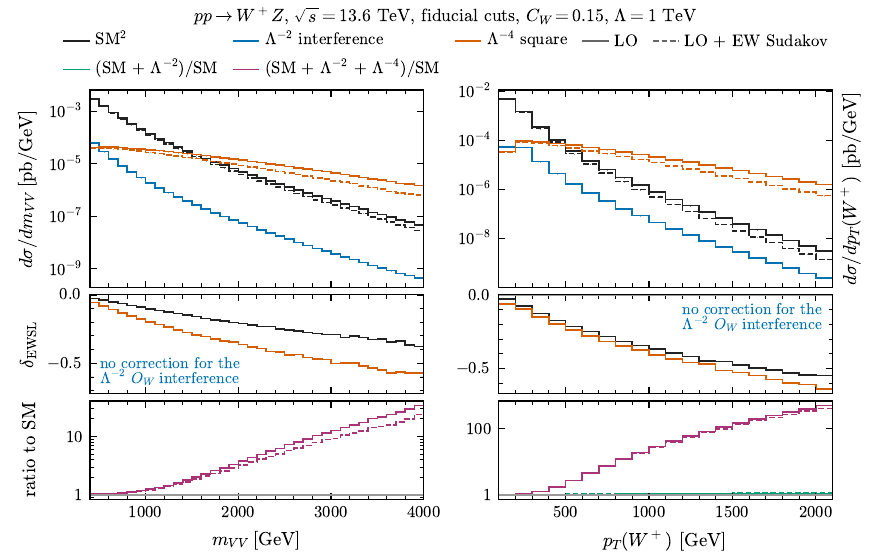}
  \caption{As \cref{fig:WW-cWWW}, for $pp\to W^+Z$.}
  \label{fig:WpZ-cWWW}
\end{figure}

Of the coefficients that we consider, only $c^{(3)}_{\varphi q}$, $c^{(-)}_{\varphi q}$ and $C_W$ contribute to $W^+Z$ production at tree level; $C_{\varphi u}$, $C_{\varphi d}$ and $c^{(-)}_{\varphi Q}$ do not (\cref{tab:ops-summary-v2}).
\Cref{fig:WpZ-cpq3i,fig:WpZ-cWWW} show the fiducial distributions in $m_{VV}$ and $p_T(W^+)$ for $c^{(3)}_{\varphi q}$ and $C_W$.

For $c^{(3)}_{\varphi q}$, as in $W^+W^-$ production, the interference and the squared term grow with energy relative to the SM through the $(0,0)$ configuration (\cref{tab:wz-hel-v2}), and the Sudakov corrections lower both ratios in $m_{VV}$ and raise them at high $p_T(W^+)$.
For $C_W$, as in $W^+W^-$ production, the squared term grows relative to the SM, and we show the interference at LO. At $m_{VV}\simeq3$~TeV, the Sudakov correction of the squared term is almost $-50\%$, against around $-30\%$ for the SM. Unlike for $c^{(3)}_{\varphi q}$ in both processes and for $C_W$ in $W^+W^-$ production (\cref{fig:WW-cpq3i,fig:WpZ-cpq3i,fig:WW-cWWW}), the Sudakov corrections lower the ratio of the SMEFT to the SM prediction in both distributions, since the Sudakov suppression of the squared term is stronger than that of the SM also at high $p_T(W^+)$ (middle right panel of \cref{fig:WpZ-cWWW}). We do not show $c^{(-)}_{\varphi q}$ in $W^+Z$ production. With $c^{(3)}_{\varphi q}=0$, it shifts the $Z$ couplings of $u_L$ and $d_L$ by the same amount, so that its Born amplitude does not grow with energy (\cref{sec:helicity-consequences-v2}). Its interference receives EWSL within our accuracy only through the non-diagonal terms in $(0,0)$ (\cref{tab:wz-hel-v2}), which change sign when the $W^+$ and the $Z$ boson exchange their directions, i.e.\ under $t\leftrightarrow u$. Since the fiducial cuts are the same for both bosons, these EWSL cancel in the distributions in $m_{VV}$ and $p_T(W^+)$, up to mass-suppressed terms.

\begin{figure}[ht]
  \centering
  \includegraphics[width=\textwidth]{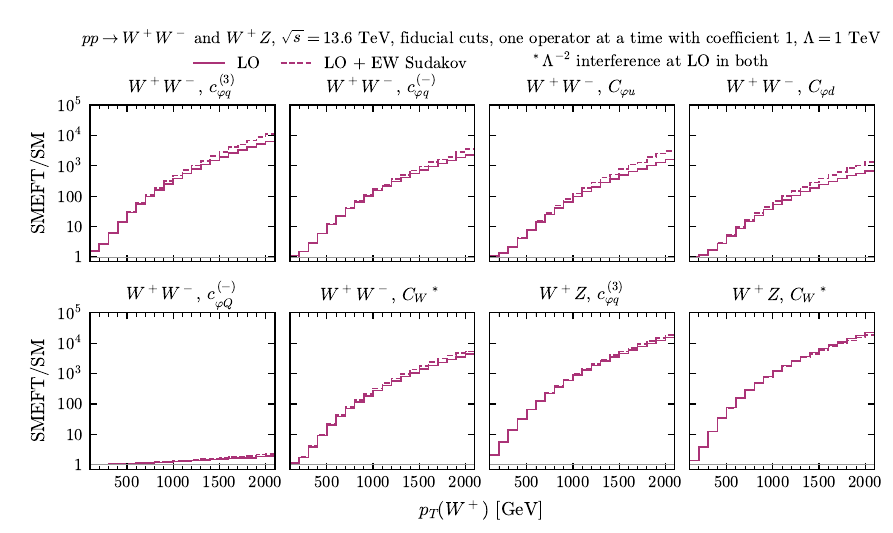}
  \caption{Ratio of the SMEFT to the SM prediction in the fiducial region as a function of $p_T(W^+)$, at LO (solid) and with the EW Sudakov corrections (dashed), with each coefficient set to 1 and $\Lambda=1$~TeV: $pp\to W^+W^-$ for $c^{(3)}_{\varphi q}$, $c^{(-)}_{\varphi q}$, $C_{\varphi u}$, $C_{\varphi d}$, $c^{(-)}_{\varphi Q}$ and $C_W$, and $pp\to W^+Z$ for $c^{(3)}_{\varphi q}$ and $C_W$.
    For $C_W$ (marked with an asterisk), the interference enters both curves at LO (\cref{sec:helicity-consequences-v2}).}
  \label{fig:summary-pT}
\end{figure}

\Cref{fig:summary-pT} collects the ratios of the SMEFT predictions, i.e.\ SM plus interference plus squared term, to the SM predictions as a function of $p_T(W^+)$, with each coefficient set to 1 and $\Lambda=1$~TeV; \cref{fig:summary-mVV} in \cref{app:more-results} shows them as a function of $m_{VV}$. In \cref{fig:summary-pT}, the ratios grow with $p_T(W^+)$ for every coefficient, with and without the Sudakov corrections. The ratio is smallest for $c^{(-)}_{\varphi Q}$, which enters only through $b\bar b\to W^+W^-$. For $C_W$, the ratio grows through the squared term. The Sudakov corrections change these ratios as in \cref{sec:results-ww,sec:results-wz}. Above $p_T(W^+)\simeq0.8$~TeV, they raise the ratios of the current operators, whose SMEFT contributions have a smaller relative correction than the SM. For $C_W$, they raise the ratio in $W^+W^-$ production and lower it in $W^+Z$ production. The vertical axis of \cref{fig:summary-pT} is logarithmic: in the highest bin, $p_T(W^+)=2$--2.1~TeV, the ratio at LO ranges from about 2 for $c^{(-)}_{\varphi Q}$ to about $2\times10^4$ for $C_W$ in $W^+Z$ production. In this bin, the Sudakov corrections raise the ratios of the current operators by factors between 1.2 and 1.9, raise that of $C_W$ by about 20\% in $W^+W^-$ production and lower it by about 20\% in $W^+Z$ production.

\subsection{Heavy-boson radiation}
\label{sec:results-hbr}
\begin{figure}[ht]
  \centering
  \includegraphics[width=\textwidth]{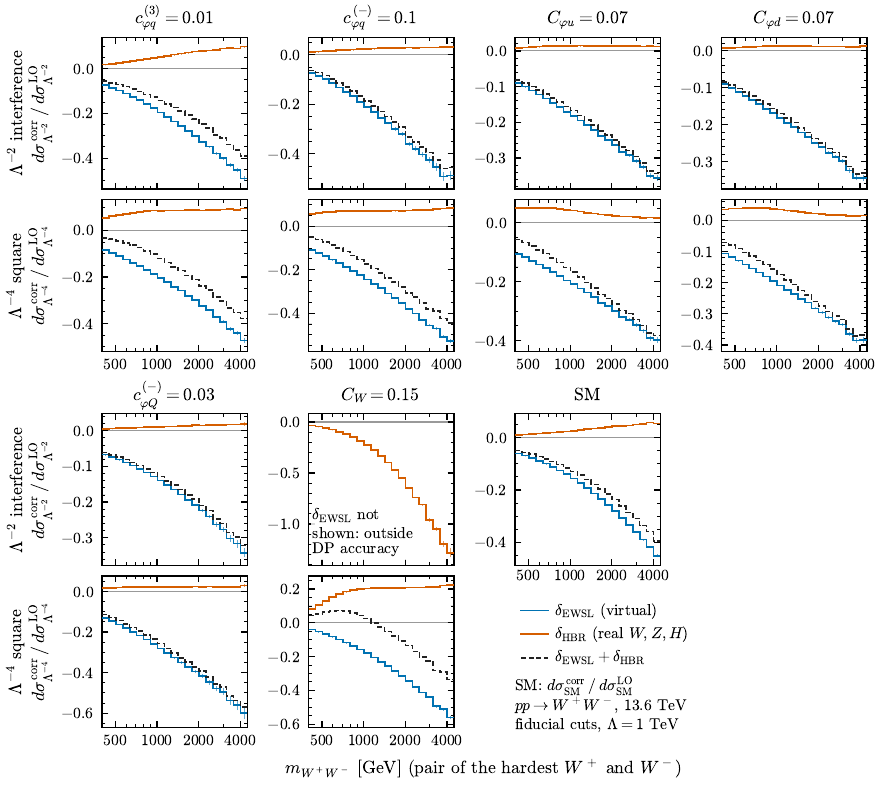}
  \caption{Relative corrections to $pp\to W^+W^-$ in the fiducial region, in logarithmic bins of $m_{WW}$, for each coefficient at its benchmark value: EW Sudakov correction $\delta_{\rm EWSL}$ (blue), heavy-boson radiation $\delta_{\rm HBR}$ (orange) and their sum (dashed), for the ${\cal O}(\Lambda^{-2})$ interference (upper panel of each column) and the ${\cal O}(\Lambda^{-4})$ squared term (lower panel), each divided by the LO value of the same term.
    The last panel, labelled SM, shows the same for the SM cross section.
    For $C_W$, $\delta_{\rm EWSL}$ of the interference is not shown (\cref{sec:helicity-consequences-v2}).
    Error bars show the Monte Carlo uncertainty.}
  \label{fig:HBR-grid}
\end{figure}

HBR~\cite{Frixione:2014qaa} is the real-emission counterpart of the EWSL~\cite{Pagani:2021vyk}.
If the radiated boson is not vetoed, HBR contributes to the same observables and compensates part of the negative virtual corrections; the size of this compensation depends on the observable and on the cuts~\cite{Ciafaloni:2000df,Baur:2006sn,Pagani:2021vyk,Ma:2024ayr}.
In the SMEFT, it also depends on the operator (\cref{fig:HBR-grid}). We compute HBR at LO, as $pp\to W^+W^-V$ with $V=W^\pm,Z,H$, and as $pp\to W^+ZV$ with $V=W^-,Z,H$, with the inputs given above. 
Photon radiation is not included, in line with the $\SDKw$ scheme.\footnote{The $\SDKw$ scheme excludes the EWSL of QED origin that in sufficiently inclusive observables cancel against the real emission of photons~\cite{Pagani:2021vyk}. Hard-photon emission, which is not logarithmically enhanced, can nevertheless contribute to the interference of $O_W$, like the emission of a $Z$ boson (\cref{fig:HBR-split-cW}), since the helicity selection rules do not hold in $2\to3$ processes (\cref{sec:helicity-consequences-v2}). As for the HBR contribution to the interference of $O_W$, which is below 1\% of the LO SM cross section in every bin of $m_{WW}$ (\cref{fig:HBR-grid-SM}), we expect this contribution to be small relative to the LO SM cross section.} 
We apply the fiducial cuts \eqref{eq:fiducial-cuts} to the hardest $W^+$ and the hardest $W^-$, or to the $W^+$ and the harder $Z$, leave the radiated boson unrestricted, and use the scale $H_T/2$ with $H_T$ summed over all the final-state particles.
We define the relative HBR contribution to each term, $\delta_{\rm HBR}=d\sigma_{\rm HBR}/d\sigma_{\rm LO}$, as a function of the invariant mass $m_{WW}$ or $m_{WZ}$ of the pair of bosons to which the cuts are applied.
As for $\delta_{\rm EWSL}$, the numerator and the denominator belong to the same term: for the interference, the ${\cal O}(\Lambda^{-2})$ HBR contribution is divided by the ${\cal O}(\Lambda^{-2})$ LO interference, and for the squared term by the ${\cal O}(\Lambda^{-4})$ LO squared term; \cref{fig:HBR-grid-SM,fig:HBR-grid-WZ-SM} in \cref{app:more-results} show the same contributions divided by the LO SM cross section instead. Since $\delta_{\rm EWSL}$ is negative, a positive $\delta_{\rm HBR}$ compensates it, in part or fully, and for the squared term of $O_W$ at low invariant mass more than fully: if the event selection keeps the events with the radiated boson, the correction to each term is $\delta_{\rm EWSL}+\delta_{\rm HBR}$, and if it vetoes them, it is $\delta_{\rm EWSL}$.

\Cref{fig:HBR-grid} compares $\delta_{\rm HBR}$ with $\delta_{\rm EWSL}$.
For the SM, $\delta_{\rm HBR}$ grows to about 5\% at 3.5~TeV, where $\delta_{\rm EWSL}$ is around $-40\%$. This agrees with Ref.~\cite{Bierweiler:2012kw}, which found that the radiation of an additional $W$ or $Z$ boson changes the SM prediction for $W^+W^-$ production only slightly.
For the current operators, $\delta_{\rm HBR}$ is positive, between about 0.5\% and 10\% for both terms.
Above $m_{WW}\simeq2$~TeV, for these terms, HBR compensates at most about a quarter of the Sudakov corrections.
The interference of $O_W$ behaves differently. Its virtual EW correction is beyond the accuracy of the DP algorithm (\cref{sec:helicity-consequences-v2}) and is not included, so that LO plus HBR is not a complete EW prediction for this term.
Its HBR contribution has the opposite sign to the LO interference and grows with $m_{WW}$: $\delta_{\rm HBR}$ reaches $-100\%$ at about 3~TeV.
Relative to the SM, both the LO interference (\cref{fig:WW-cWWW}) and its HBR contribution (\cref{fig:HBR-grid-SM}) are below 1\% in every bin of $m_{WW}$. For the squared term of $O_W$, $\delta_{\rm HBR}$ is positive and larger than for the current operators: above $m_{WW}\simeq2$~TeV, HBR compensates between about 40\% and 60\% of its Sudakov correction.
\Cref{fig:HBR-split-cW} in \cref{app:more-results} splits $\delta_{\rm HBR}$ of $C_W$ by the radiated boson: for the interference, it comes almost entirely from an additional $Z$ boson.
That this contribution grows with $m_{WW}$ agrees with the lifting of the helicity selection in $2\to3$ processes (\cref{sec:helicity-consequences-v2}).

\begin{figure}[ht]
  \centering
  \includegraphics[width=\textwidth]{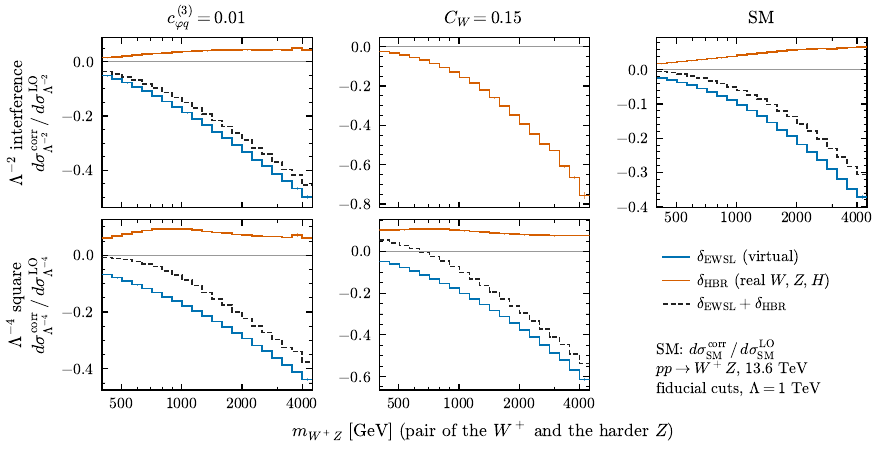}
  \caption{As \cref{fig:HBR-grid}, for $pp\to W^+Z$, as a function of the invariant mass $m_{WZ}$ of the $W^+$ and the harder $Z$, for $c^{(3)}_{\varphi q}$, $C_W$ and the SM.}
  \label{fig:HBR-grid-WZ}
\end{figure}

In $W^+Z$ production (\cref{fig:HBR-grid-WZ}), HBR follows the pattern of $W^+W^-$ production. $\delta_{\rm HBR}$ of the SM grows to about 6\% at 2~TeV and grows only slowly at higher $m_{WZ}$, whereas $\delta_{\rm EWSL}$ is around $-30\%$ at 3~TeV.
HBR thus compensates a larger part of the Sudakov correction of the SM than in $W^+W^-$ production.
For $c^{(3)}_{\varphi q}$, $\delta_{\rm HBR}$ is positive, and above $m_{WZ}\simeq2$~TeV HBR compensates at most about a quarter of the Sudakov corrections, as in $W^+W^-$ production. For the squared term of $O_W$, instead, $\delta_{\rm HBR}$ is between about 8\% and 10\% above $m_{WZ}\simeq1$~TeV, against about 20\% in $W^+W^-$ production, and above $m_{WZ}\simeq2$~TeV HBR compensates only between about 13\% and 21\% of its Sudakov correction. The interference of $O_W$ again receives an HBR contribution of opposite sign to the LO interference that grows with $m_{WZ}$, but here $\delta_{\rm HBR}$ stays above $-100\%$, with a minimum of about $-75\%$, so that the sum does not change sign.
It comes mostly from an additional $W^-$ boson (\cref{fig:HBR-split-cW}), i.e.\ from $q\bar q\to W^+W^-Z$, whose neutral initial state does not contribute to $W^+Z$ production at LO. As in $W^+W^-$ production, where it comes from an additional $Z$ boson, the HBR contribution of the interference thus comes from the final state $W^+W^-Z$.

\subsection{NLO QCD corrections and expected limits}
\label{sec:results-fit} 
\begin{figure}[ht] 
\centering \includegraphics[width=0.9\textwidth]{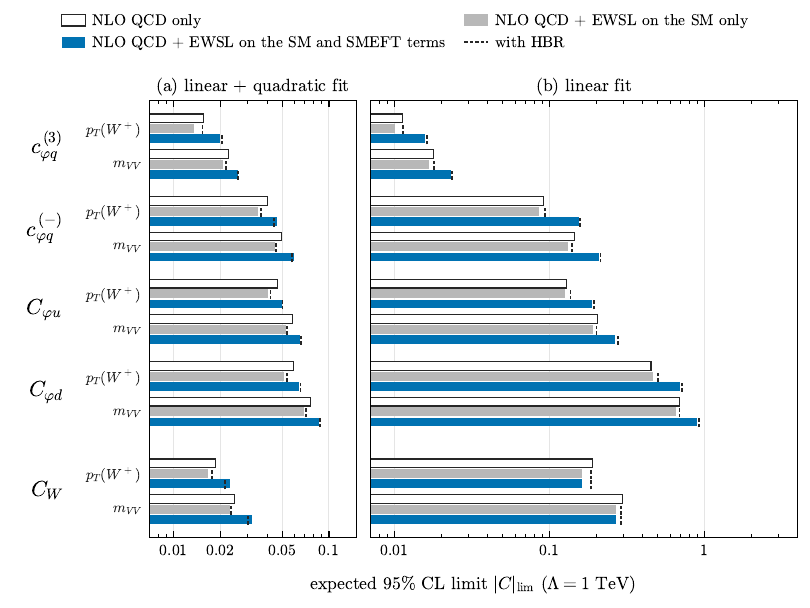} 
\caption{Expected 95\% CL limits $|C|_{\rm lim}=\max(|C_{\min}|,|C_{\max}|)$ at the HL-LHC (3~ab$^{-1}$) on one Wilson coefficient at a time, at NLO QCD with the dynamic jet veto, from (a) the linear+quadratic and (b) the linear fit to the $p_T(W^+)$ or the $m_{VV}$ distribution. Open bars: limits at NLO QCD only, without EWSL; grey bars: with the EWSL on the SM only; blue bars: with the EWSL on the SM and SMEFT terms; dashed lines on the grey and blue bars: as the bars, with HBR at LO added to the pseudo-data and to the terms that receive the EWSL. The horizontal axis is logarithmic. The limits on $c^{(3)}_{\varphi q}$ and $C_W$ combine $W^+W^-$ and $W^+Z$ production; the others use $W^+W^-$ production.} 
\label{fig:fit-summary} 
\end{figure}

We now include the NLO QCD corrections and ask how much the EWSL of the SMEFT terms change the expected limits on the Wilson coefficients, shown in \cref{fig:fit-summary}. It is worth noting that we perform an idealised fit, i.e.\ we do not consider the practical aspects related to the tagging of the vector bosons, the impact of experimental selection cuts on their decay products, or the reconstruction of the observables we consider. 

We compute the NLO QCD corrections, $\NLO_1$ (\cref{sec:rge}), for the SM, interference and squared terms with {\sc MadGraph}~\cite{Alwall:2014hca,Frederix:2018nkq} and the SMEFT@NLO model~\cite{Degrande:2020evl}, at fixed order, with the inputs \eqref{eq:inputs}, the PDF set, the scales and the fiducial cuts \eqref{eq:fiducial-cuts} given above. At NLO, $H_T$ also includes the transverse momentum of the emitted parton. We consider $c^{(3)}_{\varphi q}$, $c^{(-)}_{\varphi q}$, $C_{\varphi u}$, $C_{\varphi d}$ and $C_W$ in $W^+W^-$ production, and $c^{(3)}_{\varphi q}$ and $C_W$ in $W^+Z$ production. Since $gb\to W^+W^-b$ contains resonant $tW$ production, we compute $\NLO_1$ for $W^+W^-$ production without $b$ quarks in the initial state; $b\bar b\to W^+W^-$ thus enters at LO only, and we do not consider $c^{(-)}_{\varphi Q}$, which enters only through channels with $b$ quarks in the initial state. We apply a dynamic jet veto, which rejects events with a parton of transverse momentum above half that of the softer boson. At NLO this is the condition $p_T(VV)<p_T(V)/2$ of Ref.~\cite{Franceschini:2017xkh}, with $p_T(V)$ the smaller of the two boson transverse momenta. The veto removes the configurations in which a hard parton recoils against the $W^+$ and the other boson is soft or collinear~\cite{Rubin:2010xp,Campanario:2012fk}. In the tail of the inclusive $p_T(W^+)$ distribution, these configurations make the NLO QCD corrections to the SM much larger than its LO, the giant $K$-factors of Ref.~\cite{Rubin:2010xp}, already observed in the NLO calculations of Refs.~\cite{Frixione:1992pj,Frixione:1993yp}. We therefore give the fit results with the veto, for both distributions.

\par In each bin and for each term $(j)$ we combine $\NLO_1^{(j)}$ with $\EWSL^{(j)}$ in two ways~\cite{Grazzini:2019jkl}: multiplicatively, $K^{(j)}(\LO^{(j)}+\EWSL^{(j)})$ with $K^{(j)}=1+\NLO_1^{(j)}/\LO^{(j)}$, and additively, $\LO^{(j)}+\NLO_1^{(j)}+\EWSL^{(j)}$. Following Ref.~\cite{Grazzini:2019jkl}, we take the multiplicative combination as the nominal prediction. The two combinations differ by $\NLO_1^{(j)}\EWSL^{(j)}/\LO^{(j)}$, a term of relative ${\cal O}(\alpha_s\alpha)$, i.e.\ of the order of the mixed QCD--EW corrections, which we do not compute; we take half this difference as the uncertainty due to these missing corrections. We apply no EWSL to the interference of $O_W$ (\cref{sec:helicity-consequences-v2}); the two combinations then coincide for this term, and its mixed corrections are not estimated. 

\par We fit one coefficient at a time, either with the interference alone (linear fit) or with the squared term as well (linear+quadratic fit), to pseudo-data given by the nominal SM prediction, i.e.\ the SM at NLO QCD with the EWSL, combined as above, for 3~ab$^{-1}$ at the HL-LHC. For $c^{(3)}_{\varphi q}$ and $C_W$, we fit $W^+W^-$ and $W^+Z$ production together. 
Our 13.6~TeV predictions are for stable $W$ and $Z$ bosons; we obtain the numbers of events by multiplying them by the branching ratios into electrons and muons~\cite{ParticleDataGroup:2026mpi}, 2.28\% for $W^+W^-\to e^\pm\mu^\mp\nu\bar\nu$ and 1.44\% for $W^+Z\to\ell^+\nu\,\ell'^+\ell'^-$ with $\ell,\ell'=e,\mu$, and we apply no lepton cuts and no efficiencies. 

The bins are 100~GeV wide, from 100~GeV in $p_T(W^+)$ and from 400~GeV in $m_{VV}$ up to 2.1 and 4~TeV, respectively, and we merge the highest bins until each contains at least ten SM events (in the fits, the last bin starts at 0.9--1.1~TeV in $p_T(W^+)$ and at 2.7--3.1~TeV in $m_{VV}$), so that the statistical uncertainty of each bin is approximately Gaussian, as the $\chi^2$ assumes. In each bin, the $\chi^2$ combines the statistical uncertainty of the pseudo-data with a systematic uncertainty of 5\%, uncorrelated between bins, as in Ref.~\cite{Franceschini:2017xkh}. Three nuisance parameters describe the theory uncertainties: the variations of $\mu_R$ and of $\mu_F$ by factors of two, and the missing mixed corrections. Each of them shifts the prediction in all bins at once, in $W^+W^-$ and $W^+Z$ alike, and we minimise the $\chi^2$ over them, with a Gaussian constraint on each. The 95\% CL interval contains the values of the coefficient with $\Delta\chi^2<3.84$, where $\Delta\chi^2$ is measured from the minimum. \par We compare two predictions at NLO QCD, fitted to the same pseudo-data: with the EWSL on the SM and SMEFT terms, and with the EWSL on the SM only. \Cref{fig:fit-summary} shows the resulting limits.
With the EWSL on the SMEFT terms, the limits are 20--50\% weaker in the linear+quadratic fit and, for the current operators, up to about 80\% weaker in the linear fit, so that fits with the EWSL on the SM only overestimate the sensitivity to these operators. Since we apply no EWSL to the interference of $O_W$, the linear limits on $C_W$ do not change. 

Apart from the linear fits of $C_W$, varying the scales of the SMEFT terms alone in fits without nuisance parameters moves the ends of the intervals by at most a few percent of the limit, whereas their EWSL move them by about 15--35\%. Ref.~\cite{Gillies:2026mvf} also found weaker limits on bosonic operators in $W^+W^-$ production at the HL-LHC, applying the EW Sudakov suppression of the SM to the SMEFT contributions; for the operators we study, the relative corrections of the SMEFT terms differ from that of the SM (\cref{sec:results-ww,sec:results-wz}). 

\Cref{fig:fit-summary} also shows the limits at NLO QCD without EWSL, obtained with the SM at NLO QCD as pseudo-data and with the nuisance parameters of $\mu_R$ and $\mu_F$ only. In the linear+quadratic fit, the EWSL on the SM alone make the limits 8--14\% stronger than these, because they reduce the SM prediction, and with it the statistical and systematic uncertainties, whilst the SMEFT terms stay the same; with the EWSL on the SM and SMEFT terms, the limits are 6--30\% weaker than those at NLO QCD only. In the linear fit, the EWSL on the SM alone also make the limits 2--15\% stronger, with one exception: the limit on $C_{\varphi d}$ from the $p_T(W^+)$ distribution is 3\% weaker. Two effects compete: the EWSL reduce the SM prediction and so strengthen the limits, but they also introduce the third nuisance parameter, that of the mixed corrections, which weakens them. For this limit the second effect is slightly larger.

The dashed lines show the limits with HBR at LO, inclusive in the radiated boson as in \cref{sec:results-hbr}, added to the pseudo-data and, in the prediction, to the same terms as the EWSL: to the SM only, or to the SM and SMEFT terms apart from the interference of $O_W$. HBR moves the limits by at most 15\%, and with the EWSL and HBR on the SMEFT terms the limits remain 20--35\% weaker than with both on the SM only in the linear+quadratic fit and, for the current operators, 30--70\% weaker in the linear fit.

The $K$-factors of the SMEFT terms differ from that of the SM, and NLO QCD reverses the sign of the interference of $O_W$ at high $p_T(W^+)$ (above 0.2--0.3~TeV with the jet veto). Rescaling the SMEFT terms with the $K$-factor of the SM would therefore distort the limits and, in the linear fit of $C_W$, reverse the sign of a fitted signal.

\subsection{\texorpdfstring{$\mu^+\mu^-\to W^+W^-$}{mu+ mu- -> W+ W-} at a muon collider}\label{sec:results-muon} 
\begin{figure}[ht] 
\centering 
\includegraphics[width=\textwidth]{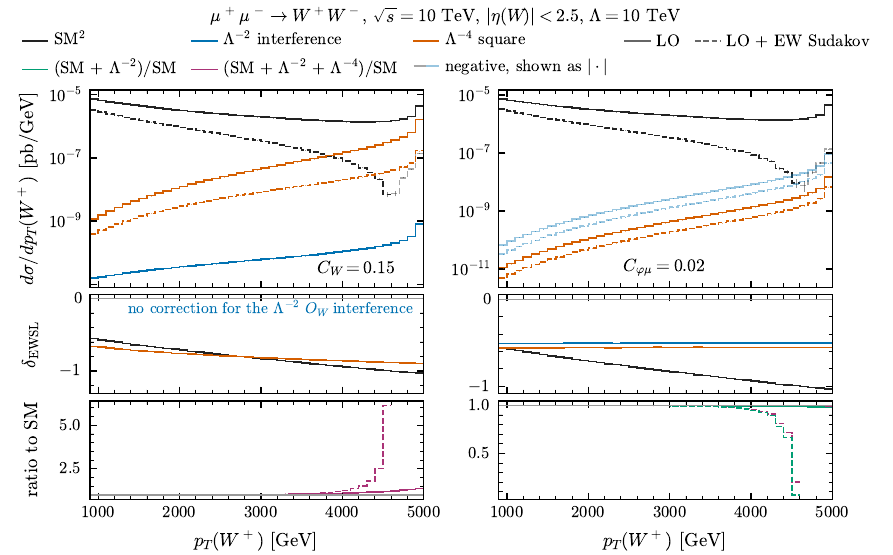} \caption{Distributions in $p_T(W^+)$ for $\mu^+\mu^-\to W^+W^-$ at $\sqrt s=10$~TeV with $|\eta(W^\pm)|<2.5$, for $C_W$ (left) and $C_{\varphi\mu}$ (right) at their benchmark values, with $\Lambda=10$~TeV. The panels are as in \cref{fig:WW-cpq3i}. The interference of $O_W$ is shown, and enters the ratios with the Sudakov corrections, at LO only (\cref{sec:helicity-consequences-v2}). Above $p_T(W^+)\simeq4.6$~TeV, $\delta_{\rm EWSL}<-1$ for the SM, i.e.\ the Sudakov correction is larger in size than the LO cross section: the SM prediction with the Sudakov corrections is negative and shown as its absolute value, and the ratios to the SM with the Sudakov corrections are not shown; just below, where this prediction approaches zero, they depart steeply from one. For $C_{\varphi\mu}$, and for $C^{(1)}_{\varphi l_2}$ in \cref{fig:mumu-WW-l2}, the interference is negative and is shown as its absolute value.} \label{fig:mumu-WW} \end{figure}

\begin{figure}[ht] \centering \includegraphics[width=\textwidth]{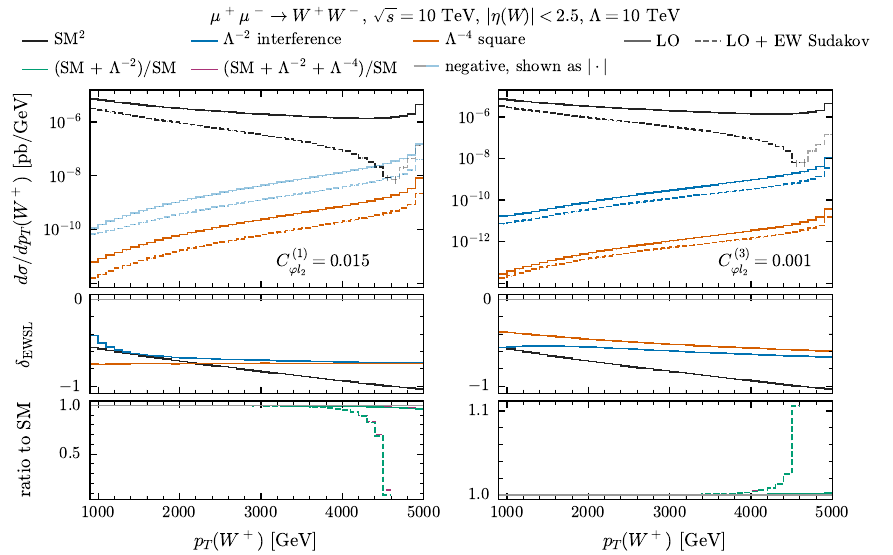} \caption{As \cref{fig:mumu-WW}, for $C^{(1)}_{\varphi l_2}$ (left) and $C^{(3)}_{\varphi l_2}$ (right).} \label{fig:mumu-WW-l2} \end{figure}

We generate $\mu^+\mu^-\to W^+W^-$ at $\sqrt s=10$~TeV with the implementation, inputs and $\SDKw$ scheme used for the LHC, and with $C_W=0.15$, as at the LHC, and the benchmark values \begin{equation} C^{(1)}_{\varphi l_2}=0.015,\qquad C^{(3)}_{\varphi l_2}=0.001,\qquad C_{\varphi\mu}=0.02, \label{eq:benchmarks-muon} \end{equation} which also lie inside the individual 95\% credible intervals of Ref.~\cite{Celada:2024mcf} for $\Lambda=1$~TeV. We set $\Lambda=\sqrt s=10$~TeV, instead of 1~TeV as at the LHC, so that $C_is/\Lambda^2=C_i\le0.15$. The beams are unpolarised, i.e.\ we average over the helicities of the incoming muons, and we do not include initial-state radiation, so that $m_{WW}=\sqrt s$ in every $2\to2$ event. We require $|\eta(W^\pm)|<2.5$. \Cref{fig:mumu-WW,fig:mumu-WW-l2} show the distributions in $p_T(W^+)$ for $C_W$ and $C_{\varphi\mu}$, and for $C^{(1)}_{\varphi l_2}$ and $C^{(3)}_{\varphi l_2}$. As at the LHC, we discuss HBR separately, at the end of this subsection. 
  
\unskip At fixed $\sqrt s$, a larger $p_T(W^+)$ means a larger scattering angle. Apart from the rise in the last bins, where the Jacobian $d\theta/dp_T$ diverges at $\theta=90^\circ$, the SM distribution falls with $p_T(W^+)$, since the $t$-channel neutrino exchange sends most of the $W$ bosons close to the beam. The squared terms, and the interference terms of the current operators, are instead distributed approximately as $\sin^2\theta$, like the $s$-channel production of a spin-one state, and they are largest at high $p_T(W^+)$. The Sudakov corrections are large. For the SM, $\delta_{\rm EWSL}$ grows in size with $p_T(W^+)$ and reaches $-100\%$ in the highest bins, and the correction to the squared term of $C_W$ also grows in size with $p_T(W^+)$. For $C_{\varphi\mu}$, $\delta_{\rm EWSL}$ hardly depends on $p_T(W^+)$. The right-handed muon couples only to the photon and the $Z$ boson, so that its interference receives no charged SSC terms, which depend on the scattering angle. Its neutral SSC terms are odd under $\theta\to\pi-\theta$, since the $W^+$ and the $W^-$ have opposite couplings to the photon and to the $Z$ boson, and they cancel in the distribution in $p_T(W^+)$, to which $\theta$ and $\pi-\theta$ contribute equally. Above $p_T(W^+)\simeq1.1$~TeV, $\delta_{\rm EWSL}$ is smaller in size than for $C^{(1)}_{\varphi l_2}$, since the right-handed muon carries only hypercharge. Above $p_T(W^+)\simeq3$~TeV, the SM correction is the largest in size, so that the Sudakov corrections increase the deviations of the ratios of the SMEFT to the SM predictions from one. The interference contribution of each of the coefficients $C^{(1)}_{\varphi l_2}$ and $C_{\varphi\mu}$ is negative, so that the ratio of the sum of the SM and the interference to the SM falls below one as $p_T(W^+)$ grows, by 1--2\% at LO for $p_T(W^+)=4.5$~TeV; with the Sudakov corrections it falls steeply above $p_T(W^+)\simeq4$~TeV, where the SM prediction with the Sudakov corrections approaches zero.
Where $\delta_{\rm EWSL}$ approaches $-1$, the fixed-order expansion breaks down, since the higher-order logarithms are of order one, and the EWSL must be resummed~\cite{Chiu:2007yn,Chiu:2007dg,Chiu:2009mg,Chen:2022msz}. There, our one-loop results show how large the EWSL are, but they are not a reliable prediction of the cross section. EW corrections and HBR at a high-energy muon collider are also studied in Ref.~\cite{Ma:2024ayr}. 
The middle panels do not depend on the benchmark values, since the Sudakov correction and the LO value of each term scale with the same power of the coefficient.

We do not derive expected limits at the muon collider, since a fit there requires resummed predictions for the SM and the SMEFT terms, which are beyond the scope of this work. Ref.~\cite{Ma:2024ayr} concludes that at 10~TeV a resummation is needed in some SM distributions to obtain positive cross sections, and approximates it by a simple exponentiation, $\exp(\delta_{\rm EWSL})$. For our SM prediction, replacing $1+\delta_{\rm EWSL}$ by $\exp(\delta_{\rm EWSL})$ turns the correction of $-100\%$ at $p_T(W^+)\simeq4.6$~TeV into one of $-63\%$. Ref.~\cite{Chen:2022msz} derives projected limits at lepton colliders with energies between 3 and 30~TeV on several new-physics scenarios. It resums the double logarithms and, only in the cross sections in which the emission of additional $W$ and $Z$ bosons and hard photons is vetoed, includes the single logarithms at one loop, which it finds to be sizeable; our results include the double and the single logarithms at one loop, for the SM and, apart from the interference of $O_W$, for the SMEFT terms, but are not resummed. 

\par
\begin{figure}[ht] 
\centering \includegraphics[width=\textwidth]{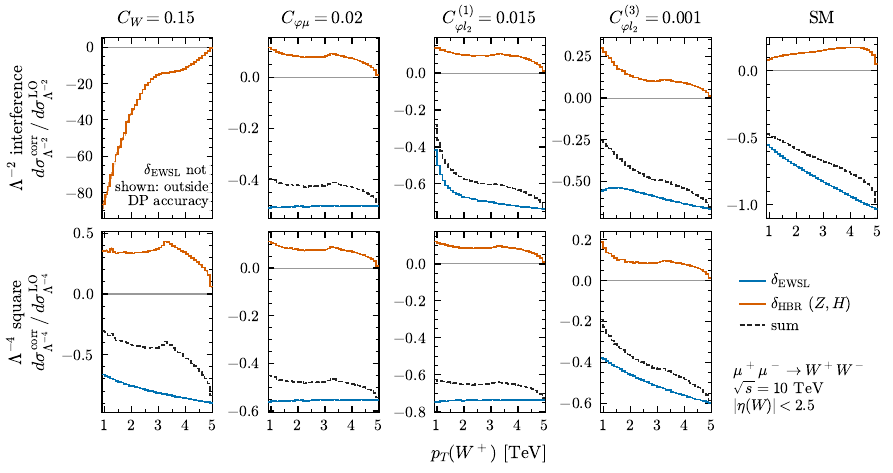} 
\caption{Relative corrections to $\mu^+\mu^-\to W^+W^-$ at $\sqrt s=10$~TeV with $|\eta(W^\pm)|<2.5$ and, for HBR, $m_{WW}>8$~TeV, in bins of $p_T(W^+)$, for each coefficient at its benchmark value: EW Sudakov correction $\delta_{\rm EWSL}$ (blue), heavy-boson radiation $\delta_{\rm HBR}$ (orange) and their sum (dashed), for the ${\cal O}(\Lambda^{-2})$ interference (upper panels) and the ${\cal O}(\Lambda^{-4})$ squared term (lower panels), each divided by the LO value of the same term. The last column shows the same for the SM cross section. For $C_W$, $\delta_{\rm EWSL}$ of the interference is not shown (\cref{sec:helicity-consequences-v2}). Error bars show the Monte Carlo uncertainty.} \label{fig:mumu-HBR} \end{figure}

 \paragraph{Heavy-boson radiation.} We also compute HBR at LO, as $\mu^+\mu^-\to W^+W^-V$ with $V=Z,H$, with the inputs given above. Charge conservation forbids the emission of a single $W$ boson. 
We require $|\eta(W^\pm)|<2.5$ for the two $W$ bosons and $m_{WW}>8$~TeV, which at fixed $\sqrt s$ limits the energy of the radiated boson to below 1.8~TeV; we apply no other cut to it. The same cut causes the peak of $\delta_{\rm HBR}$ at $p_T(W^+)\simeq3.2$~TeV in \cref{fig:mumu-HBR}, which is most visible for the squared term of $O_W$.\unskip\footnote{With the boson masses neglected, energy--momentum conservation, $p_{\mu^+}+p_{\mu^-}=(\sqrt s,\vec 0)$, gives $E_{W^+}=(m_{WW}^2+m_{W^+V}^2)/(2\sqrt s)>(8~{\rm TeV})^2/(2\sqrt s)=3.2$~TeV, where the lower limit is approached when $m_{WW}$ is at the cut and the radiated boson is collinear to the $W^+$. The $W^+$ bosons of a given energy pile up just below $p_T(W^+)=E_{W^+}$, in the Jacobian peak of those emitted perpendicular to the beam. At LO this peak lies at $\sqrt s/2=5$~TeV, whereas in the HBR events it lies between 3.2 and 5~TeV, so that the HBR distribution changes slope at $p_T(W^+)\simeq3.2$~TeV, where the LO one is smooth.}

\Cref{fig:mumu-HBR} compares $\delta_{\rm HBR}$ with $\delta_{\rm EWSL}$ as a function of $p_T(W^+)$, with each correction divided by the LO value of the same term, as in \cref{fig:HBR-grid}. For the SM, $\delta_{\rm HBR}$ stays below 20\%, whereas $\delta_{\rm EWSL}$ goes from about $-55\%$ to about $-100\%$, so that HBR compensates at most a fifth of the Sudakov correction. For the current operators, $\delta_{\rm HBR}$ is positive for both terms, about 10--30\% in the lowest bin and about 1\% in the highest; above $p_T(W^+)\simeq2$~TeV, HBR compensates at most about a quarter of the Sudakov corrections, as at the LHC above $m_{WW}\simeq2$~TeV. For the squared term of $O_W$, $\delta_{\rm HBR}$ is about 33--43\% below $p_T(W^+)\simeq4$~TeV, where HBR compensates about 40--55\% of the Sudakov correction, and it falls in the highest bins. The interference of $O_W$ again receives an HBR contribution of the opposite sign to the LO interference. Apart from the highest bin, this contribution is larger in size than the LO interference, by a factor of about 90 in the lowest bin, so that their sum is negative in all bins but the last. Relative to the SM at LO, however, this HBR contribution is at most 0.1\% in size. 

\section{Summary and conclusions}
\label{sec:conclusions} We have studied the one-loop EW corrections in the SMEFT to $W^+W^-$ and $W^\pm Z$ production at high energies, for the current operators and the triple-gauge operator $O_W$, which give the largest energy growth in fermion--antifermion annihilation. Unlike the four-fermion operators of Ref.~\cite{ElFaham:2024egs}, these operators modify the vertices at which soft and collinear gauge bosons are emitted. For a single insertion, the loops in which the operator sits at such a vertex change the IR logarithms only by terms of relative order $M_W^2/\Lambda^2$ or $v^2/\Lambda^2$, and the contributions of the operator to the renormalisation of the SM parameters are suppressed in the same way. At our accuracy, i.e.\ for the EWSL that, relative to the SM LO, are of order $\alpha\log^k(s/M_W^2)$, $k=1,2$, times $s/\Lambda^2$ for the interference and times $s^2/\Lambda^4$ for the squared term, the DP algorithm applied to the SMEFT Born amplitudes therefore gives the complete EWSL for Wilson coefficients defined at the scale $\mu_{\rm EFT}\simeq\sqrt s$. Explicit checks of the collinear and soft limits for $O_W$ and for the current operators support this power counting (\cref{app:validation}). \par The DP algorithm requires Born amplitudes that are not mass suppressed. From the energy scaling of the helicity amplitudes, the current operators contribute at our accuracy through the interference and the squared term with two longitudinal gauge bosons, and $O_W$ only through its squared term. The interference of $O_W$ involves mass-suppressed SM amplitudes, and we do not include its EWSL.  The relative corrections to the SMEFT contributions differ in general from those to the SM. Mainly, the two populate different external states: at high energy the SM cross section is dominated by transverse gauge bosons, the SMEFT contributions of the current operators by longitudinal ones, and those of $O_{\varphi u}$, $O_{\varphi d}$ and $O_{\varphi\mu}$ involve only right-handed fermions, which carry only hypercharge; the double logarithms, which depend on the SU(2) and hypercharge quantum numbers of the external particles, are smaller for these states. Even for the same external states, the relative corrections differ, since the non-diagonal terms involve the Born amplitudes of SU(2)-rotated processes, in which the operators enter through different combinations of Wilson coefficients, and $\delta_{\rm PR}$ depends on how each Born amplitude depends on the SM parameters.

We have implemented these corrections in {\sc MadGraph}. At the LHC, the relative corrections depend on the operator, on the process and on the observable, but not on the value of the coefficient, since the Sudakov correction and the LO value of each term scale with the same power of it. Above $p_T(W^+)\simeq0.8$~TeV, the interference and the squared term of the current operators in $W^+W^-$ production, and the squared term of $c^{(3)}_{\varphi q}$ in $W^+Z$ production, have a smaller relative correction than the SM, so that the Sudakov corrections enlarge the deviations from the SM; the interference of $c^{(3)}_{\varphi q}$ in $W^+Z$ production has almost the same relative correction as the SM. For the squared term of $O_W$, the correction is almost $-50\%$ at $m_{VV}\simeq3.5$~TeV in $W^+W^-$ production and at $m_{VV}\simeq3$~TeV in $W^+Z$ production, against around $-40\%$ and $-30\%$ for the SM. A correction factor computed in the SM therefore cannot be carried over to the SMEFT contributions.
 
Heavy-boson radiation (HBR), the real emission of an additional $W$, $Z$ or Higgs boson, is formally of the same order as the EWSL and can compensate them in part, to an extent that depends on the event selection; since the initial state is not an SU(2) singlet, the compensation is not complete even for observables inclusive in the radiated bosons. We have computed HBR at LO, for the SM, the interference and the squared terms, and kept it separate from the EWSL. At high energies, HBR compensates only part of these corrections: in $W^+W^-$ production above $m_{WW}\simeq2$~TeV, at most about a quarter for the current operators and between about 40\% and 60\% for the squared term of $O_W$.

\par In a fit to HL-LHC pseudo-data at NLO QCD, the EWSL of the SMEFT terms weaken the expected limits,
with a dynamic jet veto, by 23--46\% in the linear+quadratic fit and, for the current operators, by 36--81\% in the linear fit, so that fits with the EWSL on the SM only overestimate the sensitivity to these operators. Apart from the linear fit of $C_W$, whose limits the EWSL do not change, varying the scales of the SMEFT terms alone, in fits without nuisance parameters, moves the ends of the intervals by at most  3.3\% of the limit, against 14--35\% for their EWSL in the same fits. Adding HBR, inclusive in the radiated boson, moves the limits by at most 15\%, and with the EWSL and HBR on the SMEFT terms the limits remain 20--34\% weaker than with both on the SM only in the linear+quadratic fit and, for the current operators, 31--68\% weaker in the linear fit.
  
\par At a muon collider with $\sqrt s=10$~TeV, $\delta_{\rm EWSL}$ of the SM in $\mu^+\mu^-\to W^+W^-$ reaches $-100\%$ in the highest $p_T(W^+)$ bins, and HBR with $m_{WW}>8$~TeV compensates at most a fifth of it. Above $p_T(W^+)\simeq3$~TeV, the SM correction is the largest in size, so that the Sudakov corrections increase the deviations of the ratios of the SMEFT to the SM predictions from one. Where $\delta_{\rm EWSL}$ approaches $-1$, the EWSL must be resummed. 

In summary, the EWSL of the SMEFT contributions must be computed for each operator and cannot be obtained from those of the SM. At the accuracy we target, the DP algorithm applied to the SMEFT Born amplitudes gives them completely, and fits that apply them to the SM only overestimate the sensitivity to the current operators, by up to a factor of 1.8 in the linear fit. 

Several extensions are natural. The EWSL of the interference of $O_W$ involve mass-suppressed amplitudes and require a calculation beyond the DP algorithm. In observables sensitive to the azimuthal angles of the decay products, instead, this interference grows with energy through amplitudes that are not mass suppressed, and its EWSL can be obtained with the DP algorithm if the spin correlations of the decays are retained; the HBR contribution to this interference, of order one relative to $\LO^{(6)}$ at a few TeV, indicates that the corrections relative to $\LO^{(6)}$ can be large. Without a jet veto, the tail of the $p_T(W^+)$ distribution is dominated by configurations with a hard jet, and the  EW corrections to these configurations would be needed to include this distribution in a fit. At a muon collider, the EWSL must be resummed, including the single logarithms and the SMEFT terms. The same approach applies to the processes that enter our results through the non-diagonal terms, such as $W^\pm\gamma$, $ZZ$, $ZH$ and $W^\pm H$ production, and, together with the Drell--Yan results of Ref.~\cite{ElFaham:2024egs}, to global fits in which the EWSL are applied consistently to the SMEFT terms. Finally, a complete ${\cal O}(\Lambda^{-4})$ prediction also requires the interference of dimension-eight operators with the SM.

\section*{Acknowledgements}
H.F. thanks Jonas Lindert and Giuseppe Ventura for discussions. H.F. is
supported by the European Union under the MSCA fellowship (Grant agreement No.~101208909). G.C., M.D.G., D.P. and M.Z.
acknowledge the financial support by the MUR (Italy), with funds of the European Union (NextGenerationEU), through the
PRIN2022 grant 2022EZ3S3F. During the preparation of this work, the authors used AI-based tools to assist with drafting and editing the text, and cross-checking calculations. The authors reviewed and verified all output and take full responsibility for the content of this article.

\appendix
\crefalias{section}{appendix}\crefalias{subsection}{appendix}\crefalias{subsubsection}{appendix}
\section{Checks of the collinear and soft limits} 
\label{app:validation}
In this appendix we check explicitly how the mass-regulated soft and collinear (Sudakov) logarithms factorise when
dimension-six SMEFT interactions are present. We insert the triple-gauge operator $O_W$ of
\cref{sec:operators-v2}, with coefficient $C_W/\Lambda^2$ as in \cref{eq:notes-2.1}, in a collinear splitting vertex (\cref{sec:TGC-hard-collinear}), and the
current operators in the collinear emission vertex $f\to fV$ of a fermion (\cref{sec:current-operator-collinear-check}). \Cref{app:eikonal}
contains the soft (eikonal) checks. The question we ask is whether such insertions change the coefficients of the logarithms of IR origin, and so invalidate the DP algorithm for the SMEFT. We answer it with tree-level real emission: the logarithms of IR origin in the one-loop correction come from the regions where the exchanged boson is soft or collinear to an external leg, and there the loop contains the same vertex as the emission of a real boson. We check only the emission of a neutral gauge boson. The one exception is the splitting $W^\ast\to WV$ of \cref{sec:TGC-hard-collinear} at $z\to0$, where $z$ is the momentum fraction of the $W$: there the soft boson is the $W$. The emission of a $W^\pm$ turns the Born amplitude into that of an SU(2)-rotated process, as in the charged part of $\delta_{\rm SSC}$ (\cref{sec:ewc}); the power counting that leads to \cref{eq:dNP-IR} does not depend on the charge of the emitted boson, but, apart from the end point $z\to0$ of \cref{sec:TGC-hard-collinear}, we have not checked this case explicitly.

\paragraph{Logic and scope of the checks.} In the SM, the DP algorithm divides the logarithms of IR origin into the leading soft--collinear double logarithms (LSC) and two kinds of single logarithms, the collinear (C) and the subleading soft--collinear (SSC) logarithms. All three come from the regions in which a gauge boson attached to an external leg is soft or collinear: the double logarithm from the overlap of the two regions, the collinear logarithm from the non-soft part of the splitting kernel, and the SSC logarithm, which depends on the angle between two external legs, from a soft boson exchanged between them. The coefficients of these logarithms depend only on the couplings of the external legs to the soft or collinear boson, i.e.\ on their gauge quantum numbers, and, in the collinear logarithms of the scalars and of the third-generation quarks, on the top Yukawa coupling and, in those of the transverse gauge bosons, on the one-loop $\beta$-function coefficients (\cref{sec:ewc} and Ref.~\cite{Denner:2000jv}). A dimension-six insertion in the hard subamplitude, case~(1) of \cref{sec:soft-collinear}, does not change these quantities and therefore receives the SM correction. 
An insertion in a collinear splitting, case~(2), or in a soft-emission vertex, case~(3), could change the coefficients of these logarithms; we check case~(2) in \cref{sec:TGC-hard-collinear,sec:current-operator-collinear-check} and case~(3) in \cref{app:eikonal}. We do not check the SSC logarithm separately. It comes from the region in which the boson exchanged between two external legs is soft. In this region the one-loop integrand is the Born amplitude times one eikonal factor for each of the two legs (\cref{app:eikonal}) and the propagator of the exchanged boson. Each eikonal factor depends on one leg only: the two legs, and so the angle between them, are connected only by the propagator of the exchanged boson and the integral over its momentum, as in the SM. If the dimension-six terms change each eikonal factor only by terms of relative order $C_iM^2/\Lambda^2$, they change the integrand, and hence the SSC logarithm, only by terms of the same order. For $O_W$ one more step is needed, because its vertex, unlike the coupling shift of a current operator, depends on the momentum of the exchanged boson, which is off shell; we give it at the end of \cref{app:eikonal}. The checks are an explicit illustration of the expected factorisation for a single insertion of $O_W$ or of a current operator, not a general proof. Within the limits stated at the beginning of this appendix and below, they confirm \cref{eq:dNP-IR}: the coefficients change only by terms of relative order $C_iM^2/\Lambda^2$, with $M$ an EW boson mass or $v$.
The term $\MzSM\,\dNPEW|_{\rm IR}$ of \cref{eq:LANP} can therefore be neglected at the accuracy of \cref{eq:notes-3.5}, and the logarithms of IR origin are given by $\MzNP\,\dSMEW$, i.e.\ by the DP algorithm with the SM coefficients applied to the SMEFT Born amplitude. This holds (at fixed helicities) for the SMEFT Born amplitudes that are not mass suppressed, and for an interference only if the SM amplitude is not mass suppressed either; this excludes the ${\cal O}(\Lambda^{-2})$ interference of $O_W$ (\cref{sec:ewc}). The checks do not cover $O_{\varphi WB}$, $O_{\varphi D}$, $O_{\varphi G}$ and the dipole operator $O_{tW}$, which are not considered in this work because, in the processes that we study, the amplitudes of $O_{\varphi WB}$, $O_{\varphi D}$ and $O_{tW}$ are mass suppressed and that of $O_{\varphi G}$ has no SM counterpart at tree level (\cref{sec:helicity-consequences-v2}); for a dipole only the soft emission is checked (\cref{app:eikonal}). Single logarithms of UV origin are not part of these checks (\cref{sec:ewc,sec:soft-collinear}): their dimension-six contributions to the renormalisation of the SM parameters are also suppressed by $C_iM^2/\Lambda^2$ (\cref{eq:dNP-UV}), and the renormalisation of the Wilson coefficients multiplies $\MzNP$ and vanishes for $\mu_{\rm EFT}\simeq\sqrt s$.

\subsection{Triple-gauge insertions}
\label{sec:TGC-hard-collinear}
The method is the one used to extract an Altarelli--Parisi splitting function. In a massless gauge theory, two
final-state partons $i$ and $j$ can become collinear. Then the squared amplitude factorises: it becomes a squared
amplitude with one parton less, multiplied by a splitting kernel and divided by the collinear propagator denominator.
Schematically,
\begin{equation}
  |{\cal M}_{n+1}|^2
  \xrightarrow{i\parallel j}
  \frac{1}{s_{ij}}\,
  P_{\widetilde{ij},i}(z)\,
  |{\cal M}_{n}|^2 ,
  \label{eq:AP-factorisation-schematic}
\end{equation}
where $s_{ij}=(p_i+p_j)^2$ and ${\cal M}_n$ is the amplitude in which $i$ and $j$ are replaced by a single parton $\widetilde{ij}$ with momentum $p_i+p_j$. In the collinear limit, $i$ carries a fraction $z$ of the momentum of $\widetilde{ij}$ and $j$ the fraction $1-z$ (we define $z$ precisely in \cref{eq:TGC-Catani-param-explicit}). The function $P_{\widetilde{ij},i}(z)$, the kernel for the
splitting $\widetilde{ij}\to i+j$ in the notation of Ref.~\cite{Catani:2002hc}, is the Altarelli--Parisi splitting
function~\cite{Altarelli:1977zs}. Its indices are the parent and the parton $i$ that carries the fraction $z$.
In the EW theory, the gauge-boson masses screen the collinear singularity~\cite{Chen:2016wkt}. The relevant kinematic region is the quasi-collinear one~\cite{Catani:2002hc}, in which the transverse momentum and the masses are small compared with the energies but not with each other.

We extract the coefficient of the EW collinear logarithm, which we call the hard-collinear Sudakov kernel, for
the splitting of an off-shell vector boson into two on-shell vector bosons,
\begin{equation}
  W^\ast(P) \longrightarrow W(p_W) + V(k_V),
  \label{eq:TGC-splitting}
\end{equation}
where $V$ is a neutral EW gauge boson. The parent momentum is $P=p_W+k_V$. The outgoing particles are on shell, $p_W^2=M_W^2$ and $k_V^2=M_V^2$, and the denominator of the internal propagator, the virtuality $\Delta$ of \cref{sec:soft-collinear}, is
\begin{equation}
  \Delta_C
  \equiv
  P^2-M_W^2
  =
  (p_W+k_V)^2-M_W^2
  =
  2p_W\cdot k_V+M_V^2 .
  \label{eq:TGC-DeltaC}
\end{equation}
In the collinear limit $p_W\parallel k_V$, the scalar product $p_W\cdot k_V$
becomes small. 
For the triple-gauge vertex, we use the convention of all outgoing momenta:
\begin{equation}
  p_1=p_W,
  \qquad
  p_2=-P=-p_W-k_V,
  \qquad
  p_3=k_V .
  \label{eq:TGC-momentum-assignment}
\end{equation}
The SM triple-gauge vertex is
\begin{align}
  V_{\mu_1\mu_2\mu_3}^{\rm SM}(p_1,p_2,p_3)
  =
  c_{\rm SM}
  \big[
  &g_{\mu_1\mu_2}(p_1-p_2)_{\mu_3}
  +
  g_{\mu_2\mu_3}(p_2-p_3)_{\mu_1}
  +
  g_{\mu_3\mu_1}(p_3-p_1)_{\mu_2}
  \big] ,
  \label{eq:TGC-SM-vertex}
\end{align}
and for the dimension-six triple-gauge interaction we use the broken-phase SMEFT Feynman rule~\cite{Dedes:2017zog}
\begin{align}
  V_{\mu_1\mu_2\mu_3}^{O_W}(p_1,p_2,p_3)
  =
  c_{O_W}
  \bigg[
  &p_{3\mu_1}p_{1\mu_2}p_{2\mu_3}
  -
  p_{2\mu_1}p_{3\mu_2}p_{1\mu_3}
  \nonumber\\
  &+
  g_{\mu_1\mu_2}
  \left(
    p_{1\mu_3}\,p_2\cdot p_3
    -
    p_{2\mu_3}\,p_1\cdot p_3
  \right)
  \nonumber\\
  &+
  g_{\mu_2\mu_3}
  \left(
    p_{2\mu_1}\,p_1\cdot p_3
    -
    p_{3\mu_1}\,p_1\cdot p_2
  \right)
  \nonumber\\
  &+
  g_{\mu_3\mu_1}
  \left(
    p_{3\mu_2}\,p_1\cdot p_2
    -
    p_{1\mu_2}\,p_2\cdot p_3
  \right)
  \bigg] .
  \label{eq:TGC-QW-vertex}
\end{align}
The coefficient $c_{\rm SM}$ contains the SM gauge coupling, and $c_{O_W}$ contains the Wilson coefficient of the
triple-gauge operator. We omit the overall phase common to the two Feynman rules, so that $c_{\rm SM}$ and $c_{O_W}$ are real (\cref{eq:TGC-couplings}); this phase cancels in the ratios
below. The $O_W$ vertex $V_{O_W}$ has two more powers of momentum than the SM vertex $V_{\rm SM}$. They come from the
field-strength tensors in the operator. Schematically, $V_{\rm SM}\sim g\,p$ and $V_{O_W}\sim (C_W/\Lambda^2)\,p^3$ (\cref{sec:soft-collinear}). The current
operators of \mbox{\cref{sec:current-operator-collinear-check}} do not change the momentum scaling of the vertex.

We write $V_X^{\rho\beta\mu}$, $X\in \{{\rm SM},O_W\}$, for the vertices of \cref{eq:TGC-SM-vertex,eq:TGC-QW-vertex} with raised indices and $(\mu_1,\mu_2,\mu_3)=(\rho,\beta,\mu)$: the index
$\rho$ belongs to the outgoing $W(p_W)$, $\mu$ to the emitted $V(k_V)$ and $\beta$ to the internal line. A hard source
produces the off-shell $W^\ast$. We describe this source by a polarisation vector $\varepsilon(P,\lambda_P)$ of the parent.
Up to an overall phase, which cancels in the ratios below, the amplitude is
\begin{equation}
  {\cal M}_X
  =
  \frac{
    V_X^{\rho\beta\mu}\,
    \varepsilon_\beta(P,\lambda_P)\,
    \varepsilon_{\rho}^{*}(p_W,\lambda_W)\,
    \varepsilon_{\mu}^{*}(k_V,\lambda_V)
  }{
    \Delta_C
  },
  \qquad
  X\in\{{\rm SM},\,O_W \}.
  \label{eq:TGC-open-amplitude}
\end{equation}
We call this diagram, in which the $W^\ast$ from the hard process splits into $W$ and $V$ at the triple-gauge vertex, the splitting diagram. 

Diagrams without a propagator that carries $p_W+k_V$ have no factor $1/\Delta_C$ and are not enhanced when $W\parallel V$.
Each polarisation vector of the parent is orthogonal to $P$, since we take the hard source to be a conserved current, as for the massless quarks that produce the $W^\ast$ in the process of \cref{eq:TGC-all-pol} below (a source that is not conserved also couples, through its component along $P$, to the longitudinal parent, whose polarisation vector is $\varepsilon_L(P)\simeq P/M_W$ at high energy, i.e.\ to a Goldstone boson, which we do not test; see the text before \cref{eq:TGC-all-pol}; the $O_W$ vertex vanishes when contracted with $P$, so $O_W$ reaches a longitudinal parent only through the ${\cal O}(M_W/E)$ remainder of $\varepsilon_L(P)$, as it reaches the outgoing longitudinal bosons). 
The term $P^\beta P^\alpha/M_W^2$ of the propagator numerator
therefore does not contribute: contracted with the source it gives $P^\beta\,(P\cdot\varepsilon(P,\lambda_P))/M_W^2=0$, and \cref{eq:TGC-open-amplitude} is the same in unitary gauge and in 't~Hooft--Feynman
gauge.

\begin{figure}[t]   \centering   \includegraphics[width=\textwidth]{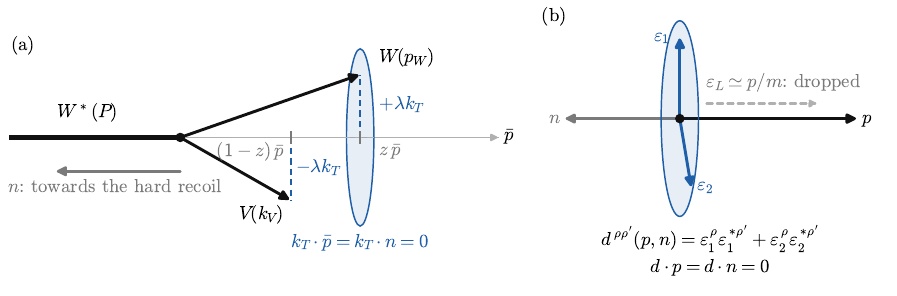}   \caption{(a) Quasi-collinear kinematics of the splitting $W^\ast(P)\to W(p_W)\,V(k_V)$,   \cref{eq:TGC-Catani-param-explicit}. The vector $\bar p$ gives the collinear direction and $n$ points along the hard   recoil. The two bosons share the forward momentum in the fractions $z$ and $1-z$ and receive opposite transverse momenta   $\pm\lambda k_T$ in the plane orthogonal to $\bar p$ and $n$. (b) The light-cone projector of \cref{eq:TGC-lightcone-sum}: of the three polarisation states of a vector   boson with momentum $p$, it keeps the two transverse states orthogonal to both $p$ and $n$, drawn as the linear polarisations $\varepsilon_{1,2}$, and drops   the longitudinal state $\varepsilon_L\simeq p/m$.}   \label{fig:collinear-kinematics} \end{figure}

For an on-shell massive vector with momentum $p$ ($p^2=m^2$), the sum over its three physical polarisation states is 
\begin{equation}
  \sum_{\lambda}
  \varepsilon^\rho(p,\lambda)\,\varepsilon^{*\rho'}(p,\lambda)
  =
  -g^{\rho\rho'}
  +
  \frac{p^\rho p^{\rho'}}{m^2}.
  \label{eq:massive-polarisation-sum}
\end{equation}
At high energy, the longitudinal polarisation vector is
approximately $p^\rho/m$, so it grows like $E/m$. In a single diagram, the contribution of the longitudinal states is not
gauge invariant. Its $p^\rho p^{\rho'}/m^2$ terms grow like $E^2/m^2$, and they cancel only in the sum over all diagrams.
We therefore use the splitting diagram alone only for the two transverse polarisations. It gives the kernel as an analytic function of $z$ and the masses, independent of the hard process. The longitudinal states of the outgoing bosons need all diagrams of a given process, and we include them later in this subsection, with the complete amplitudes of one process (\cref{eq:TGC-all-pol}).  The two transverse states of a massive boson are defined only with respect to a second direction besides its momentum $p$, which we fix with a light-like reference vector $n$. The sum $\sum_{\lambda=\pm1}\varepsilon^\rho(p,\lambda)\,\varepsilon^{*\rho'}(p,\lambda)$ over the two polarisations orthogonal to both
$p$ and $n$ is the light-cone projector~\cite{Srivastava:2002mw,Coradeschi:2012iu}
\begin{equation}
  d^{\rho\rho'}(p,n)
  =
  -g^{\rho\rho'}
  +
  \frac{p^\rho n^{\rho'}+n^\rho p^{\rho'}}{p\cdot n}
  -
  \frac{m^2\,n^\rho n^{\rho'}}{(p\cdot n)^2}\,,
  \qquad
  d^{\rho\rho'}p_{\rho'}=d^{\rho\rho'}n_{\rho'}=0\,.
  \label{eq:TGC-lightcone-sum}
\end{equation}
We use the projector for all three bosons, with the vector $n$ of \cref{eq:TGC-Catani-param-explicit} below and, for the parent, with $m^2$ replaced by $P^2=M_W^2+\Delta_C$, because the parent is off shell; \cref{fig:collinear-kinematics}b shows the two states that it keeps.  With this sum (light-cone gauge~\cite{Catani:1999ss,Collins:1989gx}), the splitting diagram alone gives the collinear limit of the
transverse states.
Summed over the transverse states and averaged over the azimuth of the splitting, the squared amplitudes are
\begin{equation}
  \sum|{\cal M}_X|^2
  =
  \frac{1}{\Delta_C^2}\,
  V_X^{\rho\beta\mu}\,
  V_X^{\rho'\beta'\mu'\,*}\,
  d_{\beta\beta'}(P,n)\,
  d_{\rho\rho'}(p_W,n)\,
  d_{\mu\mu'}(k_V,n) ,
  \label{eq:TGC-squared-amplitude}
\end{equation}
and the linear SMEFT contribution is the SM--$O_W$ interference, $2\,{\rm Re}\big(\sum{\cal M}_{\rm SM}\,{\cal M}_{O_W}^{*}\big)$, with
$V_{\rm SM}V_{O_W}^*+V_{O_W}V_{\rm SM}^*$ in place of $V_XV_X^*$. 
 \Cref{eq:TGC-squared-amplitude} sums over the two transverse helicities of the parent incoherently. A hard process produces the parent in a superposition of these helicities, and its squared amplitude also contains products of splitting amplitudes with $\lambda_P=+1$ and $\lambda_P=-1$, the spin correlations of the splitting of a vector boson~\cite{Catani:1999ss}. They do not change the coefficient of the logarithm. Summed over the transverse states of $W$ and $V$, the kernel is the same for $\lambda_P=+1$ and $\lambda_P=-1$, by parity, which the SM and the $O_W$ vertices conserve; the incoherent sum is therefore the hard squared amplitude times this kernel, for any hard process. The products of amplitudes with different $\lambda_P$ depend on the azimuth $\phi$ of $k_T$ (\cref{eq:TGC-Catani-param-explicit}) through $\cos2\phi$ and $\sin2\phi$ and vanish in the integral over $\phi$. \par To normalise, we use the lower-point amplitude ${\cal M}_0$, the analogue of ${\cal M}_n$ in \cref{eq:AP-factorisation-schematic}: when we remove the emitted vector $V(k_V)$, the same source
produces the on-shell $W(p_W)$ directly, with ${\cal M}_0=\varepsilon_\beta(p_W,\lambda_P)\,\varepsilon^{*\beta}(p_W,\lambda_W)$, i.e.\ with the polarisation vectors of the source taken at $p_W$ in place of $P$. With the same polarisation sums, the squared amplitude of this lower-point process is
$\sum|{\cal M}_0|^2=d_{\beta\beta'}(p_W,n)\,d^{\beta\beta'}(p_W,n)=2$, the number of transverse states.  
We divide by it and by the vertex normalisations, and define
\begin{equation}
  R_{\rm SM}
  =
  \frac{\sum|{\cal M}_{\rm SM}|^2}{2\,c_{\rm SM}^2},
  \qquad
  R_{O_W}
  =
  \frac{\sum|{\cal M}_{O_W}|^2}{2\,c_{O_W}^2},
  \qquad
  R_{\rm int}
  =
  \frac{
    2\,{\rm Re}\big(\sum{\cal M}_{\rm SM}\,{\cal M}_{O_W}^\ast\big)
  }{
    2\,c_{\rm SM}c_{O_W}
  } .
  \label{eq:TGC-ratios}
\end{equation}

We describe the collinear kinematics with the Sudakov decomposition (see e.g.\ Eq.~(4.2) of Ref.~\cite{Catani:2002hc}), in which each momentum is written as a component along the collinear direction $\bar p$, a component along a light-like reference vector $n$ and a component $k_T$ transverse to both, with a
scaling parameter $\lambda$ for the transverse momentum; unlike in the quasi-collinear limit of Ref.~\cite{Catani:2002hc}, the masses are not scaled:
\begin{align}
  p_W^\mu
  &=
  z\,\bar p^\mu
  +
  \lambda k_T^\mu
  -
  \frac{
    \lambda^2 k_T^2+z^2 m_{WV}^2-M_W^2
  }{z}\,
  \frac{n^\mu}{2\bar p\cdot n},
  \nonumber\\
  k_V^\mu
  &=
  (1-z)\bar p^\mu
  -
  \lambda k_T^\mu
  -
  \frac{
    \lambda^2 k_T^2+(1-z)^2 m_{WV}^2-M_V^2
  }{1-z}\,
  \frac{n^\mu}{2\bar p\cdot n},
  \label{eq:TGC-Catani-param-explicit}
\end{align}
where the vectors are defined by the conditions
\begin{equation}
  \bar p^2=m_{WV}^2,
  \qquad
  k_T^2=-k_T^{2,\rm pos},
  \qquad
  \bar p\cdot k_T=0,
  \qquad
  n\cdot k_T=0,
  \qquad
  n^2=0 .
\end{equation}
The vector $k_T$ is space-like, and $k_T^{2,\rm pos}>0$ is the squared transverse momentum in a frame in which the spatial parts of $\bar p$ and $n$ lie along one axis. The on-shell conditions $p_W^2=M_W^2$ and $k_V^2=M_V^2$ fix the coefficients of $n^\mu$. The vector $\bar p$ is time-like
and points along the collinear direction. Its mass $m_{WV}$ is an auxiliary parameter, called the parent mass in
Ref.~\cite{Catani:2002hc}, and it cancels in all the results below. The vector $n$ is light-like, and we take it along the
hard recoil (\cref{fig:collinear-kinematics}a). The exactly collinear configuration is $\lambda=0$. 

With \cref{eq:TGC-DeltaC}, the collinear denominator becomes
\begin{equation}
  \Delta_C(\lambda)
  =
  \;\frac{k_T^{2,\rm pos}}{z(1-z)}\,\lambda^2+\beta\,,
  \qquad
  \qquad
  \beta=\frac{(1-z)^2M_W^2+z\,M_V^2}{z(1-z)}>0\,.
  \label{eq:collinear-denominator}
\end{equation}
In the massless limit, $\beta\to0$ and $\Delta_C$ becomes $\lambda^2k_T^{2,\rm pos}/[z(1-z)]$, the standard
transverse-momentum denominator of massless collinear factorisation. For massive bosons, $\beta\sim M^2$ cuts off
the collinear enhancement. The result is logarithms $\log(Q^2/M^2)$, with $Q^2\sim s$ the hard scale and $M\sim M_W,M_Z$. This logarithm equals $\log(s/M_W^2)$
up to non-logarithmic terms.

The real-emission amplitude has one internal collinear propagator. The ratios $R_{\cal O}$ of \cref{eq:TGC-ratios}, ${\cal O}\in \{{\rm SM},O_W,{\rm int}\}$, therefore have the form 
\begin{equation}
  R_{\cal O}(\lambda,z)
  =
  \frac{N_{\cal O}(\lambda,z)}{\Delta_C(\lambda)^2}\,.
  \label{eq:exact-ratio}
\end{equation}
$R_{\cal O}$ is a Lorentz
scalar, so it depends on the momenta only through scalar products. $N_{\cal O}$ contains only the vertices and the projectors. The denominators of the projectors are the products of $n$ with $p_W$, $k_V$ and $P$. The products with $n$, $n\cdot p_W=z\,\bar p\cdot n$, $n\cdot k_V=(1-z)\,\bar p\cdot n$ and $n\cdot P=\bar p\cdot n$, appear only in ratios (\cref{eq:TGC-lightcone-sum}), so they combine into functions of $z$. The rest is a polynomial in the masses and in $p_W\cdot k_V$ and $P^2$, which are both linear in $\Delta_C$ (\cref{eq:TGC-DeltaC}). Therefore $N_{\cal O}$ is a polynomial in $\Delta_C$, and a division by $\Delta_C^2$ gives
\begin{equation}
  R_{\cal O}(\lambda,z)
  =
  \frac{a_{\cal O}(z)}{\Delta_C(\lambda)^2}
  +
  \frac{b_{\cal O}(z)}{\Delta_C(\lambda)}
  +
  c_{\cal O}(z)
  +\cdots\,.
  \label{eq:exact-laurent}
\end{equation}
The coefficients depend only on $z$ and the masses: the hard process enters only through the source, which is the same in ${\cal M}_X$ and ${\cal M}_0$ and cancels in the ratio; the energy of the pair, of the order of the hard scale $Q\sim\sqrt s$, enters only through the products with $n$, i.e.\ through $z$, as shown above; 
and $\Delta_C$ carries all the dependence on $k_T$. The phase space of $W$ and $V$ is the phase space of the hard process with the parent, times an integral over $P^2$, times the phase space of the decay $W^\ast\to WV$. In the variables $z$ and $\phi$, the azimuth of $k_T$, the decay phase space is proportional to ${\rm d}z\,{\rm d}\phi$ and does not depend on $P^2$. At fixed $z$, after the integration over $\phi$, the emission phase space is therefore proportional to ${\rm d}P^2={\rm d}\Delta_C$. The collinear region runs from $\Delta_C=\beta$, i.e.\ $k_T=0$ in \cref{eq:collinear-denominator}, to $\Delta_C\sim Q^2$. Integrated over this region, $a_{\cal O}/\Delta_C^2$ gives $a_{\cal O}(1/\beta-1/Q^2)\simeq a_{\cal O}/\beta$, which contains no logarithm at fixed $z$. In the SM, $a_{\rm SM}/\beta=-b_{\rm SM}$ (footnote at the end of this paragraph) is part of the SM result. For the interference, the same footnote and $c_{\rm int}^{{\rm SM},O_W}=-2$ (below) give $a_{\rm int}^{{\rm SM},O_W}/\beta=-2(M_V^2-M_W^2)(1-z)$, which is proportional to the masses and has no pole in $z$, so that it gives no logarithm after the $z$ integration either; 
the constant $c_{\cal O}$ and the higher terms give powers of $Q^2$ and belong to the hard remainder; only $b_{\cal O}/\Delta_C$ gives a logarithm, $b_{\cal O}\log(Q^2/\beta)$. The hard-collinear kernel is therefore $b_{\cal O}(z)$. Where $b_{\cal O}$ grows as $1/z$ or $1/(1-z)$, i.e.\ where one of the two bosons is soft, the $z$ integration gives a second logarithm, the soft--collinear double logarithm; the rest of $b_{\cal O}$ gives the collinear single logarithm (as in \cref{eq:kernel-pole-decomposition}, here with a pole term at each end point).\footnote{For transverse states, $R_{\cal O}$ vanishes at $k_T=0$, where $W$ and $V$ move along one axis: a $W^\ast$ of helicity $\pm1$ cannot give two transverse bosons, whose spin components along the axis add up to $0$ or $\pm2$. Therefore, the pair must carry at least one unit of orbital angular momentum along this axis, and its amplitude vanishes at least as fast as $k_T$ for $k_T\to0$. Hence $a_{\cal O}+b_{\cal O}\beta+c_{\cal O}\beta^2+\cdots=0$; in the SM, where the constant and the higher terms vanish, this gives $a_{\rm SM}=-b_{\rm SM}\beta$.}

For the ratios of \cref{eq:TGC-ratios}, in units of $c_{\rm SM}^2$ and $c_{\rm SM}c_{O_W}$, we find 
\begin{align} 
b_{\rm SM}&=4\Big[\frac{z}{1-z}+\frac{1-z}{z}+z(1-z)\Big], \nonumber\\ b_{\rm int}^{{\rm SM},O_W}&=\frac{2M_W^2(1-z)^2}{z}+\frac{2M_V^2(2-2z+z^2)}{1-z}. 
\label{eq:TGC-log-coefficients} 
\end{align} 
In the SM, the constant and the higher terms vanish. In the interference, the constant is $c_{\rm int}^{{\rm SM},O_W}=-2$,
and the higher terms vanish. The SM coefficient of the logarithm is the gauge-boson splitting function, with no mass
dependence. The interference coefficient
$b_{\rm int}^{{\rm SM},O_W}$ goes to zero with the masses. The $O_W$ insertion
therefore changes the logarithm only through terms proportional to $M_W^2$ and $M_V^2$. It also changes the $z$ dependence of the kernel: the
ratio $b_{\rm int}^{{\rm SM},O_W}/b_{\rm SM}$ depends on $z$, so that, unlike for the current operators (\cref{sec:current-operator-collinear-check}), the change is not a rescaling of the SM coupling. It is nevertheless of relative order $C_WM^2/\Lambda^2$ for all $z$: $b_{\rm int}^{{\rm SM},O_W}$ has poles only where $b_{\rm SM}$ has them, at $z\to0$ and $z\to1$, with residues proportional to $M_W^2$ and $M_V^2$, so that the ratio, multiplied by $c_{O_W}/c_{\rm SM}$, tends to the limits given in \cref{eq:TGC-physical-ratio} for $z\to1$ and after it for $z\to0$. This change of the logarithms is therefore of the form of \cref{eq:dNP-IR}, and we neglect it at the accuracy of \cref{eq:notes-3.5}, whatever its dependence on $z$. Summed over all polarisations, including the longitudinal ones, the interference coefficient no longer depends on $z$ (\cref{eq:TGC-all-pol}). 
For the squared $O_W$ amplitude, in units of $c_{O_W}^2$, the coefficient of the logarithm and $a/\beta$ are of
fourth order in the masses. The constant term is of second order in the masses, and the only higher term is $z(1-z)\,\Delta_C$; both give powers of $Q^2$ and belong to the hard remainder. 

To find the size of the effect, we restore the couplings. For $V=Z$,
\begin{equation}
  c_{\rm SM}
  =
  \frac{\bar g^2}{\sqrt{\bar g^2+\bar g'^2}},
  \qquad
  c_{O_W}
  =
  +\frac{6\bar g}{\sqrt{\bar g^2+\bar g'^2}}\,\frac{C_W}{\Lambda^2},
  \label{eq:TGC-couplings}
\end{equation}
where $\bar g$ and $\bar g'$ are the SU(2) and U(1)$_Y$ gauge couplings in the notation of Ref.~\cite{Dedes:2017zog}, equal to the couplings $g$ and $g'$ of the main text when only $C_W$ is non-zero. For a photon, the factor
$c_w=\bar g/\sqrt{\bar g^2+\bar g'^2}$ in both couplings becomes $s_w$, and the ratio below is unchanged. Relative to the SM, the
linear $O_W$ contribution to the coefficient of the logarithm is then \begin{equation} 
\frac{c_{O_W}}{c_{\rm SM}}\,\frac{b_{\rm int}^{{\rm SM},O_W}}{b_{\rm SM}}=\frac{6C_W}{\bar g\Lambda^2}\,\frac{b_{\rm int}^{{\rm SM},O_W}}{b_{\rm SM}}\;\xrightarrow{\;z\to1\;}\;\frac{3C_W\,M_V^2}{\bar g\Lambda^2}\,. 
\label{eq:TGC-physical-ratio} 
\end{equation} 
For transverse bosons, the limit $z\to1$ is the soft--collinear coefficient of $O_W$ relative to the SM, for this hard
source. At the other end, $z\to0$, where the $W$ is soft, it tends to $3C_W\,M_W^2/(\bar g\Lambda^2)$. In both limits the ratio is of order $C_W\,M^2/\Lambda^2$,
and the corresponding quadratic ratio is of order $C_W^2\,M^4/\Lambda^4$. 
These results are for transverse bosons. The longitudinal states contribute at the same order: $O_W$ does not couple to
Goldstone bosons and reaches longitudinal states, of the parent or of the outgoing bosons, only through the
${\cal O}(M/E)$ gauge-field part of their polarisation. We have computed their contribution with the complete
tree-level amplitudes of $u\bar d\to W^+Vg$, $V=Z,\gamma$, with a single $O_W$ insertion, all diagrams and all
polarisations, in unitary and in 't~Hooft--Feynman gauge, in the limit $W\parallel V$. The gluon recoils against the $W^+V$ pair, which could not be collinear in a $2\to2$ process; the gluon does not couple to the EW bosons, and the parent $W^\ast$ is produced by the hard process $u\bar d\to W^\ast g$. In this process $O_W$ enters only through the $WWV$ vertex, and the parent $W$ is transverse at high energy, so a longitudinal parent is not tested. The transverse states reproduce $b_{\rm int}^{{\rm SM},O_W}$ of \cref{eq:TGC-log-coefficients}, and the
channels with a longitudinal $W$ or $V$ cancel its terms that grow as $1/z$ and $1/(1-z)$. Summed over all polarisations,
in the units of \cref{eq:TGC-log-coefficients},
\begin{equation}
  b_{\rm int}^{{\rm SM},O_W}\Big|_{\rm all\ pol.}=
  \begin{cases}
    4M_Z^2\,, & V=Z\,,\\
    0\,, & V=\gamma\,,
  \end{cases}
  \label{eq:TGC-all-pol}
\end{equation}
for all values of $z$, energies and hard kinematics that we tested, in both gauges, and the constant remains
$c_{\rm int}^{{\rm SM},O_W}=-2$. The SM coefficient is $b_{\rm SM}$, plus the $W_T\to W_LZ_L$ splitting $z(1-z)/(2c_w^2)$ for
$V=Z$. Since \cref{eq:TGC-all-pol} has no pole at $z\to0$ or $z\to1$, the SM--$O_W$ interference gives no soft--collinear logarithm, only a collinear single logarithm with a
coefficient proportional to $M_Z^2$. For a photon, \cref{eq:TGC-all-pol} vanishes for all $z$, and the SM--$O_W$ interference has no collinear logarithm at all, neither double nor single. 
The unsuppressed part of the interference is the constant $c_{\rm int}^{{\rm SM},O_W}=-2$. Integrated
up to $Q^2$, it gives no logarithm but a power-like term of order $\frac{\alpha}{4\pi}\,C_W\,Q^2/(\bar g\Lambda^2)$ relative to the SM Born,
with $\alpha$ the EW coupling. This term belongs to the hard remainder. It is not mass suppressed: relative to the
$O_W$ Born interference, which is itself helicity suppressed, it is of order $\frac{\alpha}{4\pi}\,Q^2/M^2$, because an
extra emission lifts the helicity suppression~\cite{Azatov:2016sqh,Azatov:2017kzw}, as in the HBR contribution to this interference (\cref{sec:rge,sec:results-hbr}); this mechanism is analogous to the interference resurrection of Ref.~\cite{Panico:2017frx}.
This is an order-of-magnitude estimate: a number requires the complete NLO EW calculation with an $O_W$
insertion. 

\subsection{Current-operator insertions}
\label{sec:current-operator-collinear-check}
\label{sec:current-corr}
The current operators modify the gauge currents of the fermions. We write them as
$O_{\varphi f}$, where $f$ is a field of definite chirality (\cref{eq:Ocurrent}).
After EW symmetry breaking the operator shifts the gauge coupling of this chirality, $g_f\to g_f+\delta g_f$ with
$\delta g_f\sim g\,C_{\varphi f}\,v^2/\Lambda^2$, and the $f\bar fV$ vertex keeps its Dirac structure:
$g_f\gamma^\mu P_f$ becomes $(g_f+\delta g_f)\gamma^\mu P_f$, with $P_f$ the chirality projector of $f$. 
The coupling shift is not the whole operator. In $R_\xi$ gauge, where the Goldstone bosons $G^\pm$, $G^0$ appear explicitly,
$O_{\varphi f}$ also gives vertices with no SM counterpart~\cite{Dedes:2017zog}: an $f\bar fGG$ contact term with one
derivative and no gauge coupling, an $f\bar fG$ vertex proportional to $v$ and to the momentum of the Goldstone boson,
and the contact terms $f\bar fVG$ and $f\bar fVGG$. The $f\bar fGG$ term makes the amplitudes with two longitudinal bosons grow as $s/\Lambda^2$
(\cref{tab:ww-hel-v2,tab:wz-hel-v2}). This growth sits in the hard amplitude ${\cal M}^{(0,6)}_i$, which receives the SM Sudakov
correction.

\begin{figure}[ht] 
\centering 
\begin{tikzpicture}[line width=0.8pt, fer/.style={postaction={decorate},decoration={markings,mark=at position 0.55 with {\arrow{latex}}}}, bos/.style={decorate,decoration={snake,amplitude=1.1pt,segment length=4.5pt}}, gol/.style={dash pattern=on 3pt off 2pt}, cur/.style={circle,draw,fill=white,line width=0.7pt,inner sep=0pt,minimum size=8.5pt,path picture={\draw[line width=0.7pt] (path picture bounding box.south west) -- (path picture bounding box.north east) (path picture bounding box.north west) -- (path picture bounding box.south east);}}, lab/.style={font=\small}] \begin{scope} \draw[fer] (0.32,0) -- (1.6,0); \draw[fer] (1.6,0) -- (2.8,0.85); \draw[bos] (1.6,0) -- (2.8,-0.85); \filldraw[fill=white] (0,0) circle (0.32); \node[cur] at (1.6,0) {}; \node[lab,below] at (0.95,-0.05) {$p+k$}; \node[lab] at (1.35,0.55) {$\delta g_f\,\gamma^\mu P_f$}; \node[lab,right] at (2.8,0.85) {$f(p)$}; \node[lab,right] at (2.8,-0.85) {$V(k)$}; \node[lab] at (1.4,-1.45) {(a)}; \end{scope} \begin{scope}[xshift=4.6cm] \draw[fer] (0.32,0) -- (1.6,0); \draw[fer] (1.6,0) -- (2.8,0.85); \draw[gol] (1.6,0) -- (2.8,-0.85); \filldraw[fill=white] (0,0) circle (0.32); \node[cur] at (1.6,0) {}; \node[lab,below] at (0.95,-0.05) {$p+k$}; \node[lab] at (1.35,0.55) {$c_G\,\slashed k\,P_f$}; \node[lab,right] at (2.8,0.85) {$f(p)$}; \node[lab,right] at (2.8,-0.85) {$G(k)$}; \node[lab] at (1.4,-1.45) {(b)}; \end{scope} \begin{scope}[xshift=9.2cm] \draw[gol] (0.32,0) -- (1.6,0); \draw[gol] (1.6,0) -- (2.8,0.85); \draw[bos] (1.6,0) -- (2.8,-0.85); \filldraw[fill=white] (0,0) circle (0.32); \fill (1.6,0) circle (2pt); \node[lab,below] at (0.95,-0.05) {$p+k$}; \node[lab] at (1.35,0.55) {SM}; \node[lab,right] at (2.8,0.85) {$G(p)$}; \node[lab,right] at (2.8,-0.85) {$V(k)$}; \node[lab] at (1.4,-1.45) {(c)}; \end{scope} \end{tikzpicture} \caption{Emission of a boson of momentum $k$ off an outgoing leg of the SM hard subamplitude (white blob). (a)~Emission of $V$ through the coupling shift of a current operator (crossed circle, as in \cref{fig:born}); the amplitude is proportional to the SM one, \cref{eq:current-amplitude-proportional}. (b)~Emission of a Goldstone boson through the $f\bar fG$ vertex of a current operator. For a massless fermion the factor $\slashed k$ cancels the propagator, and the diagram is a contact term of the hard process. (c)~Emission of $V$ off a Goldstone leg. For the current operators and $O_W$, the $GGV$ vertex (dot) is that of the SM, apart from the $G_F$ shift of the SM couplings.} 
\label{fig:current-emission} 
\end{figure}
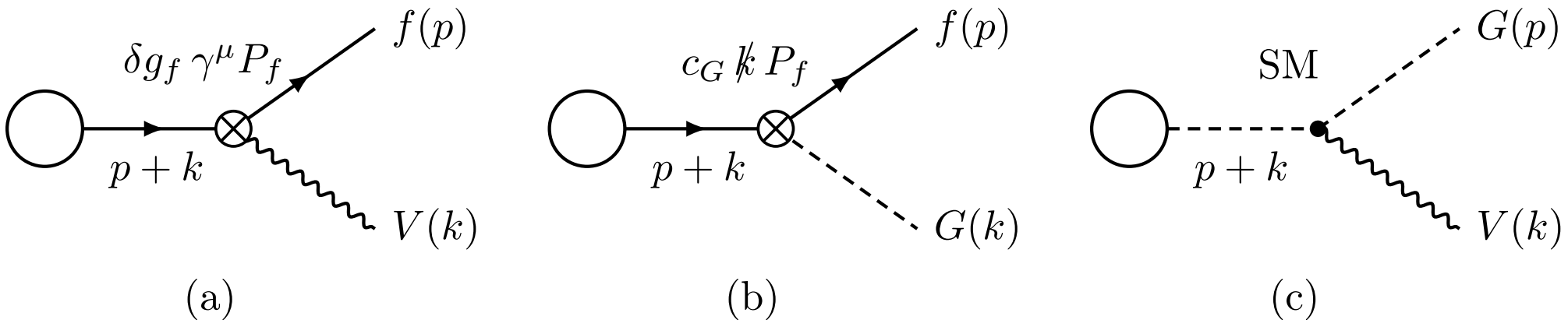

For massless fermions the new vertices give no logarithm in an emission. The $f\bar fG$ vertex has the form $c_G\,\slashed k\,P_f$, with $k$ the momentum of the Goldstone boson, and in an emission (panel~(b) of \cref{fig:current-emission}) this momentum cancels the propagator, $\bar u(p)\,\slashed k\,(\slashed p+\slashed k)=(p+k)^2\,\bar u(p)$. The other new vertices are contact terms, with no propagator to bring near its mass shell. For $m_f\neq0$ the $f\bar fG$ vertex also gives an emission through a Yukawa-like coupling proportional to $c_G\,m_f$. It does not grow with energy, and its logarithm is proportional to $m_f^2$. The parts of the new vertices that grow with energy therefore belong to the hard process. 

The current operators contain a fermion current, and $O_W$ contains only gauge fields, so the vertices of Goldstone bosons with gauge and Higgs bosons contain no current-operator coefficient and no $C_W$, apart from the $G_F$ shift, which only rescales the SM couplings (\cref{sec:input-scheme-v2}). For the current operators and $O_W$, emission off a Goldstone leg (panel~(c) of \cref{fig:current-emission}) therefore gives the
SM splitting function.

Let ${\cal M}_{\rm SM}$ be the real-emission amplitude in which the boson is emitted through the SM current. The coupling
shift in the emission vertex (panel~(a) of \cref{fig:current-emission}) has the same spinor and Lorentz structure, so the corresponding dimension-six amplitude is
proportional to the SM one,
\begin{equation}
  {\cal M}_{O_{\varphi f}}
  =
  \frac{\delta g_f}{g_f}\,
  {\cal M}_{\rm SM},
  \label{eq:current-amplitude-proportional}
\end{equation}
and for real Wilson coefficients the interference is $2(\delta g_f/g_f)\,|{\cal M}_{\rm SM}|^2$. We check this with the method of \cref{sec:TGC-hard-collinear}, for a fermion of mass $m_f$ produced by a hard scalar vertex and emitting $V$ through the coupling $\gamma^\mu(g_LP_L+g_RP_R)$. We sum over the transverse states of $V$ with the projector of \cref{eq:TGC-lightcone-sum}, normalise to the lower-point squared amplitude summed over the fermion helicities, and call $z$ the fraction of the momentum of the parent fermion carried by the outgoing fermion. 
The coefficient $b$ of $1/\Delta_C$ in \cref{eq:exact-laurent}, now with $\Delta_C=P^2-m_f^2$ and $P$ the momentum of the parent fermion, is the $q\to qV$ splitting function~\cite{Altarelli:1977zs}, $(g_L^2+g_R^2)(1+z^2)/(1-z)$, for any $m_f$ and $M_V$; we call $b_f=g_f^2(1+z^2)/(1-z)$ the part of $b$ that comes from the chirality of $f$, whose coupling is $g_f=g_L$ or $g_R$. The operator $O_{\varphi f}$ shifts $g_f\to g_f+\delta g_f$ and gives $b_{\rm int}^{{\rm SM},O_{\varphi f}}=2\,(\delta g_f/g_f)\,b_f$, so that the ratio $b_{\rm int}^{{\rm SM},O_{\varphi f}}/b_f$ does not depend on $z$, also for $m_f\neq0$.\footnote{The mass terms that mix the chiralities, proportional to $g_Lg_R\,m_f^2$ in the SM and to $\delta g_f\,m_f^2$ times the coupling of the other chirality in the interference, enter only the coefficient $a$ of $1/\Delta_C^2$ in \cref{eq:exact-laurent}, and do not depend on $z$, so that, divided by $\beta$ (\cref{eq:collinear-denominator} with $m_f$ in place of $M_W$), they have no pole in $z$ for $M_V\neq0$ and give no logarithm, also after the $z$ integration. For a photon, $M_V=0$, the SM term has a pole at $z\to1$, but $O_{\varphi f}$ changes the $f\bar f\gamma$ vertex at most through the input parameters (\cref{sec:input-scheme-v2}), which rescales the SM term.}

In the integration over $z$, a pole in the coefficient of the logarithm gives a second logarithm, the soft--collinear double logarithm (\cref{sec:TGC-hard-collinear}). To compare the double and the single logarithm with the SM separately, we split off the pole. The coefficients of the logarithm in $f\to fV$ have a pole only at $z\to1$, where the emitted $V$ is soft. Each coefficient
has the unique decomposition
\begin{equation}
  b_i(z)
  =
  \frac{A_i}{1-z}
  +
  B_i(z),
  \qquad
  A_i=\lim_{z\to1}\,(1-z)\,b_i(z),
  \label{eq:kernel-pole-decomposition}
\end{equation}
with $B_i(z)$ regular at $z=1$. The pole term gives the double logarithm, and $B_i(z)$ the collinear single logarithm. Since $b_{\rm int}^{{\rm SM},O_{\varphi f}}/b_f$ 
does not depend on $z$, the interference has $A_{\rm int}^{{\rm SM},O_{\varphi f}}=2(\delta g_f/g_f)\,A_f$ and $B_{\rm int}^{{\rm SM},O_{\varphi f}}(z)=2(\delta g_f/g_f)\,B_f(z)$: the double and the single logarithm change by the same factor. 

In the emission vertices the current operators therefore give the SM logarithms, double and single, multiplied by
$2\,\delta g_f/g_f$, i.e.\ $\delta_{\rm coll}^{O_{\varphi f}}\sim(C_{\varphi f}\,v^2/\Lambda^2)\,\alpha\log^k(s/M^2)$, $k=1,2$, as in
\cref{eq:dNP-IR}. Their growth as $Q^2/\Lambda^2$ comes from the hard scattering (\mbox{\cref{tab:ww-hel-v2,tab:wz-hel-v2}}), on which
the SM Sudakov correction acts. The quadratic
contribution follows from \cref{eq:current-amplitude-proportional} as well, $b_{O_{\varphi f}}(z)=(\delta g_f/g_f)^2\,b_f(z)$, and again no new $z$ dependence appears. 

Within the limits stated at the beginning of this appendix, \cref{sec:TGC-hard-collinear,sec:current-operator-collinear-check} thus confirm \cref{eq:dNP-IR} for case~(2) of \cref{sec:soft-collinear}. In a collinear splitting, a single insertion of $O_W$ or of a current operator changes the coefficients of the logarithms only by terms of relative order $C_iM^2/\Lambda^2$. The terms of the insertion that grow with energy, the constant $c_{\rm int}^{{\rm SM},O_W}$ and the Goldstone vertices of the current operators, give no logarithm in the splitting and belong to the hard process. 

\subsection{Soft emission}
\label{app:eikonal}
The checks above concern the quasi-collinear region. Here we examine the soft, or eikonal, region of the emission of a gauge boson from an external leg, case~(3) of \cref{sec:soft-collinear}, for both $O_W$ and the current operators. We first give a general argument, based on the soft theorem, and then check it explicitly: the emission from a fermion line tests the current operators, and the emission from a gauge-boson line tests $O_W$. A soft logarithm needs a term in the amplitude that grows like $1/k$ when the emitted momentum $k$ goes to zero. We therefore rescale $k\to\lambda k$ and $M_V\to\lambda M_V$, because a massive boson is soft only if its mass is also small compared with the energy of the leg, and we read off the leading power of $\lambda$ of each spinor or Lorentz structure. In this subsection $\lambda$ is this soft parameter, not the collinear one of \cref{eq:TGC-Catani-param-explicit}. A term of order $\lambda^{-1}$ with an unsuppressed coefficient is soft enhanced; a term of order $\lambda^0$ is not. Since $k^0\geq M_V$, $k$ can go to zero only if $M_V$ goes to zero too. The only alternative to scaling the two together is that $M_V$ goes to zero faster than $k$, $M_V\ll k^0$, which is the soft limit of a massless boson. For transverse states the two choices give the same terms of order $\lambda^{-1}$: $M_V$ enters the vertices, propagators and polarisation vectors used here only through $M_V^2$, in the propagators and in $k^2=M_V^2$, and in both choices $M_V^2$ is small compared with $2p\cdot k$. For longitudinal states, whose polarisation vector grows as $k^0/M_V$, the two choices differ; they correspond to the Goldstone emission of the fermion line below and, for $O_W$, to the longitudinal channels of \cref{eq:TGC-all-pol}. 

The soft limit has a universal form, which explains the result before any calculation. Consider the amplitude of a process with one more gauge boson $V$, of momentum $k$, than the lower-point process; $V$ can be attached to any external leg or inside the hard subamplitude. Only the diagrams in which $V$ is attached to an external leg, of momentum $p$, contain a propagator, $1/(2p\cdot k+M_V^2)$, that grows as $k\to0$; the diagrams in which $V$ is attached inside the hard subamplitude stay finite in this limit. 
At this pole the internal line of the leg is on shell, so the vertex that emits $V$ is the matrix element of the gauge current between two physical states of the leg, with momenta $p+k$ and $p$. For $k\to0$ the two states coincide. For the conserved current of an unbroken symmetry, charge conservation fixes this matrix element to $2p^\mu g$ times the identity in the spin of the leg, with $g$ the charge of the leg, i.e.\ its coupling to $V$, for any spin of the leg and for any of its other interactions~\cite{Low:1958sn,Weinberg:1965nx}. The other Lorentz structures that such a current allows, such as a magnetic moment, carry at least one power of $k$ and vanish in this limit. The emission amplitude therefore starts with the eikonal term $2g\,p\cdot\varepsilon^*(k)/(2p\cdot k+M_V^2)$ times the amplitude without the emission.
Only this term grows like $1/k$ and gives a soft logarithm. The eikonal term depends on the vertex that emits $V$ only through $g$, the value of this vertex at $k\to0$. An operator in the hard process changes only the amplitude without the emission. An operator in the emission vertex can therefore change the soft logarithm only by changing $g$. \par A gauge-invariant operator contains the emitted gauge field $V_\mu$ either undifferentiated or differentiated. Undifferentiated, $V_\mu$ enters through the covariant derivative of another field, 
or through the non-abelian part of an SU(2) field strength, the term quadratic in the gauge fields. Such a term gives no power of $k$ in the vertex. After EW symmetry breaking such terms can shift the couplings of the $W$ and $Z$ bosons by terms of relative order $v^2/\Lambda^2$, as the current operators do (in them, $V_\mu$ enters through the covariant derivatives of $\varphi$, \cref{eq:Ocurrent}), and the eikonal term keeps its SM form with the shifted coupling. Differentiated, $V_\mu$ enters through the abelian part of a field strength, $\partial_\mu V_\nu-\partial_\nu V_\mu$, and comes with its momentum $k$. This factor cancels the $1/k$ of the propagator, so the term is of order $k^0$ and is not soft enhanced. In the three-point vertices of $O_W$ the emitted boson enters only differentiated, through the abelian part of a field strength. 

For the photon the soft theorem of Refs.~\cite{Low:1958sn,Weinberg:1965nx}, which gives the eikonal term above, is exact. U(1)$_{\rm em}$ is unbroken also in the SMEFT, in the sense that it leaves the vacuum invariant: the photon is massless and the electromagnetic current is exactly conserved
\unskip, so every leg couples to the photon with the same $e$ times its electric charge, and a dimension-six operator can change only the value of $e$ in terms of the input parameters, at relative order $v^2/\Lambda^2$ (\cref{sec:input-scheme-v2}). For the $W$ and $Z$ bosons the soft theorem holds only up to terms proportional to the masses, for two reasons. The first is that the emitted boson has $k^2=M_V^2$ and not zero, so a field strength contracted with $k$ leaves $M_V^2$, as for $O_W$ in \cref{eq:soft-OW-coefficient} below. The second is that the soft theorem needs a conserved current. For the conserved current of an unbroken symmetry, the charge fixes the matrix element at $k\to0$ to $2p^\mu g$~\cite{Low:1958sn,Weinberg:1965nx} 
\unskip; for a current that is not conserved, this matrix element depends on the other interactions of the leg. The electroweak symmetry, SU(2)$_L\times$U(1)$_Y$, is broken, and the currents that couple to the $W$ and $Z$ bosons are not conserved: their divergence is proportional to the masses. For example, the $Z$ boson couples differently to the two chiralities of a fermion, and the fermion mass mixes them; this gives the term proportional to $(g_L-g_R)\,m_f$ in the emission from a fermion line below. 
 
\paragraph{Emission from a fermion line: current operators.} A hard vertex produces a fermion of momentum $p$ and mass $m_f$ and an antifermion of momentum $q$, with the lower-point amplitude $\mathcal M_0^{(f)}=y_{ff}\,\bar u(p)v(q)$, where $y_{ff}$ is the coupling of the hard vertex. The fermion emits a neutral gauge boson of momentum $k$ and mass $M_V$ through the vertex $g_f\gamma^\mu$. The propagator of the internal fermion has the numerator $\slashed p+\slashed k+m_f$ and the denominator $(p+k)^2-m_f^2=2p\cdot k+M_V^2$. The Dirac equation and the anticommutation relations give $\bar u(p)\gamma^\mu(\slashed p+m_f)=2p^\mu\,\bar u(p)$, so the part $\slashed p+m_f$ of the numerator gives the Born-factorising eikonal term of the SM emission amplitude $\mathcal M_{\rm SM}^{(f)}$, \begin{equation} \mathcal M_{\rm SM}^{(f)} \supset 2g_f\, \frac{p\cdot\varepsilon^*(k)}{2p\cdot k+M_V^2}\, \mathcal M_0^{(f)}, \label{eq:soft-eikonal-factor} \end{equation} of order $\lambda^{-1}$. The fermion mass drops out of this term through the Dirac equation, and the boson mass does not change the counting: $2p\cdot k$ scales as $\lambda$ and $M_V^2$ as $\lambda^2$. For the chiral coupling of \cref{sec:current-operator-collinear-check}, $g_f\gamma^\mu\to\gamma^\mu(g_LP_L+g_RP_R)$, the eikonal term multiplies each chirality component of $\mathcal M_0^{(f)}$ by the coupling of that chirality, and a term of order $\lambda^{-1}$ proportional to $(g_L-g_R)\,m_f$ is left. It flips the helicity and vanishes for a massless fermion. The part $\slashed k$ of the numerator gives a different spinor chain, with an explicit power of $k$. It is of order $\lambda^0$. A current operator shifts the coupling of its chirality to the $Z$ boson, $g_f\to g_f+\delta g_f$ with $\delta g_f\sim g\,C_{\varphi f}\,v^2/\Lambda^2$, and keeps the Dirac structure $\gamma^\mu$ (\cref{sec:current-operator-collinear-check}). The eikonal term of the sum of the SM and current-operator amplitudes is therefore \cref{eq:soft-eikonal-factor} with $g_f$ replaced by $g_f+\delta g_f$. The vertices of a current operator with Goldstone bosons give no term of order $\lambda^{-1}$. The $f\bar fG$ vertex is proportional to the momentum of the Goldstone boson, $\slashed k$, and for a massless fermion $\bar u(p)\,\slashed k\,(\slashed p+\slashed k)=(2p\cdot k+k^2)\,\bar u(p)$: the numerator cancels the propagator. A fermion mass adds only terms of order $\lambda^0$, and the other vertices are contact terms, with no propagator.\footnote{A dipole operator, which we do not consider in this work, gives an emission vertex proportional to $\sigma^{\mu\nu}k_\nu$. Its emission amplitude is not proportional to the Born amplitude, but none of its structures is soft enhanced: each is of order $\lambda^0$, because the propagator, of order $\lambda^{-1}$, comes with the factor $k$ of the vertex, of order $\lambda$. A dipole gives no $1/k$ term and no soft logarithm.} 

\paragraph{Emission from a gauge-boson line: $O_W$.} A hard current $J^\rho$ produces an external $W$ boson of momentum $p$, which emits a $Z$ boson of momentum $k$. The lower-point amplitude, the analogue of $\mathcal M_0^{(f)}$ above and of $\mathcal M_0$ in \cref{sec:TGC-hard-collinear} with $J^\rho$ in place of $\varepsilon_\beta(p_W,\lambda_P)$, is $\mathcal M_0^{(W)}=J^\rho\,\varepsilon^*_{W,\rho}(p)$ 
with $p\cdot J=0$. This condition selects a transverse $W$: a longitudinal $W$ has $\varepsilon_L^\mu(p)=p^\mu/M_W+{\cal O}(M_W/E)$, so it couples to $J$ only at ${\cal O}(M_W/E)$. The emission vertex is that of the SM, \cref{eq:TGC-SM-vertex}, or that of $O_W$, \cref{eq:TGC-QW-vertex}, with the momenta of \cref{eq:TGC-momentum-assignment}: $p_1=p$, $p_2=-(p+k)$ and $p_3=k$. In 't~Hooft--Feynman gauge we isolate the terms of the emission amplitude that are proportional to $\mathcal M_0^{(W)}$ and write them as $\mathcal C_{\rm Born}^{(W)}\,\mathcal M_0^{(W)}$, the Born-like term, as for the fermion line in \cref{eq:soft-eikonal-factor}. A term of the vertex is Born-like only if it contains $g_{\mu_1\mu_2}$, which contracts $J$ with $\varepsilon_W$. In the SM vertex this term is $g_{\mu_1\mu_2}(p_1-p_2)_{\mu_3}$, and $(p_1-p_2)\cdot\varepsilon_Z=2\,p\cdot\varepsilon_Z$ because $k\cdot\varepsilon_Z=0$. We find \begin{equation} \mathcal C_{\rm Born,SM}^{(W)} = 2c_{\rm SM}\, \frac{p\cdot\varepsilon_Z^*(k)}{2p\cdot k+M_Z^2}, \label{eq:soft-SM-W-coefficient} \end{equation} up to a phase. This is the eikonal factor of \cref{eq:soft-eikonal-factor}, with the $WWZ$ coupling $c_{\rm SM}$ of \cref{eq:TGC-couplings} in place of $g_f$. In the $O_W$ vertex the corresponding term is $g_{\mu_1\mu_2}\,(p_{1\mu_3}\,p_2\cdot p_3-p_{2\mu_3}\,p_1\cdot p_3)$, with two more momenta. Contracted with $\varepsilon_Z$ it gives $(p\cdot\varepsilon_Z)\,\big[p\cdot k-(p\cdot k+M_Z^2)\big]=-M_Z^2\,p\cdot\varepsilon_Z$. The two $p\cdot k$ terms cancel, because $O_W$ contains the $Z$ only through its field strength, and only $k^2=M_Z^2$ is left. With $c_{O_W}/c_{\rm SM}=6C_W/(\bar g\Lambda^2)$ from \cref{eq:TGC-couplings}, we find \begin{equation} \mathcal C_{{\rm Born},O_W}^{(W)} = -\frac{3C_W\,M_Z^2}{\bar g\,\Lambda^2}\,\mathcal C_{\rm Born,SM}^{(W)}. \label{eq:soft-OW-coefficient} \end{equation} The coefficient is mass suppressed, and it vanishes for an emitted photon, as the soft-photon theorem~\cite{Low:1958sn,Weinberg:1965nx} requires. The Born-like terms are the same in unitary gauge, where the additional term of the propagator is proportional to $(p+k)\cdot J=k\cdot J$. In the soft scaling, the SM Born-like term is of order $\lambda^{-1}$ and the $O_W$ one of order $\lambda$: the factor $M_Z^2$ counts as two powers. The other terms of both amplitudes are at most of order $\lambda^0$; for $O_W$ they carry a factor $M_W^2$ or two powers of the soft momentum.\footnote{Over the denominator $2p\cdot k+M_Z^2$, with $p\cdot\varepsilon_W=p\cdot J=k\cdot\varepsilon_Z=0$ and up to the same phase, the other terms are $c_{\rm SM}\,[(k\cdot J)(\varepsilon_W\cdot\varepsilon_Z)-2(k\cdot\varepsilon_W)(J\cdot\varepsilon_Z)]$ in the SM and $c_{O_W}\,\{M_W^2\,[(k\cdot\varepsilon_W)(J\cdot\varepsilon_Z)-(k\cdot J)(\varepsilon_W\cdot\varepsilon_Z)]+(k\cdot J)\,[(k\cdot\varepsilon_W)(p\cdot\varepsilon_Z)-(p\cdot k)(\varepsilon_W\cdot\varepsilon_Z)]\}$ for $O_W$.} 

Because no term of the $O_W$ amplitude is of order $\lambda^{-1}$, $O_W$ changes the soft logarithms only by terms of relative order $C_WM^2/\Lambda^2$, and both the Born-like term and the other terms, those not proportional to $\mathcal M_0^{(W)}$, contribute to them. In the SM--$O_W$ interference summed over the transverse states, the Born-like term changes the coefficient of the double logarithm, relative to the SM, by $-6\,C_WM_Z^2/(\bar g\Lambda^2)$, twice the ratio in \cref{eq:soft-OW-coefficient}, and, for the source of \cref{sec:TGC-hard-collinear}, whose polarisation vectors are orthogonal to $p+k$ instead of $p$, the other terms change it by $+9\,C_WM_Z^2/(\bar g\Lambda^2)$. The sum, $3\,C_WM_Z^2/(\bar g\Lambda^2)$, is the limit $z\to1$ of \cref{eq:TGC-physical-ratio}. For the source of \cref{sec:TGC-hard-collinear}, the longitudinal state of the emitted $Z$ boson cancels the change $3\,C_WM_Z^2/(\bar g\Lambda^2)$: summed over all polarisations, $O_W$ does not change the double logarithm and gives only the single logarithm of \cref{eq:TGC-all-pol}, proportional to $M_Z^2$. \par  
The SSC logarithm comes from the soft exchange of a boson between two external legs (beginning of this appendix). For this exchange, \cref{eq:soft-OW-coefficient}, unlike the result for the current operators (\cref{eq:soft-eikonal-factor}), needs one more step, because it uses two properties of a real boson that the exchanged boson does not have. Consider a $W$ leg of momentum $p$ that emits a neutral boson $V$ of momentum $q$ and mass $M_V$. On this leg, the Born-like term of the $O_W$ vertex is proportional to $-q^2p^\mu+q^\mu\,p\cdot q$, with $\mu$ the Lorentz index of $V$. For a real boson, this term is contracted with the polarisation vector $\varepsilon$ of $V$. Then $q\cdot\varepsilon=0$ removes the second term, and $q^2=M_V^2$ turns the first into $-M_V^2\,p\cdot\varepsilon$, which gives \cref{eq:soft-OW-coefficient} (there $V=Z$ and $q=k$). In the loop, $V$ is off shell, so $q^2\neq M_V^2$. Its index $\mu$ is contracted with the propagator of $V$, not with $\varepsilon$, so in 't~Hooft--Feynman gauge, as above, the second term stays. The whole term is transverse, $q_\mu(-q^2p^\mu+q^\mu\,p\cdot q)=0$, so its contribution does not depend on the gauge. We now show that, in the loop too, the part of the Born-like term that can give a soft logarithm is proportional to $M_V^2$. In the soft region the one-loop integrand has three denominators: $q^2-M_V^2$, from the propagator of $V$, and one from the eikonal factor of each leg, $2p\cdot q+q^2$ for the $W$ leg. A term that lacks one of them gives no soft logarithm. We write $q^2$, the factor of the first term, and $2p\cdot q$, twice the factor of the second, as these denominators plus a remainder proportional to $M_V^2$: $q^2=(q^2-M_V^2)+M_V^2$ and $2p\cdot q=(2p\cdot q+q^2)-(q^2-M_V^2)-M_V^2$. The parts $q^2-M_V^2$ and $2p\cdot q+q^2$ each cancel a denominator. Only the remainders keep all three denominators. The part of the Born-like term that can give a soft logarithm is therefore proportional to $M_V^2$, as for a real boson. The other terms of the $O_W$ vertex contribute at the same order. An explicit one-loop reduction of the exchange, with the complete $O_W$ vertex on the $W$ leg, confirms that $O_W$ changes the coefficients of the logarithms of IR origin only by terms of relative order $C_WM^2/\Lambda^2$. 

\section{Additional results}\label{app:more-results}
This appendix collects results that complement \cref{sec:results}.

\begin{figure}[ht]
  \centering
  \includegraphics[width=\textwidth]{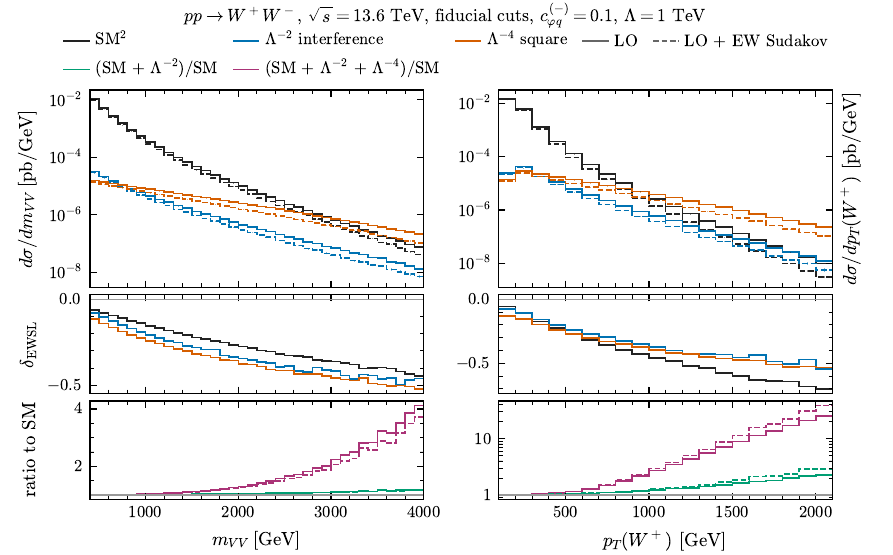}\\[2mm]
  \includegraphics[width=\textwidth]{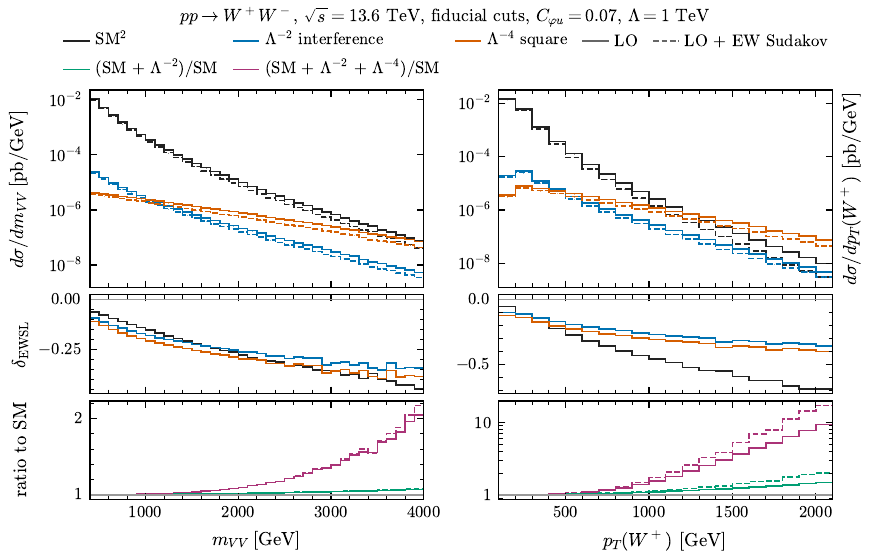}
  \caption{As \cref{fig:WW-cpq3i}, with $c^{(-)}_{\varphi q}$ (top) and $C_{\varphi u}$ (bottom) at their benchmark values.}
  \label{fig:WW-cpqMi}\label{fig:WW-cpu}
\end{figure}

\begin{figure}[p]
  \centering
  \includegraphics[width=\textwidth]{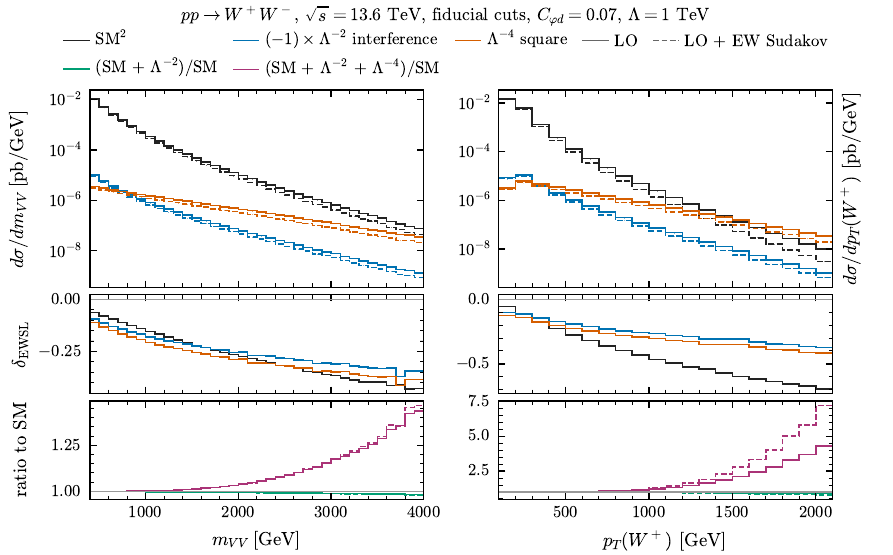}\\[4mm]
  \includegraphics[width=\textwidth]{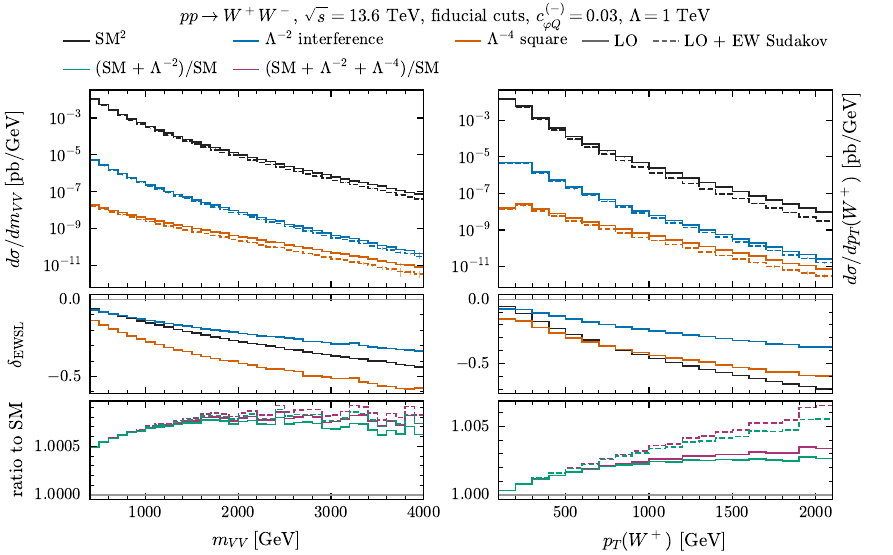}
  \caption{As \cref{fig:WW-cpq3i}, with $C_{\varphi d}$ (top) and $c^{(-)}_{\varphi Q}$ (bottom) at their benchmark values.
    The coefficient $c^{(-)}_{\varphi Q}$ enters only through $b\bar b\to W^+W^-$; the interference of $C_{\varphi d}$ is negative in every bin and is shown multiplied by $-1$, as the legend indicates.}
  \label{fig:WW-cpd}\label{fig:WW-cpQM}
\end{figure}

\begin{figure}[ht]
  \centering
  \includegraphics[width=\textwidth]{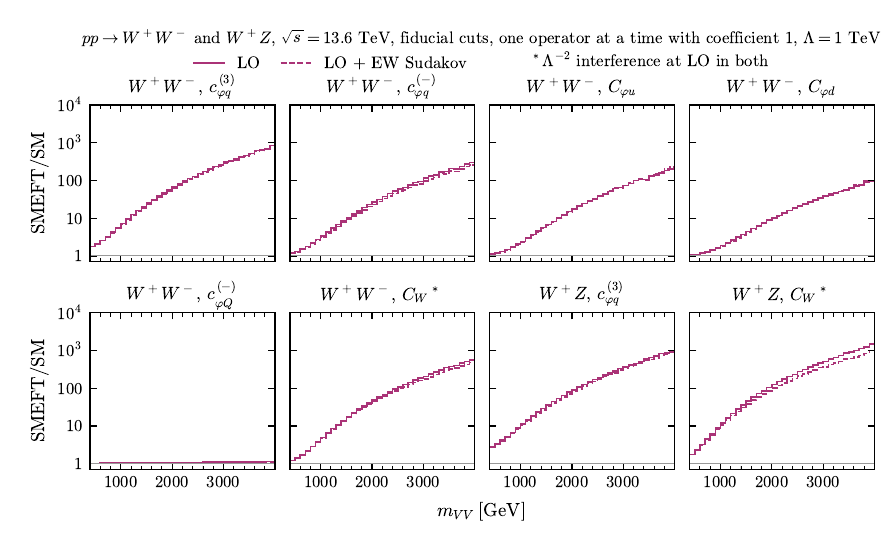}
  \caption{As \cref{fig:summary-pT}, as a function of $m_{VV}$.}
  \label{fig:summary-mVV}
\end{figure}

\Cref{fig:WW-cpqMi,fig:WW-cpd} show the fiducial distributions in $m_{VV}$ and $p_T(W^+)$ for $c^{(-)}_{\varphi q}$, $C_{\varphi u}$, $C_{\varphi d}$ and $c^{(-)}_{\varphi Q}$ in $W^+W^-$ production, in the layout of \cref{fig:WW-cpq3i}.
\unskip For $c^{(-)}_{\varphi q}$, $C_{\varphi u}$ and $C_{\varphi d}$, as for $c^{(3)}_{\varphi q}$, the interference and the squared term grow with energy relative to the SM (upper panels).
For $c^{(-)}_{\varphi Q}$, which enters only through $b\bar b\to W^+W^-$, the squared term grows, whereas the interference relative to the SM is nearly constant above $m_{VV}\simeq1$~TeV and grows with $p_T(W^+)$ much more slowly than the squared term.
The relative Sudakov corrections of the interference and of the squared term (middle panels) are negative for these four coefficients and grow in size with $m_{VV}$ and with $p_T(W^+)$, as the SM one. At high $p_T(W^+)$, they are smaller in size than the SM one, so that, as for $c^{(3)}_{\varphi q}$, the Sudakov corrections raise the ratio of the SMEFT to the SM prediction there (lower panels).
The squared term of $c^{(-)}_{\varphi q}$ exceeds the SM above $m_{VV}\simeq3$~TeV, where the interference of dimension-eight operators with the SM, which we do not include, is of the same order in $1/\Lambda$ as the squared term and can change the prediction by as much~\cite{Degrande:2023iob,ElFaham:2025fow}.
\Cref{fig:summary-mVV} shows the ratios of \cref{fig:summary-pT} as a function of $m_{VV}$.

\begin{figure}[ht]
  \centering
  \includegraphics[width=0.8\textwidth]{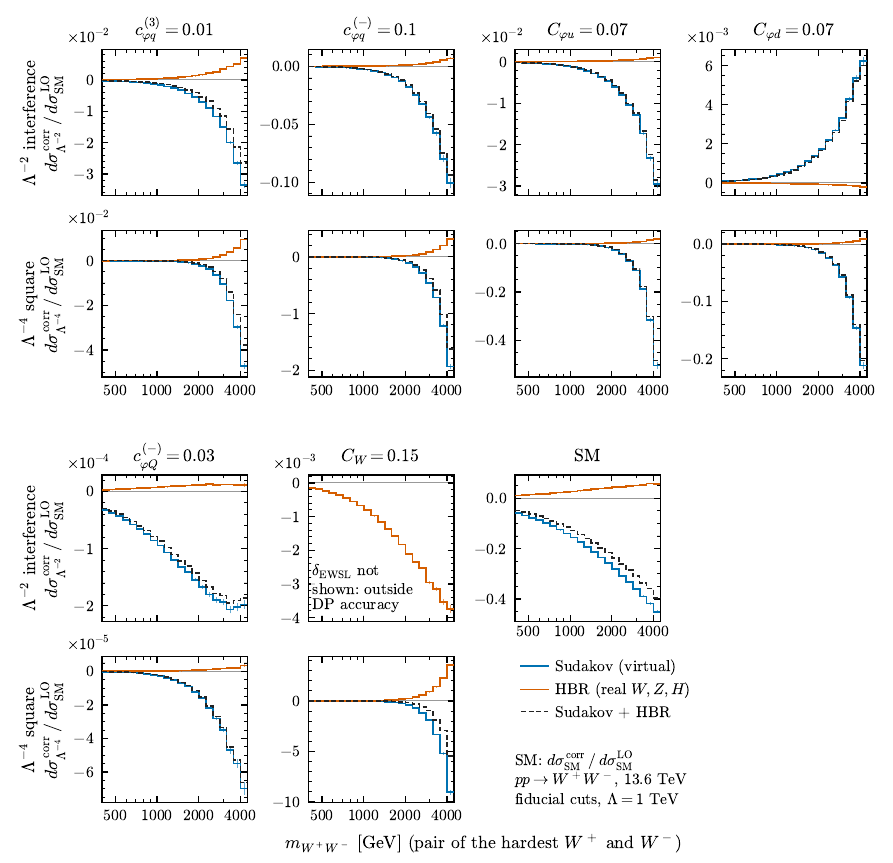}
  \caption{As \cref{fig:HBR-grid}, but with each correction divided by the LO SM cross section in the same bin, $d\sigma^{\rm corr}_X/d\sigma^{\rm LO}_{\rm SM}$, instead of the LO value of the same term; $X$ is the ${\cal O}(\Lambda^{-2})$ interference (upper panel of each column), the ${\cal O}(\Lambda^{-4})$ squared term (lower panel) or the SM.
    The coefficients have their benchmark values.
    The SM panel is the same as in \cref{fig:HBR-grid}.}
  \label{fig:HBR-grid-SM}
\end{figure}

\begin{figure}[ht]
  \centering
  \includegraphics[width=0.8\textwidth]{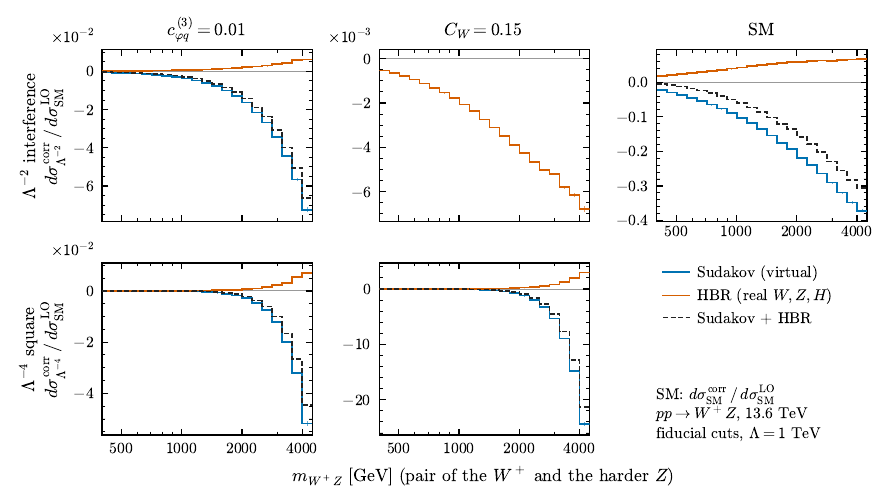}
  \caption{As \cref{fig:HBR-grid-SM}, for $pp\to W^+Z$ as a function of the invariant mass $m_{WZ}$ of the $W^+$ and the harder $Z$: $c^{(3)}_{\varphi q}$, $C_W$ and the SM.
    The SM panel is that of \cref{fig:HBR-grid-WZ}.}
  \label{fig:HBR-grid-WZ-SM}
\end{figure}

\Cref{fig:HBR-grid-SM,fig:HBR-grid-WZ-SM} show the corrections of \cref{fig:HBR-grid,fig:HBR-grid-WZ} divided by the LO SM cross section in each bin. 
The HBR contribution to the interference is below 1\% of the SM for every coefficient in both processes.
The Sudakov correction to the interference is larger, up to about 10\% of the SM in the last bin.
For the squared term of $C_W$, both corrections become larger in magnitude than the LO SM cross section at high $m_{WW}$ and $m_{WZ}$.
This follows from the size of the LO squared term, which grows much larger than the SM at high invariant mass.
For the squared term of $c^{(-)}_{\varphi q}$, the Sudakov correction is larger in magnitude than the LO SM cross section above 3.6~TeV.

\begin{figure}[ht]
  \centering
  \includegraphics[width=\textwidth]{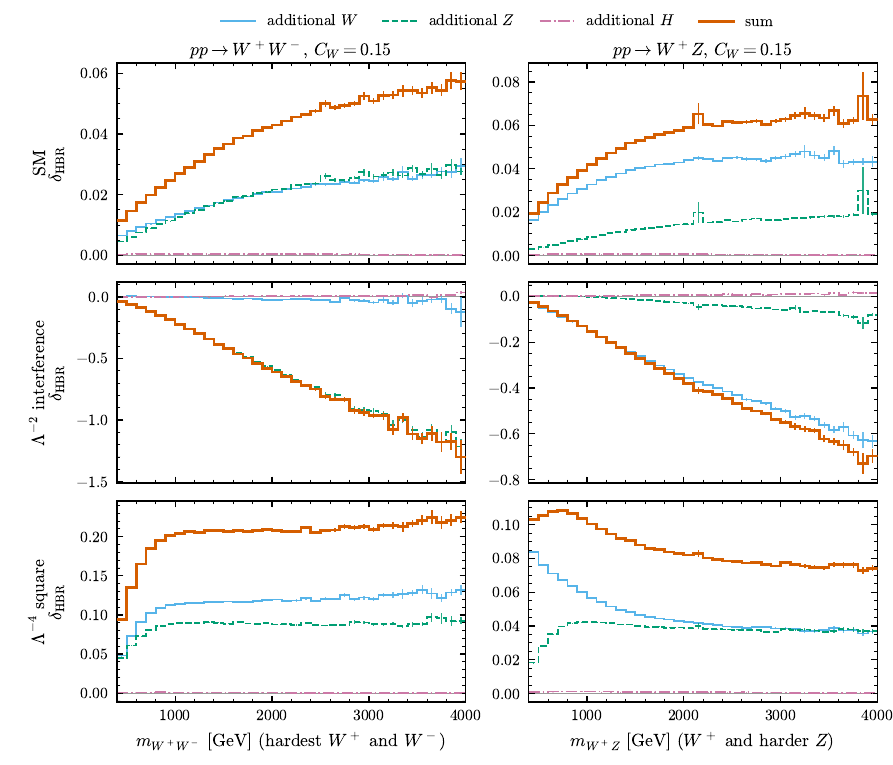}
  \caption{Relative HBR contribution $\delta_{\rm HBR}$ for $C_W=0.15$ in the fiducial region, split by the radiated boson, in $pp\to W^+W^-$ as a function of $m_{WW}$ (left) and in $pp\to W^+Z$ as a function of $m_{WZ}$ (right): additional $W$ boson (light blue, solid), $Z$ boson (green, dashed) and Higgs boson (pink, dash-dotted), and their sum (orange, thick), for the SM (upper panels), the ${\cal O}(\Lambda^{-2})$ interference (middle panels) and the ${\cal O}(\Lambda^{-4})$ squared term (lower panels), each divided by the LO value of the same term.
    As in \cref{fig:HBR-grid,fig:HBR-grid-WZ}, $m_{WW}$ is the invariant mass of the hardest $W^+$ and the hardest $W^-$, and $m_{WZ}$ that of the $W^+$ and the harder $Z$.
    The additional $W$ boson is a $W^+$ or a $W^-$ in $W^+W^-$ production and a $W^-$ in $W^+Z$ production.
    The bins are 100~GeV wide.
    Error bars show the Monte Carlo uncertainty of each contribution and of the LO in quadrature; for the sum, those of the three contributions, which come from separate subprocesses, and of the LO, all in quadrature.}
  \label{fig:HBR-split-cW}
\end{figure}

\Cref{fig:HBR-split-cW} shows $\delta_{\rm HBR}$ for $C_W$ split by the radiated boson.
For the SM and for the squared term, an additional $W$ boson and an additional $Z$ boson both give positive contributions.
For the SM, the two contribute about equally in $W^+W^-$ production above $m_{WW}\simeq1$~TeV, whereas in $W^+Z$ production the additional $W^-$ boson gives about three quarters. For the squared term, the additional $W$ boson gives somewhat more than the additional $Z$ boson in $W^+W^-$ production, between 55\% and 60\% above $m_{WW}\simeq0.6$~TeV, and in $W^+Z$ production the additional $W^-$ boson gives the larger part at low $m_{WZ}$, while above about 2~TeV the two contribute equally.
For an additional Higgs boson, $\delta_{\rm HBR}$ of the SM and of the squared term is below 0.15\% in every bin.

\clearpage \bibliographystyle{JHEP}
\bibliography{bibliography}
\end{document}